\documentclass[a4paper,11pt]{article}
\pdfoutput=1 % if your are submitting a pdflatex (i.e. if you have
\usepackage{jheppub} % for details on the use of the package, please
\usepackage[T1]{fontenc} % if needed

\usepackage[]{siunitx}
\DeclareSIUnit\barn{b}
\usepackage{multirow}

\usepackage{makecell}

\usepackage{pgf}
\graphicspath{{./plots-nunuWWP/}{./plots-PeWnuP/}}

\usepackage[acronym]{glossaries}
\glsdisablehyper
\glsaddkey
    {hyphenated}            % new key
    {\relax}                % default value if "hyphenated" isn't used in \newglossaryentry
    {\glsentryhyphtext}     % analogous to \glsentrytext
    {\Glsentryhyphtext}     % analogous to \Glsentrytext
    {\glshyphtext}          % analogous to \glstext
    {\Glshyphtext}          % analogous to \Glstext
    {\GLShyphtext}          % analogous to \GLStext
\newcommand{\glshyph}[1]{%
  \ifglsused{#1}{\glsentryshort{#1}}{\glshyphtext{#1} (\glsentryshort{#1})\glsunset{#1}}%
}
\newacronym[hyphenated={initial-state}]{is}{IS}{initial state}
\newacronym[hyphenated={final-state}]{fs}{FS}{final state}
\newacronym{ff}{FF}{final-final}
\newacronym{if}{IF}{initial-final}
\newacronym{fi}{FI}{final-initial}
\newacronym{ii}{II}{initial-initial}
\newacronym{qed}{QED}{Quantum Electrodynamics}
\newacronym{qcd}{QCD}{Quantum Chromodynamics}
\newacronym{ir}{IR}{infrared}
\newacronym[hyphenated={phase-space}]{ps}{PS}{phase space}
\newacronym[hyphenated={leading-order}]{lo}{LO}{leading order}
\newacronym[hyphenated={next-to-leading-order}]{nlo}{NLO}{next-to-leading order}
\newacronym{kln}{KLN}{Kinoshita--Lee--Nauenberg}
\newacronym{cs}{CS}{Catani--Seymour}
\newacronym{fks}{FKS}{Frixione--Kunszt--Signer}
\newacronym[hyphenated={center-of-mass}]{com}{CM}{center of mass}
\newacronym{ew}{EW}{electroweak}
\newacronym{bn}{BN}{Bloch--Nordsieck}
\newacronym[hyphenated={Monte Carlo}]{mc}{MC}{Monte Carlo}
\newacronym{dr}{DR}{dimensional regularization}
\newacronym{pdf}{PDF}{parton distribution function}

\newcommand{\D}[1]{\ensuremath{\mathop{}\!\mathrm{d}#1}}
\newcommand{\orderof}[1]{\ensuremath{\mathcal{O}\left(#1\right)}}
\newcommand{\imagi}{\ensuremath{\mathrm{i}}}
\DeclareMathOperator{\Li}{Li}
\DeclareMathOperator{\R}{Re}
\newcommand{\GeV}{\ensuremath{\text{GeV}}}
\newcommand{\TeV}{\ensuremath{\text{TeV}}}

\newcommand{\sigNLO}{\ensuremath{\sigma^\mathrm{NLO}}}
\newcommand{\sigR}{\ensuremath{\sigma^\mathrm{R}}}
\newcommand{\sigV}{\ensuremath{\sigma^\mathrm{V}}}
\newcommand{\sigIconv}{\ensuremath{\sigma^\mathrm{I,conv}}}
\newcommand{\sigRS}{\ensuremath{\sigma^\mathrm{RS}}}
\newcommand{\sigRfin}{\ensuremath{\sigma^\mathrm{R}_\mathrm{fin}}}
\newcommand{\sigIfin}{\ensuremath{\sigma^\mathrm{I}_\mathrm{fin}}}
\newcommand{\sigIendpfin}{\ensuremath{\sigma^\mathrm{I,endp}_\mathrm{fin}}}
\newcommand{\Mzro}{\ensuremath{\mathcal{M}_0}}
\newcommand{\Mone}{\ensuremath{\mathcal{M}_1}}
\newcommand{\Mvrt}{\ensuremath{\mathcal{M}_\mathrm{virt}}}
\newcommand{\Msub}{\ensuremath{\mathcal{M}_\mathrm{sub}}}
\newcommand{\MzroSq}{\ensuremath{\left|\Mzro\right|^2}}
\newcommand{\MoneSq}{\ensuremath{\left|\Mone\right|^2}}
\newcommand{\MsubSq}{\ensuremath{\left|\Msub\right|^2}}
\makeatletter
\newcommand{\vast}{\bBigg@{3}}
\newcommand{\Vast}{\bBigg@{4}}
\makeatother
\makeatletter
\newcommand{\smallerstyle}[1]{%
  \ifx#1\displaystyle\scriptstyle\else
  \ifx#1\textstyle\scriptstyle\else
  \scriptscriptstyle\fi\fi
}
\newcommand\mathpalettetwo[3]{%
  \mathchoice
    {#1\displaystyle{#2}{#3}}
    {#1\textstyle{#2}{#3}}
    {#1\scriptstyle{#2}{#3}}
    {#1\scriptscriptstyle{#2}{#3}}}
\newcommand{\m@xof}[2]{%
  \ifdim #1>#2 #1\else #2\fi
}
\newlength{\supsubm@xlen}
\NewDocumentCommand{\xsim}{ O{} m }{
  \mathrel{\mathpalettetwo\x@sim{#1}{#2}}%
  }
\newcommand*{\x@sim}[3]{%
  \sbox0{\m@th$\smallerstyle#1\,#2\,$}%
  \sbox1{\m@th$#1\sim$}%
  \sbox2{\m@th$\smallerstyle#1\,#3\,$}%
  \setlength{\supsubm@xlen}{\m@xof{\wd0}{\wd2}}
  #1\mathop{%
     \ifdim\supsubm@xlen>\wd1
        \resizebox{\supsubm@xlen}{\height}{\box1}%
     \else
        \box1
     \fi
  }\limits_{#3}^{#2}%
} 
\makeatother

\allowdisplaybreaks

\makeatletter
\divide\@tempdima\baselineskip
\@tempcnta=\@tempdima
\makeatother

\preprint{{\small FR-PHENO-2026-015}}

\title{Dipole subtraction for photon radiation off W bosons}

\author{Stefan Dittmaier}
\author{and Max Reyer}
\affiliation{%
  Albert-Ludwigs-Universität Freiburg, Physikalisches Institut,\\%
  Hermann-Herder-Str. 3, 79104 Freiburg, Germany
  }%

\emailAdd{stefan.dittmaier@physik.uni-freiburg.de}
\emailAdd{physics@mreyer.slmail.me}

\abstract{We extend the dipole subtraction formalism to the
emission of soft and/or collinear photons from W bosons.
Specifically, we construct corresponding final-final and final-initial
dipole subtraction terms and perform their 
analytic integration.
By implementing this formalism into the Monte Carlo event generator
\textsc{Sherpa} and a separate custom computer program \textsc{wwpMC},
we numerically test and benchmark the suggested formalism
for the test processes
$\nu_\mathrm{e}\bar\nu_\mathrm{e} \to \mathrm{W}^+ \mathrm{W}^- \gamma$
and
$\gamma \mathrm{e}^- \to \mathrm{W}^- \nu_\mathrm{e} \gamma$.
We find that all soft singularities and collinear enhancements are
indeed properly isolated from the corresponding squared matrix elements.
We also confirm the superior performance of the suggested 
W-boson dipole terms
vs.\ existing fermion and scalar counterparts when used as surrogates
that correctly isolate the soft-photon singularity but not the collinear 
singularity, which is regularized by the W-boson mass.
}

\begin{document} 
\maketitle

\flushbottom

\section{Introduction}
\label{sect:introduction}
The \gls{cs} dipole subtraction formalism has played an important role
in the automation of \gls{nlo} cross-section computations in \gls{qcd}
and \gls{ew} theory.
This method provides a process-independent procedure for
the isolation of \gls{ir}~singularities and 
related enhancements from general
squared matrix elements, facilitating the numerical \glshyph{ps}
integration of real-emission contributions.
The centerpiece of this formalism is the construction of \emph{dipole
terms} for each possible assignment of \emph{emitter}, \emph{emittee},
and \emph{spectator} particles in the process.
These objects are combined into a \emph{subtraction function}, which
describes the \gls{ir} limits of the considered squared real-emission
matrix element.
This function is subtracted from 
the squared matrix element
and eventually added back to the \gls{nlo} cross section
after analytical integration over the emission PS using \gls{ir} regulators.
In the limit of a \emph{soft} photon or gluon emittee, all dipole terms
share a common asymptotic behavior, so that the subtraction function
reproduces the eikonal approximation~\cite{Weinberg:1965nx,Yennie:1961ad,Bassetto:1983mvz}
of the squared matrix element.
In contrast,
when the respective emitter and emittee become collinear,
the dipole functions reproduce the
corresponding, flavor-specific,
\emph{quasi-collinear}~\citep{dittmaier1999photonrad,Catani:2000ef,catani2002massivedipole}
factorization formulas (see e.g.~\cite{Baier:1973ms,Kleiss:1986ct,Keller:1998tf,dittmaier1999photonrad,Catani:2000ef,catani2002massivedipole,dittmaier2008polarized}).

%%%%%

After having originally been formulated for massless \gls{qcd}
in~\cite{Catani:1996jh,catani1996general}, the algorithm has subsequently been
extended to corrections in 
\gls{qed}~\cite{dittmaier1999photonrad,dittmaier2008polarized,Basso:2015gca}
and \gls{qcd}~\cite{Phaf:2001gc,catani2002massivedipole}
with massive fermions.
So far, however, it has not been adapted to photonic
corrections for processes that feature external, on-shell W bosons.
That is the purpose of this paper.
As far as only the numerical integrability of the
dipole-subtracted real-emission cross section 
is concerned, only the singular
contributions of soft photon emission from W bosons need to be
considered.
The collinear singularity, on the other hand, is shielded
by the large mass of the W boson.
Thus, in previous publications~\cite{Schonherr:2017qcj, Kallweit:2014xda},
\emph{surrogate} dipole terms for fermion or scalar emitters have been
used instead of dedicated dipole terms for W-boson
emitters.
Due to the universality of the soft singularity with respect to the
types and spins of the involved particles, this has been sufficient for the 
extraction of the soft 
singularities.
Logarithms in the W-boson mass (and other,
finite terms) of collinear origin, however, remain in the subtracted cross
section.
They may become large
when performing computations for a
potential future generation of a hadron collider
experiment~\cite{FCC:2018vvp} operating at $\sqrt{s} \approx
\SI{100}{\TeV}$.
While it is unlikely that these terms will pose stability issues for the
numerical integration of the real-emission contribution, their systematic
extraction for arbitrary processes is certainly 
interesting in its own right.
Amending the dipole subtraction formalism with proper dipole terms for
W-boson emitters delivers just that.

%%%%%

The definition of W-boson dipole terms requires a corresponding
factorization formula for squared matrix elements with
a quasi-collinear W-boson--photon pair.
We have described this quasi-collinear factorization as part of our 
general calculation of electroweak (EW) splitting functions in \cite{ewsplittings2025}.
Therein, a major complication arose from the mass-singular factor in the
longitudinal W-boson polarization vector, requiring a non-trivial
solution involving gauge-invariance arguments.
This invites further checks, on top of the consistency considerations
and comparisons against similar literature results
from~\cite{Chen:2016wkt,Cuomo:2019siu,Kleiss:2020rcg,Brooks:2021kji,%
Masouminia:2021kne,Nardi:2024tce,Masouminia:2026udz}
that we have already performed in~\cite{ewsplittings2025}.
On top of the physical motivation, the development of our extended
subtraction method provides a convenient framework for the explicit
numerical validation of the factorization formula from~\cite{ewsplittings2025}.
Specifically, in this paper, we test our extended subtraction algorithm
and thereby the underlying factorization formula using the test 
processes $\nu_\mathrm{e}\bar\nu_\mathrm{e} \to \mathrm{W}^+ \mathrm{W}^- \gamma$
and
$\gamma \mathrm{e}^- \to \mathrm{W}^- \nu_\mathrm{e} \gamma$.
For this purpose,
we implemented our formalism into the
\glshyph{mc} event generator~\textsc{Sherpa}~\cite{Gleisberg:2007md,Schonherr:2017qcj,Sherpa:2019gpd,Sherpa:2024mfk} 
and a separate
custom computer program called \textsc{wwpMC}.

Looking very far ahead, in combination with previous work on photon emission off massive
fermions the present article takes another step to construct the dipole formalism
for all possible EW splittings in the ultra-high-energy limit, featuring all
kinds
of massive particles in the final state. In particular, the (non-trivial) treatment of 
massive vector bosons taking part in the splittings is described here.

%%%%%

This paper is structured as follows.
We start with a general discussion of \gls{nlo} cross sections
and the subtraction method in Section~\ref{sect:nloxs}, before
sketching the main features of the dipole formalism in
Section~\ref{sect:dipsub}.
The extension of the algorithm to photon emission off 
W~bosons (which
is the main objective of this paper) is discussed in
Section~\ref{sect:dipsub-wpw}.
In Section~\ref{sect:dipsub-wpw-validation}, we detail the
implementation of the new algorithm into \textsc{Sherpa} and
\textsc{wwpMC}.
We also validate and benchmark the new method numerically for the
processes
$\nu_\mathrm{e}\bar\nu_\mathrm{e} \to \mathrm{W}^+ \mathrm{W}^- \gamma$
and
$\gamma \mathrm{e}^- \to \mathrm{W}^- \nu_\mathrm{e} \gamma$.
Our findings are 
summarized in Section~\ref{sect:summary}, before we close
this paper with supplementary material.
Appendix~\ref{sect:dip-dimreg} 
is devoted to the translation of
mass-regularized integrated dipole terms
into dimensional regularization for soft singularities;
Appendix~\ref{sect:coll-unsafe}
sketches the treatment of collinear-unsafe observables in the high-energy limit;
Appendix~\ref{sect:implementation-sherpa}
describes some details of the 
implementation of integrated dipoles into \textsc{Sherpa};
finally,
Appendix~\ref{sect:wwpmc-ps} details the \gls{ps} parametrization
employed by our program \textsc{wwpMC}.

\section{NLO cross sections and subtraction methods}
\label{sect:nloxs}
We consider the computation of \gls{nlo} cross section
corrections associated with the radiation of photons from electrically
charged particles.
Specifically, the \gls{nlo} correction
\begin{align}
  \Delta \sigNLO
  =
  \sigR
  +
  \sigV
  \label{eq:nloxs}
\end{align}
consists of two pieces: the real-emission and virtual contributions
\begin{align}
  \sigR
  =
  \frac{1}{F} \int \D \Phi_{1} \,
  \MoneSq
  ,\qquad
  \sigV
  =
  \frac{1}{F} \int \D \Phi_{0} \,
  2 \R \left\{  
    \Mzro
    \Mvrt^\ast
  \right\}
  ,
  \label{eq:virt-real-xs}
\end{align}
respectively.
Here, \Mzro\ denotes the \glshyph{lo} matrix element for the considered Born
process.
The corresponding 1-loop matrix element
is denoted by \Mvrt.
The real-emission process, obtained by adding a \glshyph{fs} photon to this
process, is described at tree level by the matrix element \Mone.
We always assume that \MoneSq\ is summed over the polarizations of this
photon.
With $\Phi_0$ and $\Phi_1$, we denote the \gls{ps} of the Born and
real-emission processes,
and $F$ is the usual flux factor for cross sections.
The momentum of the additional photon in $\Phi_1$ is denoted by $k$
in the following.
We suppress \gls{ps} cuts and observables in 
the notation of~\eqref{eq:virt-real-xs} and in what follows,
unless explicitly mentioned.

%%%%%

Both \sigR\ and \sigV\ are separately ill-defined without proper
\gls{ir} regularization,
due to soft or collinear singularities.
In \sigR, these occur when $k\to0$ and/or
when the photon becomes close in angle to a
\gls{fs} or \glshyph{is} charged particle $i$ or $a$ with momentum $p_i$ or
$p_a$, respectively.
The asymptotic behavior in the singular limits is described by universal 
factorization formulas, which are the basis of the rearrangements and 
analytic cancellations of the singularities.
In the soft limit, we have (see
\cite{Yennie:1961ad,Denner:2019vbn,dittmaier1999photonrad}, and references therein)
\begin{align}
  \left|\mathcal{M}_1\right|^2
  &\xsim[\hphantom{p_a k \to 0}]{k \to 0}
  -
  e^2
  \sum_{l \neq l^\prime}
  \sigma^\mathrm{ph}_l
  Q^\mathrm{ph}_l
  \sigma^\mathrm{ph}_{l^\prime}
  Q^\mathrm{ph}_{l^\prime}
  \frac{1}{p_l k}
  \left[
    \frac{
      2 ( p_l p_{l^\prime} )
    }{
      p_l k + p_{l^\prime} k
    }
    -
    \frac{m_l^2}{p_l k}
  \right]
  \left|\mathcal{M}_0\right|^2
  ,
  \label{eq:soft-fact}
\end{align}
where $m_l$ denotes the mass and $Q^\mathrm{ph}_l$ the electric
charge of particle~$l$ relative to the elementary charge~$e$, and we set
$\sigma^\mathrm{ph}_l=+1$ for outgoing and $\sigma^\mathrm{ph}_l=-1$ for
incoming particles.\footnotemark\
\footnotetext{%
  Note that $Q^\mathrm{ph}$ and $\sigma^\mathrm{ph}$ used here are not
  the same as $Q$ and $\sigma$ defined in~\cite{dittmaier1999photonrad},
  but $Q^\mathrm{ph}\sigma^\mathrm{ph} = Q\sigma$.
  In our notation, the relative electric charges $Q^\mathrm{ph}$ of
  particles and their antiparticles differ by a sign;
  in~\cite{dittmaier1999photonrad}, on the other hand, $Q$ is the 
  same for fermions and respective antifermions, but the assignment of $\sigma$ 
  differs by the corresponding relative sign.
}%
This soft factorization formula only depends on the momenta, charges, and masses
of the various particles $l,l^\prime$ in the Born process and holds
regardless of their types and polarizations.
On the other hand, the collinear factorization formulas
\begin{align}
  \left|
    \Mone
    (p_i,k)
  \right|^2
  &\xsim[\hphantom{p_a k \to 0}]{p_i k \to 0}
  e^2 \big(Q^\mathrm{ph}_i\big)^2
  g^{\mathrm{(out)}}_{i}(p_i,k)
  \otimes
  \left|\Mzro(p_i+k)\right|^2
  ,
  \nonumber\\
  \left|
    \Mone
    (p_a,k)
  \right|^2
  &\xsim{p_a k \to 0}
  e^2 \big(Q^\mathrm{ph}_a\big)^2
  g^{\mathrm{(in)}}_{a}(p_a,k)
  \otimes
  \left|\Mzro(p_a-k)\right|^2
  \label{eq:coll-fact}
\end{align}
are expressed in terms of
splitting functions $g^{\mathrm{(out)}}_i$ (\gls{fs} case) and
$g^{\mathrm{(in)}}_a$ (\gls{is} case), which depend on the species of
the respective particle $i$ or $a$.
The symbol~$\otimes$ denotes a product that may involve the sum over
spin indices.
A non-trivial example can be found in the splitting functions for
massive fermions~\cite{dittmaier1999photonrad}.

%%%%%

In \gls{ew} theory, the soft and collinear singularities may
consistently be
regularized by introducing an artificial 
infinitesimal photon mass~$m_\gamma$ and
keeping the masses $m_l$ of all charged particles $l$ finite.
Within this scheme, both the \gls{ps} integral of \sigR\ and the loop
integral of \sigV\ produce terms proportional
to (see e.g.~\cite{dittmaier1999photonrad})
\begin{align}
  \alpha \ln(m_l)
  ,\qquad
  \alpha \ln(m_\gamma)
  ,\qquad
  \alpha \ln(m_l) \ln(m_\gamma)
  ,\qquad
  \alpha \ln^2(m_l)
  ,
  \label{eq:mass-logs}
\end{align}
where $\alpha=e^2/(4 \pi)$ represents the electromagnetic coupling
constant.
All of these terms diverge in the limit~$m_\gamma,m_l \to 0$.
The \gls{bn} theorem~\cite{Bloch1937note} guarantees, however, that
all
singularities of soft origin
cancel in $\Delta\sigNLO$.
Moreover, for collinear-safe observables,
which are insensitive to the energy fractions
carried by the individual particles in collinear pairs of charged \gls{fs} particles and photons,
the \gls{kln} theorem~\cite{kinoshita1962mass,lee1964degenerate} implies
the cancellation of all collinear mass logarithms
tied to \gls{fs} charged particles $l=i$.\footnotemark\
In QCD, collinear safety is enforced by a jet algorithm,
in QED it is achieved by a dedicated {\it photon recombination},
which replaces a pair of a photon and a charged particle by a single
quasi-particle in their soft/collinear limit 
(see, e.g., \cite{Denner:2019vbn} for further discussion).
\footnotetext{%
  The last three terms in~\eqref{eq:mass-logs} originate from
  the integration over \glshyph{ps} regions with a soft photon.
  In particular, the two double-logarithmic expressions correspond to
  the collinear emission of soft photons from charged particles~$l$.
  The \gls{bn} theorem implies the cancellation of these terms of soft
  origin.
  The first type of contributions $\propto \alpha \ln(m_l)$, on the
  other hand, stems from integrals over collinear configurations of
  (non-soft) photons and charged particles~$l$.
  For \glshyph{fs} particles~$l=i$ and collinear-safe observables, the
  \gls{kln} theorem
  guarantees the cancellation of this mass logarithm.
  The corresponding terms for \glshyph{is} charged particles~$l=a$ do,
  however, not cancel, and remain as potentially large corrections in
  $\Delta\sigNLO$.
}%

%%%%%

Instead of introducing $m_\gamma \neq 0$, the
soft-photon singularity may also be regularized by 
performing computations in
$D=4-2\epsilon$ dimensions,
while keeping $m_l\neq0$.
This is known as
\gls{dr}~\cite{Bollini:1972ui,tHooft:1972tcz}.
The translation 
of purely soft singularities
between these regularization schemes proceeds
via the substitution~(see,
e.g.,~\cite{dittmaier1999photonrad,Denner:2019vbn})
\begin{align}
  \ln\big(m_\gamma^2\big)
  \to
  \frac{
    (4 \pi \mu^2)^\epsilon
    \Gamma(1+\epsilon)
  }{
    \epsilon
  }
  +
  \orderof{\epsilon}
  ,
  \label{eq:trans-massreg-dimreg}
\end{align}
where $\mu$ denotes the reference scale of \gls{dr}.\footnotemark\
\footnotetext{%
  Note that a similar universal translation prescription does not exist
  for singularities of collinear origin.
  Rather, such a conversion requires the computation of collinear
  factorization formulas valid for $\epsilon \neq 0$ \emph{and} nonzero
  mass $m \neq 0$ of the involved particles.
  See, e.g.,~\cite{Catani:1996pk,Catani:2000ef,catani2002massivedipole}
  for the case of \gls{qcd}.
}%

%%%%%

For most situations, the \gls{ps} integrals in~\eqref{eq:virt-real-xs}
have to be computed numerically, due to the complexity of the integrands
and the potentially intricate structure of \gls{ps} cuts.\footnotemark\
\footnotetext{%
  As a further benefit of this approach, it allows for the flexible and
  simultaneous computation of differential cross sections for various
  observables.
}%
This is problematic for the real contribution~\sigR.
Specifically, for small mass regulators, the bulk of computation time is
wasted on the precise computation of the large logarithmic
contributions~\eqref{eq:mass-logs},
which may eventually cancel in the
full \gls{nlo} cross-section result anyhow.
Instead, the singular contributions should be evaluated separately in
analytic form.
The remaining
parts of~\sigR\ may then be evaluated using
\gls{mc} techniques \emph{without regulators}, and the compensation of
singular contributions between~\sigR\ and~\sigV\ can be controlled
analytically.

%%%%%

\emph{Subtraction methods} provide an elegant solution to this problem
by constructing an
auxiliary
function~\MsubSq\
that shares the asymptotic behavior of~\MoneSq\ in the soft and
collinear limits.\footnotemark\
\footnotetext{%
  Another example is \emph{slicing methods} 
(see~\cite{Denner:2019vbn,Harris:2001sx}
  and references therein), which aim to separate singular and regular
  \gls{ps} regions by \emph{technical cuts}.
}%
Then, $\int \D \Phi_1 \, \MsubSq$ is
subtracted from~$\sigR$ and added back,
\begin{align}
  \sigR
  =
  \frac{1}{F} \int \D \Phi_1 \,
  \Big(
    \left|\mathcal{M}_1\right|^2
    -
    \left|\mathcal{M}_\mathrm{sub}\right|^2
  \Big)
  +
  \frac{1}{F} \int \D \Phi_1 \,
  \left|\mathcal{M}_\mathrm{sub}\right|^2
  .
  \label{eq:dipsub-master-formula-1}
\end{align}
Owing to the asymptotic behavior of~\MsubSq\ in the \gls{ir}-singular limits, 
the first integral is free
of \gls{ir} singularities and can be evaluated with $m_\gamma=0$ (or $\epsilon=0$) and
$m_l=0$ for all light charged particles $l$.
The singularities are shifted into the second term, where the
regularized
singular integration may be carried out analytically if
\MsubSq\ is chosen appropriately.
This
yields the various
logarithms of types~\eqref{eq:mass-logs}
(and~\eqref{eq:trans-massreg-dimreg})
and allows for their explicit combination with counterparts 
contained in~$\sigV$.
In the following sections, we discuss this general procedure in detail.

\section{General structure of the dipole subtraction formalism}
\label{sect:dipsub}

\subsection{Collinear-safe observables}
Obviously, the choice of the subtraction function~\Msub\ is not unique.
Accordingly, several different versions of the subtraction formalism for
\gls{nlo} computations have been developed.
In this paper, we focus on the \gls{cs} dipole subtraction
formalism~\cite{catani1996general} for photonic corrections in
mass-regularized \gls{ew}
theory~\cite{dittmaier1999photonrad,dittmaier2008polarized,Basso:2015gca}.\footnotemark\
\footnotetext{%
  Another method commonly used at NLO is the \gls{fks}
  algorithm~\cite{Frixione:1995ms}; an overview of methods proposed for 
  next-to-next-to-leading order (NNLO) can be found in \cite{Heinrich:2020ybq}.
}%
For our specific focus (photon emission 
off W~bosons), we also discuss
the adaptation to \gls{dr} according to~\eqref{eq:trans-massreg-dimreg}.
In the following, we briefly describe the general features of the dipole
formalism.
We follow the conventions from~\cite{dittmaier1999photonrad},
the first formulation of dipole subtraction for photon emission,
and refer
to this publication for more 
details and explicit formulas for the case
of photon emission from massive fermions.

%%%%%

The subtraction function in the dipole formalism is constructed from the
ansatz
\begin{align}
  \left|\Msub(\Phi_1)\right|^2
  =
  \sum_{l \neq l^\prime}
  \left|\mathcal{M}_{\mathrm{sub},l l^\prime}\right|^2
  =
  -
  e^2
  \sum_{l \neq l^\prime}
  \sigma^\mathrm{ph}_l
  Q^\mathrm{ph}_l
  \sigma^\mathrm{ph}_{l^\prime}
  Q^\mathrm{ph}_{l^\prime}
  \,
  g^\mathrm{(sub)}_{l l^\prime}(p_l,p_{l^\prime},k)
  \otimes
  \big|\mathcal{M}_0(\tilde \Phi_{0,l l^\prime})\big|^2
  ,
  \label{eq:dipsubfunc-construction}
\end{align}
where the summation runs over all charged particles $l,l^\prime$ in the
considered process.
Their momenta read~$p_l$ and~$p_{l^\prime}$, while~$k$ is the momentum
of the photon.
The functions $g^\mathrm{(sub)}_{l l^\prime}$ depend on the particles
$l,l^\prime$ and are carefully chosen so that \MsubSq\ interpolates
between the various overlapping soft and collinear singularities,
described by the corresponding factorization
formulas~\eqref{eq:soft-fact} and~\eqref{eq:coll-fact}, while avoiding
overcounting.
Therein, the individual functions
$g^\mathrm{(sub)}_{l l^\prime}$ capture the
collinear singularities associated to the particle~$l$, while the soft
emission pattern is described collectively by all such functions.
Again, the product~$\otimes$ may involve sums over spin indices.

%%%%%

Finally, $\tilde \Phi_{0,l l^\prime}$ describes a 
mapping from the $n+1$ momenta~$p$ of the real \gls{ps}
point~$\Phi_1$ to $n$ on-shell momenta $\tilde p$ for the Born process
that respects momentum conservation.
Moreover, this mapping has to respect the kinematics
from~\eqref{eq:soft-fact} in the soft limit and
from~\eqref{eq:coll-fact} in the collinear limit associated to the
particle~$l$.
As indicated by its indices, $\tilde \Phi_{0,l l^\prime}$
needs to be evaluated separately for each term
in~\eqref{eq:dipsubfunc-construction}. 
We note that the event selection, which is suppressed in the notation
of~\eqref{eq:dipsubfunc-construction}, is evaluated on the mapped
$n$-particle \gls{ps}.
In this formulation of dipole subtraction, the cancellation of
singularities in the $\Phi_1$ integral
of~\eqref{eq:dipsub-master-formula-1}, thus, requires a collinear-safe
observable.
The generalization of the formalism to collinear-unsafe observables is
discussed in Section~\ref{sect:dipsub-unsafe-obs} and Appendix~\ref{sect:coll-unsafe}.

%%%%%

The individual contributions
$\left|\mathcal{M}_{\mathrm{sub},l l^\prime}\right|^2$
are
interpreted in terms of \emph{dipoles}, spanned by the respective
\emph{emitter}~$l$ and \emph{spectator} $l^\prime$.
The assignment of a spectator is important for the reproduction of the
asymptotic soft behavior~\eqref{eq:soft-fact}
and for
the definition of the mapping $\tilde \Phi_{0,l l^\prime}$.
On the other hand, the corresponding dipole terms
are not singular
for collinear configurations between the photon and $l^\prime$.
The assignment of the emitter and spectator to the \gls{fs} or \gls{is} of
the radiative process divides the dipoles into four different classes:
\gls{ff}, \gls{fi}, \gls{if}, and \gls{ii}.
For each of these kinematic cases, the functions $g^\mathrm{(sub)}_{l l^\prime}$ and mappings $\tilde \Phi_{0,l l^\prime}$
need to be defined separately.

%%%%%

To compute the integral of the subtraction function \MsubSq,
i.e.\ the second term
in~\eqref{eq:dipsub-master-formula-1},
the integral
$\int \D \Phi_1$ is factorized (separately for each dipole) into a regular
$n$-particle integral $\int \D \tilde \Phi_0$
and the one-particle integral $\int [\D k]$ over the \gls{ir}-singular d.o.f.s
that corresponds to the \gls{ps} of the emitted photon,
\begin{align}
  \int \D \Phi_1
  =
  \int \D \tilde \Phi_0
  \otimes
  \int [\D k]
  .
  \label{eq:ps-fact}
\end{align}
Here,~$\otimes$ denotes another generalized product, possibly involving
convolutions and summations.
The
functions $g^\mathrm{(sub)}_{l l^\prime}$ are defined such that
they only depend on the integration variables appearing in~$\int [\D k]$,
so that we can compute the process-independent objects
\begin{align}
  G^\mathrm{(sub)}_{l l^\prime} = 8\pi^2\int [\D k] \, g^\mathrm{(sub)}_{l l^\prime}
\end{align}
once and for all.
In the~\gls{ff} case, the
matrix elements~\Mzro\ in~\eqref{eq:dipsubfunc-construction} only depend
on $\tilde \Phi_0$
and, for collinear-safe observables, the functions
$G^\mathrm{(sub)}_{l l^\prime}$
are all that is needed for the evaluation of
$\int [\D k] \, \left|\mathcal{M}_\mathrm{sub}\right|^2$;
they control all \gls{ir}-singular contributions
to this integral
analytically, in terms of the logarithms
from~\eqref{eq:mass-logs}, and these cancel completely against
counterparts in the virtual corrections, due to the \gls{kln} theorem.
For dipoles that involve \gls{is} particles, the form of the one-particle \gls{ps} integration
\eqref{eq:ps-fact} necessarily involves a convolution over a splitting variable,
usually called~$x$, which is the fraction of the incoming momentum that actually
enters the hard scattering after some $1\to2$ particle splitting of an incoming particle.
While this integration needs to be carried out numerically, the integrals
$G^\mathrm{(sub)}_{l l^\prime}$ are used to
split off
those mass logarithms of \gls{ir} origin that can be combined
with the virtual corrections of the considered process.

\subsection{Collinear-unsafe observables}
\label{sect:dipsub-unsafe-obs}
{\it Collinear-unsafe} (also called {\it non-collinear-safe}) observables break
the inclusiveness of two particles in their collinear limit,
typically by some event selection that is sensitive to the variable,
usually called~$z$, that describes the momentum sharing of the two collinear particles
resulting from the final-state splitting.
To fully extract the collinear singularity from the real-emission correction
via dipole subtraction 
for collinear-unsafe observables requires two modifications in the procedure 
for collinear-safe observables described in the previous section:
First, in the \gls{ps} 
integration of the difference of 
$\left|\mathcal{M}_1\right|^2$ 
and the subtraction function
$\left|\mathcal{M}_{\mathrm{sub},l l^\prime}\right|^2$, the kinematics of the 
splitting $\widetilde{ij}\to i+j$ has to be restored in the event selection.
In detail, the momentum $\tilde p_{ij}$ of the splitting particle in
$\left|\mathcal{M}_{\mathrm{sub},l l^\prime}\right|^2$ has to be decomposed 
into collinear momenta $\tilde p_i$ and $\tilde p_j$
according to $\tilde p_{ij} = \tilde p_i + \tilde p_j$, such that the
energy ratio $z = \tilde p_i^0/\tilde p_{ij}^0$ is the same as in the full
process kinematics of the real-emission process, $z=z_i \equiv p_i^0/(p_i^0+p_j^0)$.
Second, the one-particle \gls{ps} 
integration \eqref{eq:ps-fact} then can only be
performed up to the integration over $z$, which has to be left open.
The necessary level of inclusiveness for the KLN theorem to apply is not
reached, and final-state collinear singularities do not cancel completely.
For photon radiation off some leptons~$\ell$ with mass $m_\ell$, 
these singularities show up as logarithms
$\ln m_\ell$ in the \gls{ew}
corrections and are measurable, at least in principle.
For photon or gluon radiation off quarks the remaining singularities are 
unphysical and have to be absorbed into fragmentation functions, which describe
non-perturbative effects that are usually fit to measurements.
The generalization of dipole subtraction for photon radiation off fermions in 
collinear-unsafe observables has been described in~\cite{dittmaier2008polarized}.

Note that the subtraction formalism for collinear-safe observables is applicable
to collinear-unsafe observables as well, as long as the particle that emits
a photon or gluon has a sufficiently large mass~$m$. In this case, there is no
true collinear singularity but rather some quasi-collinear enhancement,
which manifests itself in factors like $\ln(m/Q)$ where the hard scattering scale~$Q$
is not much larger than~$m$. Applying collinear-safe subtraction to collinear-unsafe 
observables then does not extract all quasi-collinearly enhanced terms from the 
real corrections, but still extracts the full soft singularity (and other
collinear singularities that are treated properly).
On the other hand, the formulation~\cite{dittmaier2008polarized} of dipole subtraction 
for collinear-unsafe observables shows that it is only
manageable analytically in the
case that particle masses only act as regulators, i.e.\ for $m\ll Q$, neglecting
all terms of $\mathcal{O}(m/Q)$.
Since this case is still of minor importance for photon emission
off W~bosons,
we mostly concentrate on the case of collinear-safe observables in the main
body of the paper and merely consider collinear-unsafe observables 
in the limit of ultra-high energies, $Q\gg M_\mathrm{W}$, in 
Appendix~\ref{sect:coll-unsafe}.

\section{Dipole subtraction for photon emission off W bosons}
\label{sect:dipsub-wpw}

\subsection{General structure of the formalism}
\label{sect:dipsub-wpw-genstruct}
In the discussion of photonic \gls{nlo} corrections in
Section~\ref{sect:nloxs} and the dipole subtraction method in
Section~\ref{sect:dipsub}, we assumed an arbitrary process with generic
charged particles.
The dipole formalism from~\cite{dittmaier1999photonrad} introduces
dipole terms
$\left|\mathcal{M}_{\mathrm{sub},f l^\prime}\right|^2$
via the definition of functions $g^{\mathrm{(sub)}}_{f l^\prime}$
for the radiation of a photon from massive fermions $l=f$.
Thereby, it
allows for the computation of photonic \gls{nlo} corrections for
processes with external charged fermions and 
any neutral particles.
If external on-shell W bosons are involved, corresponding dipole terms
\begin{align}
  \left|\mathcal{M}_{\mathrm{sub},W l^\prime}(\Phi_1)\right|^2
  =
  -
  e^2
  \sigma^\mathrm{ph}_l
  Q^\mathrm{ph}_l
  \sigma^\mathrm{ph}_{l^\prime}
  Q^\mathrm{ph}_{l^\prime}
  \,
  g^{\mathrm{(sub)}}_{W l^\prime,\mu \nu}(p_l,p_{l^\prime},k)
  T^{\mu}_0
  (\tilde \Phi_{0,l l^\prime})
  T^{\nu \ast}_0
  (\tilde \Phi_{0,l l^\prime})
  \label{eq:subterm-wpw-prelim}
\end{align}
for W-boson emitters
$l=W=\mathrm{W}^\pm$
need to be introduced.
Here, $T_0^\mu$ is obtained from the hard matrix element~\Mzro\ by
extracting the W-boson polarization vector, i.e.
\begin{align}
  \Mzro(\tilde \Phi_{0,i l^\prime})
  & =
  T_0^\mu(\tilde \Phi_{0,i l^\prime})
  \,
  \varepsilon_{\mu}^\ast(\tilde{p}_i)
  \label{eq:stripped-me}
\end{align}
for a \gls{fs} W boson $i$.
As mentioned already in the introduction,
the construction of dedicated W-boson subtraction
functions has so far been circumvented by replacing
$g^{\mathrm{(sub)}}_{W l^\prime,\mu \nu}$ with \emph{surrogate} functions.
For example,
as practical solution,
dipole terms for massive
fermions or
scalars have been used
in~\cite{Schonherr:2017qcj,Kallweit:2014xda}.
This is possible because the large W-boson mass regularizes the
corresponding collinear singularities.
Thus, these mass-shielded collinear singularities do not cause problems for the efficiency and stability
of \gls{nlo} computations for phenomenologically relevant center-of-mass
energies.
Since the structure of the soft singularity is universal with respect to
the involved particle species, it is properly subtracted
in~\eqref{eq:dipsub-master-formula-1} both by fermion and scalar
surrogate dipole terms. 
Despite this, the formulation of proper W-boson subtraction terms is of
interest in its own right.
Specifically, this allows for the complete extraction of all
leading-mass effects from \sigR\ for \gls{ir}-safe observables.
Moreover, the dipole subtraction formalism provides a convenient
framework for performing numerical tests of quasi-collinear splitting
functions, which play a central role in the construction of the various
$g^{\mathrm{(sub)}}$.
This is of particular interest for W-boson dipoles, because the
derivation of splitting functions involving longitudinal vector bosons
presents a delicate
issue, as argued in~\cite{Cuomo:2019siu,Kleiss:2020rcg,Chen:2016wkt,ewsplittings2025}.

%%%%%

In this paper, we discuss the construction of dedicated W-boson dipole
terms for the first time.
Because processes with W bosons in the \gls{is} are phenomenologically
not relevant, only the \gls{ff} and \gls{fi} cases
are
considered.
Due to kinematic similarity, we may take over the general setup from
the formalism for photon radiation off fermions
from~\cite{dittmaier1999photonrad}, replacing $m_f \to M_\mathrm{W}$
where necessary.
This is detailed in the following sections.
The most significant modification lies in the algebraic structure of the
subtraction function.
The latter needs to be consistent with the quasi-collinear
factorization formula for the emission of a photon from a \gls{fs} W
boson
$i=W=\mathrm{W}^\pm$~\cite{ewsplittings2025},
\begin{alignat}{2}
  \left|\mathcal{M}_1(p_i, k)\right|^2
  &\xsim{p_i k \to 0}
  \lefteqn{
    e^2 \big(Q^\mathrm{ph}_i\big)^2
    g^{\mathrm{(out)}}_{W,\mu \nu}(p_i,k)
    T^{\mu}_0(p_i+k)
    T^{\nu \ast}_0(p_i+k)
    ,
  }
  \nonumber\\
  g^{\mathrm{(out)}}_{W, \mu \nu}(p_i,k)
  &=
  \frac{2}{p_i k}
  \bigg[
    &&
    \bigg(
      \frac{1}{1-z}
      +\frac{1}{z}
      -2
      -\frac{m_i^2}{2 (p_i k)}
    \bigg)
    \bigg(
      -g_{\mu\nu}
      +
      \frac{
        \bar p_\mu \bar p_\nu
      }{m_i^2}
    \bigg)
    \nonumber\\
    &&&{}+
    \bigg(
      - \frac{1}{z}
      +
      1
      +
      (z-1)^2
      \frac{m_i^2}{p_i k}
    \bigg)
    \frac{
      \bar p_\mu \bar p_\nu
    }{m_i^2}
    \nonumber\\
    &&&{}+
    \frac{1}{p_i k}
    k_{\perp,\mu} k_{\perp,\nu}
    +
    \frac{z-1}{p_i k}
    \big(
      k_{\perp,\mu} \bar p_\nu
      +
      \bar p_\mu k_{\perp,\nu}
    \big)
  \bigg]
  ,
  \label{eq:coll-fact-wpw}
\end{alignat}
where
$m_i=M_\mathrm{W}$, $Q^\mathrm{ph}_i =
Q^\mathrm{ph}_{\mathrm{W}^\pm} = \pm 1$.
The kinematic variables~$z$, $\bar p^\mu$, and $k_\perp^\mu$ are defined via
the Sudakov decomposition of the momenta $p_i^\mu$ and
$k^\mu$~\cite{ewsplittings2025,catani2002massivedipole},
\begin{align}
  p_i^{\mu}
  &=z \bar p^{\mu}
  -
  \frac{k_{\perp}^2 + (z^2 - 1) m_i^2}{2 z (\bar p n)}
  n^{ \mu}
  +k_{\perp}^\mu ,
  \qquad
  p_i^2=m_i^2 ,
  \nonumber\\
  k^{\mu}
  &=(1-z) \bar p^{ \mu}
  -
  \frac{k_{\perp}^2+(1-z)^2m_i^2}{2 (1-z) (\bar p n)}
  n^{\mu}
  -k_{\perp}^\mu ,
  \qquad
  k^2=0 ,
  \nonumber\\
  0&=
  \bar p k_\perp
  =n k_\perp
  =n^2 ,
  \qquad \bar p^2=m_{i}^2 .
  \label{eq:sudakov-param-fs}
\end{align}
Specifically, the four-vector $\bar p^\mu$ fulfills $\bar p^2=m_i^2$ and
defines the collinear direction of the splitting.
The variable $z$ determines how the momentum $\bar p^\mu$ is shared by
the W boson and the photon.
The mass-shell conditions~$p_i^2=m_i^2$ and~$k^2=0$ are ensured via an
auxiliary light-like vector $n^\mu$.
The space-like vector $k_\perp^\mu$ denotes the transverse momentum
component of the splitting and cancels in the sum of $p_i^\mu$ and
$k^\mu$.
The frame in which its spatial components are perpendicular to those of
$\bar{p}^\mu$ depends on the explicit choice of $n^\mu$.

%%%%%

To be precise,
we require
the asymptotic collinear behavior
\begin{align}
  g^\mathrm{(sub)}_{W l^\prime, \mu \nu}(p_i,p_{l^\prime},k)
  \xsim{p_i k \to 0}
  g^{\mathrm{(out)}}_{W,\mu \nu}(p_i,k)
  ,
  \label{eq:g-wpw-coll-cond}
\end{align}
and the soft limit
\begin{align}
  g^\mathrm{(sub)}_{W l^\prime,\mu \nu}(p_i,p_{l^\prime},k)
  &\xsim{k \to 0}
  \frac{1}{p_i k}
  \left[
    \frac{
      2 ( p_i p_{l^\prime} )
    }{
      p_i k + p_{l^\prime} k
    }
    -
    \frac{m_i^2}{p_i k}
  \right]
  \left(
    -g_{\mu \nu}
    +\frac{p_{i,\mu} p_{i,\nu}}{m_i^2}
  \right)
  .
  \label{eq:dipsub-g-soft-cond-wpw}
\end{align}
The explicit construction of the function $g^{\mathrm{(sub)}}_{W
l^\prime,\mu \nu}$ is
performed separately for \gls{ff} and
\gls{fi} dipoles and described in detail below.
In contrast to the fermion case, these functions explicitly depend on
the azimuthal angle of the emitted photon with respect to the collinear axis,
defined in some specific frame.
This renders the corresponding azimuthal integration within $\int [\D
k]$ non-trivial.
We take care to construct $g^{\mathrm{(sub)}}_{W l^\prime,\mu \nu}$ in such a
way that the computation of this integral becomes as simple as possible.

%%%%%

Finally, we note that both the fermion subtraction terms
$\left|\mathcal{M}_{\mathrm{sub},f l^\prime}\right|^2$ and the W-boson
subtraction terms $\left|\mathcal{M}_{\mathrm{sub},W l^\prime}\right|^2$
must be evaluated for all possible fermion \emph{and} W-boson
spectators $l^\prime=f^\prime,W^\prime$ if the considered process
involves both external fermions and W bosons.\footnotemark
\footnotetext{%
  The functions $g^\mathrm{(sub)}_{f W^\prime, \tau}$ for a fermionic emitter~$f$
  are obtained by
  evaluating $g^\mathrm{(sub)}_{f f^\prime, \tau}$
  from~\cite{dittmaier1999photonrad} with $m_{f^\prime} \to M_\mathrm{W}$.
}

\subsection{Final-state emitter and final-state spectator}
\label{sect:dipsub-wpw-ff}
\paragraph{Kinematics.}
As already mentioned, the kinematic setup for \gls{ff} W-boson
subtraction terms can directly be taken over from the fermion case
of~\cite{dittmaier1999photonrad},
which is reviewed in the following.
Specifically, for a \gls{fs} W-boson emitter~$i$ and a \gls{fs}
spectator~$j$, we define the variables~\cite{catani1996general,dittmaier1999photonrad,catani2002massivedipole}
\begin{align}
  y_{ij} = \frac{p_i k}{p_i p_j + p_i k + p_j k}
  ,\qquad
  z_{ij} = \frac{p_i p_j}{p_i p_j + p_j k}
  ,
  \label{eq:dipsub-ff-dipvar}
\end{align}
with the soft and collinear limits
\begin{align}
  y_{ij}
  \xrightarrow[k \to 0]{}
  0
  ,\qquad
  z_{ij}
  &\xrightarrow[k \to 0]{}
  1
  ,\qquad
  y_{ij}
  \xrightarrow[p_i k \to 0]{}
  0
  ,\qquad
  z_{ij}
  \xrightarrow[p_i k \to 0]{}
  z
  .
  \label{eq:dipsub-ff-dipvar-asymptotics}
\end{align}
The variable~$y_{ij}$ collectively characterizes the \gls{ir} limit
by~$y_{ij} \to 0$.
Moreover, with the \emph{Käll\'en function}
\begin{align}
  \lambda(x,y,z)
  =
  x^2+y^2+z^2-2xy-2xz-2yz
  ,
  \label{eq:kallen-func}
\end{align}
we introduce the symbols~\cite{dittmaier1999photonrad}
\begin{align}
  P_{ij} &= p_i+p_j+k
  ,\qquad
  \bar P_{ij}^2 = P_{ij}^2 - m_i^2 - m_j^2 - m_\gamma^2
  ,\qquad
  \lambda_{ij} = \lambda(P_{ij}^2,m_i^2,m_j^2)
  ,
  \label{eq:dipsub-ff-kinfuncs}
\end{align}
such that~$P_{ij}^2,\bar P_{ij}^2,\lambda_{ij} > 0$ in the physical \gls{ps}.
We also define the auxiliary function~\cite{dittmaier1999photonrad}
\begin{align}
  R_{ij}(y)
  &=
  \frac{\sqrt{
    \big(2 m_j^2+\bar P_{ij}^2-\bar P_{ij}^2 y\big)^2
    - 4 m_j^2 P_{ij}^2}}{\sqrt{\lambda_{ij}}}
  ,
  \label{eq:dipsub-ff-auxfuncs}
\end{align}
which is regular around $y=0$ and fulfills $R_{ij}(0) = 1$ for $m_\gamma=0$.
The mapping $\tilde \Phi_{0,ij}$ is defined by~\cite{dittmaier1999photonrad}
\begin{align}
  \tilde p_j^\mu
  &=
  \frac{\sqrt{\lambda_{ij}}}{\sqrt{\lambda\big((p_i+k)^2,P_{ij}^2,m_j^2\big)}}
  \bigg( p_j^\mu-\frac{P_{ij} p_j}{P_{ij}^2} P_{ij}^\mu \bigg)
  + \frac{P_{ij}^2+m_j^2-m_i^2}{2 P_{ij}^2} P_{ij}^\mu,
  \nonumber\\
  \tilde p_i^\mu &= P_{ij}^\mu - \tilde p_j^\mu,
  \label{eq:dipsub-ff-mapping}
\end{align}
and leaves all momenta other than $k$, $p_i$, and $p_j$ unchanged, such that
momentum conservation
$P_{ij} = p_i + p_j + k = \tilde p_i + \tilde p_j$
and the on-shell conditions
$\tilde p_i^2 = p_i^2 = m_i^2$,
$\tilde p_j^2 = p_j^2 = m_j^2$ are fulfilled.
In the soft and collinear limits, the mapping obeys
\begin{align}
  \tilde p_i
  \xrightarrow[k \to 0]{}
  p_i
  ,
  \qquad
  \tilde p_j
  \xrightarrow[k \to 0]{}
  p_j
  ,
  \qquad
  \tilde p_i
  \xrightarrow[p_i k \to 0]{}
  p_i + k
  ,
  \qquad
  \tilde p_j
  \xrightarrow[p_i k \to 0]{}
  p_j
  .
  \label{eq:dipsub-mommap-irlimits}
\end{align}

%%%%%

\paragraph{Differential subtraction function.}
We define the algebraic structure of the \gls{ff} W-boson subtraction terms via
\begin{align}
  g^{\mathrm{(sub)}}_{W j, \mu \nu}(p_i,p_j,k)
  =
  \frac{2}{(p_i k) R_{ij}(y_{ij})}
  \bigg[
    &
    \bigg(
      \frac{1}{1-z_{ij}(1-y_{ij})}
      +\frac{1}{1-(1-z_{ij})(1-y_{ij})}
      -2
      -\frac{m_i^2}{2 (p_i k)}
    \bigg)
    \nonumber\\
    &\hspace{8mm}
    \times
    \bigg(
      -g_{\mu\nu}
      +
      \frac{
        \tilde p_{i,\mu} \tilde p_{i,\nu}
      }{m_i^2}
    \bigg)
    \nonumber\\
    &{}
    +
    \bigg(
      - \frac{1}{1-(1-z_{ij})(1-y_{ij})}
      + 1
      +
      (z_{ij}-1)^2
      \frac{m_i^2}{p_i k}
    \bigg)
    \frac{
      \tilde p_{i,\mu} \tilde p_{i,\nu}
    }{m_i^2}
    \nonumber\\
    &{}
    +
    \left( (z_{ij}-1)^2 \frac{m_i^2}{p_i k} + 2 z_{ij} (z_{ij}-1) \right)
    \left(
      \frac{k_{\perp,\mu} k_{\perp,\nu}}{k_\perp^2}
      +
      \frac{1}{2}
      \tilde g_{\mathrm{L},\mu \nu}
    \right)
    \nonumber\\
    &{}
    +
    \frac{z_{ij}-1}{p_i k}
    \big(
      k_{\perp,\mu} \tilde p_{i,\nu}
      +
      \tilde p_{i,\mu} k_{\perp,\nu}
    \big)
  \bigg]
  ,
  \label{eq:dipsub-ff-wpw-gfunc}
\end{align}
which is obtained from $g^{\mathrm{(out)}}_{W,\mu \nu}$
by multiplying $1/R_{ij}(y_{ij})$, replacing
$z \to z_{ij}$, $\bar p \to \tilde p_i$, and performing the
substitutions
\begin{align}
  &
  \frac{1}{p_i k}\, k_\perp^\mu k_\perp^\nu
  \to
  \left( (z_{ij}-1)^2 \frac{m_i^2}{p_i k} + 2 z_{ij} (z_{ij}-1) \right)
  \left(
    \frac{k_\perp^\mu k_\perp^\nu}{k_\perp^2}
  +
  \frac{1}{2}
  \tilde g_\mathrm{L}^{\mu \nu}
  \right)
  ,
  \nonumber
  \\
  &
  \frac{1}{1-z_{ij}} \to \frac{1}{1-z_{ij}(1-y_{ij})}
  ,\quad
  \frac{1}{z_{ij}} \to \frac{1}{1-(1-z_{ij})(1-y_{ij})}
  .
  \label{eq:dipsub-ff-wpw-adaptions}
\end{align}
The first adaption simplifies the azimuth-averaged form of
$g^{\mathrm{(sub)}}_{W j,\mu\nu}$, as detailed
below.
We postpone the definition of the object $\tilde g_\mathrm{L}^{\mu\nu}$
to the following paragraph.
With the second adaption, we ensure
that~\eqref{eq:dipsub-ff-wpw-gfunc} reproduces the soft-photon
limit~\eqref{eq:dipsub-g-soft-cond-wpw}, because
\begin{align}
  \frac{1}{1-z_{ij}(1-y_{ij})}
  \xsim{k \to 0}
  \frac
    {p_i p_j}
    {p_i k + p_j k}
  .
  \label{eq:dipsub-ff-gfuncs-softmod}
\end{align}
The third replacement from~\eqref{eq:dipsub-ff-wpw-adaptions} is
introduced in analogy to the purely gluonic dipole terms
from~\cite{catani1996general}, where a corresponding adaption
establishes the correct limit for the emitter momentum
becoming soft, i.e.\ $p_i \to 0$, as
\begin{align}
  \frac{1}{1-(1-z_{ij})(1-y_{ij})}
  \xsim{p_i \to 0}
  \frac{p_j k}{p_i p_j + p_i k}
  .
\end{align}
This ensures that $g^{\mathrm{(sub)}}_{W j, \mu\nu}$ remains appropriate
in the limit~$M_\mathrm{W} \to 0$.

%%%%%

The precise definition of the transverse momentum $k_\perp^\mu$, given
in the Sudakov parametrization~\eqref{eq:sudakov-param-fs} of $p_i$ and
$p_j$, requires a choice of the gauge vector $n^\mu$.
Specifically, we 
choose $n^\mu=(1,\mathrm{\bf e}_{\tilde j})$ in the \glshyph{com} frame
of $P_{ij}^\mu$,
so that the 3-vectors ${\bf n}$, ${\bf p}_j$, and $\tilde{\bf p}_j$ are collinear 
in this frame. It is this choice that
simplifies the computation of the
azimuthal average of the subtraction function mentioned above.
In a general frame, the 4-vector $n^\mu$ is, thus, spanned by $\tilde p_i^\mu$
and $\tilde p_j^\mu$ and reads
\begin{align}
  n^\mu
  &=
  \frac{
      \sqrt{\lambda_{ij}} + m_i^2 - m_j^2 + P^2_{ij}
    }{
      \sqrt{\lambda_{ij} P^2_{ij}}
    }
  \,\tilde p_j^\mu
  +
  \frac{
      \sqrt{\lambda_{ij}} + m_i^2 - m_j^2 - P^2_{ij}
    }{
      \sqrt{\lambda_{ij} P^2_{ij}}
    }
  \,\tilde p_i^\mu
  \nonumber\\
  &=
  \frac{
    2 \sqrt{P_{ij}^2}
  }{
    \sqrt{\lambda\big((p_i+k)^2,P_{ij}^2,m_j^2\big)}
  }
  \,p_j^\mu
  +
  \frac{
    \sqrt{\lambda\big((p_i+k)^2,P_{ij}^2,m_j^2\big)}
    -
    m_j^2
    -
    P_{ij}^2
    +
    (p_i+k)^2
  }{
    \sqrt{\lambda\big((p_i+k)^2,P_{ij}^2,m_j^2\big)}
    \sqrt{P_{ij}^2}
  }
  \,P_{ij}^\mu
  .
  \label{eq:n-complete}
\end{align}
For a massless spectator, $n^\mu$ reduces to the simple form
\begin{align}
  n^\mu 
  \xrightarrow[m_j \to 0]{}
  \frac{2 \sqrt{P^2_{ij}}}{P^2_{ij}-m_i^2}
  \,\tilde p_j^\mu
  =
  \frac{2 \sqrt{P^2_{ij}}}{P_{ij}^2-(p_i+k)^2}
  \,p_j^\mu
  \label{eq:n-massless-spect}
  .
\end{align}
Our choice for $n^\mu$ leads to the following expressions for the
remaining variables from the Sudakov parametrization in terms of the
dipole momenta $p_i, p_j$, and $k$,
\begin{align}
  z
  &= \frac{p_i n}{\bar p n} =
  \frac{
    2
  }{
    \sqrt{\lambda\big((p_i+k)^2,P_{ij}^2,m_j^2\big)}
  }
  \left(
    p_i P_{ij}
    -
    \frac{
      \sqrt{P_{ij}^2} (m_i^2 + p_i k)
    }{\bar p n}
  \right)
  ,
  \nonumber\\
  \bar p^\mu
  &=
  p_i^\mu + k^\mu
  -
  (p_i k) \,
  \frac{n^\mu}{\bar p n}
  ,
\quad
\bar p n = \frac{1}{2\sqrt{P_{ij}^2}} 
\left[ P_{ij}^2 + (p_i + k)^2 - m_j^2 
+ \sqrt{\lambda\big((p_i+k)^2,P_{ij}^2,m_j^2\big)} \right],
  \nonumber\\
  k_\perp^\mu
  &=
  p_i^\mu
  -
  z \bar p^\mu
  +
  (z-1)
  (p_i k + m_i^2) \,
  \frac{n^\mu}{\bar p n}
  ,\qquad
  k_\perp^2 = m_i^2 (z-1)^2 + 2 z (z-1) p_i k
  ,
  \label{eq:dipsub-ff-wpw-kperp-construction}
\end{align}
which, in particular, implies $z=z_{ij}$ for $m_j=0$, 
but $z\ne z_{ij}$ otherwise.
We note that when integrating the difference $\left|\mathcal{M}_1\right|^2 -
\left|\mathcal{M}_\mathrm{sub}\right|^2$ numerically, it is important to
compute~$k_\perp^\mu$ precisely as instructed above.
In particular, this means that $z$ and $\bar p^\mu$ may \emph{not} be
replaced by~$z_{ij}$ and $\tilde p_i^\mu$, respectively.
Otherwise, inconsistencies with the analytical computation of the
integrated dipole terms, discussed below, would be introduced.

\paragraph{Integrated subtraction function.}
The \gls{ps} $[\D k]$ of the emitted photon is
defined via the
factorization~\cite{dittmaier1999photonrad}
\begin{align}
  \int \D \Phi_1
  =
  \int \D \tilde \Phi_{0,ij}
  \int [\D k(P_{ij}^2,y_{ij},z_{ij})]
  ,
  \label{eq:dipsub-ff-ps-split}
\end{align}
where $\D \tilde \Phi_{0,ij}$ denotes the \gls{ps} measure spanned by
$\tilde p_i$, $\tilde p_j$, and the remaining momenta 
that are not modified by
the mapping~\eqref{eq:dipsub-ff-mapping}.
The photon \gls{ps}, on the other hand, is explicitly parametrized
via~\cite{dittmaier1999photonrad}
\begin{align}
  \int [\D k(P_{ij}^2,y_{ij},z_{ij})]
  =
  \frac{1}{4 (2 \pi)^3}
  \frac{\bar P_{ij}^4}{\sqrt{\lambda_{ij}}}
  \int_0^{2 \pi} \D \varphi_{ij} \,
  \int_{y_1}^{y_2} \D y_{ij} \, (1-y_{ij})
  \int_{z_1(y_{ij})}^{z_2(y_{ij})} \D z_{ij}
  ,
  \label{eq:dipsub-ff-dk-measure-def}
\end{align}
with the integration boundaries
\begin{align}
  y_1
  &=
  \frac{2 m_i m_\gamma}{\bar P_{ij}^2}
  ,\qquad
  y_2
  =
  1-\frac{2 m_j \Big(\sqrt{P_{ij}^2} - m_j\Big)}{\bar P_{ij}^2}
  ,\nonumber\\
  z_{1,2}(y_{ij})
  &=
  \frac{
    (2 m_i^2 + \bar P_{ij}^2 y_{ij})(1-y_{ij})
    \mp
    \sqrt{y_{ij}^2-y_1^2} \sqrt{\lambda_{ij}\vphantom{y_{ij}^2}} R_{ij}(y_{ij})
    }{
      2 (1- y_{ij}) (m_i^2 + m_\gamma^2 + \bar P_{ij}^2 y_{ij})
    }
  .
  \label{eq:dipsub-ff-intbdy}
\end{align}
Therein, the azimuthal angle $\varphi_{ij}$ of
$\boldsymbol{p}_i$
with respect to~$\boldsymbol{p}_j$
is defined
in the \glshyph{com}
frame of $P_{ij}^\mu$.\footnotemark\ 
\footnotetext{%
  This \glshyph{com} frame always exists because $P_{ij}^2 > 0$ for finite masses
  $m_i, m_\gamma$.
}%
In this frame, our
construction~\eqref{eq:n-complete} yields\footnotemark\,
$\boldsymbol{p}_j \parallel \tilde{\boldsymbol{p}}_i \parallel \bar{\boldsymbol{p}} \parallel \boldsymbol{n}$
which greatly simplifies computing the azimuthal integral.
\footnotetext{%
  This can be seen as follows.
  First, the explicit form of the mapping~\eqref{eq:dipsub-ff-mapping} implies
  $\boldsymbol{p}_j \parallel \tilde{\boldsymbol{p}}_j$.
  Because 
  $\tilde{\boldsymbol{p}}_i \parallel \tilde{\boldsymbol{p}}_j$,
  we get
  $\boldsymbol{n} \parallel \boldsymbol{p}_j$.
  We eventually find
  $\bar{\boldsymbol{p}} \parallel \boldsymbol{p}_j$,
  since
  $(\boldsymbol{p}_i + \boldsymbol{k}) \parallel \boldsymbol{p}_j$.
}%
In fact, aligning
these vectors
with the 3-axis, using~$\bar p k_\perp = n
k_\perp =0$, and identifying
$k_\perp^2=-|\boldsymbol k_\perp|^2$, we may write
(see also~\cite{ewsplittings2025})
\begin{align}
  k_\perp^\mu
  &=
  (0,|\boldsymbol k_\perp| \cos \varphi_{ij},|\boldsymbol k_\perp| \sin \varphi_{ij},0)
  \label{eq:azavg-sudkt-form}
  .
\end{align}
Taking the average with respect to~$\varphi_{ij}$,
\begin{align}
  \langle \dots \rangle_{\varphi_{ij}}
  =
  \int_0^{2 \pi} \frac{\D \varphi_{ij}}{2 \pi} \dots
  ,
  \label{eq:azavg-def}
\end{align}
yields
\begin{align}
  \langle k_{\perp}^\mu \rangle_{\varphi_{ij}}
  =0
  .
  \label{eq:azavg-kt}
\end{align}
On the other hand, we find
\begin{align}
  \langle
    k_\perp^\mu k_\perp^\nu
  \rangle_{\varphi_{ij}}
  =
  -
  \frac{k_\perp^2}{2}
  \left(
    \tilde{\varepsilon}_+^{\mu}
    \tilde{\varepsilon}_+^{\nu \ast}
    +
    \tilde{\varepsilon}_-^{\mu}
    \tilde{\varepsilon}_-^{\nu \ast}
  \right)
  \label{eq:azavg-ktmuktnu-av}
  ,
\end{align}
with transverse polarization vectors
\begin{align}
  \tilde{\varepsilon}_\pm^\mu
  =
  s_\pm
  \left(0,\frac{1}{\sqrt{2}},\frac{\pm \imagi}{\sqrt{2}},0\right)
  ,
  \label{eq:eps-tilde-def}
\end{align}
where $s_\pm$ are phase factors obeying $s_+ s_- = 1$.
Defining
\begin{align}
  \tilde g_\mathrm{T}^{\mu\nu}
  &=
  -
  \big(
    \tilde{\varepsilon}_+^{\mu}
    \tilde{\varepsilon}_+^{\nu \ast}
    +
    \tilde{\varepsilon}_-^{\mu}
    \tilde{\varepsilon}_-^{\nu \ast}
  \big)
  ,\nonumber\\
  \tilde g_\mathrm{L}^{\mu\nu}
  &=
  g^{\mu\nu}
  -
  \tilde g_\mathrm{T}^{\mu\nu}
  =
  \frac{
    \tilde p_i^\mu
    n^\nu
    +
    n^\mu
    \tilde p_i^\nu
  }{\tilde p_i n}
  -
  \frac{
    m_i^2
    n^\mu
    n^\nu
  }{(\tilde p_i n)^2}
  ,
  \qquad
  \tilde p_i n
  =
  \frac{
      \sqrt{\lambda_{ij}} + m_i^2 - m_j^2 + P^2_{ij}
    }{
      2 \sqrt{P^2_{ij}}
    }
  ,
  \label{eq:azavg-gt-gl-def}
\end{align}
we get
\begin{align}
  \langle
    k_\perp^\mu k_\perp^\nu
  \rangle_{\varphi_{ij}}
  +
  \frac{k_\perp^2}{2}
  \tilde g_\mathrm{L}^{\mu \nu}
  =
  \frac{k_\perp^2}{2}
  g^{\mu\nu}
  .
  \label{eq:azavg-adapted-ktmuktnu-av-ff}
\end{align}
Per the first adaption in~\eqref{eq:dipsub-ff-wpw-adaptions}, this
implies that the azimuth-averaged form of the function~\eqref{eq:dipsub-ff-wpw-gfunc}
only depends on the Lorentz structures $g^{\mu\nu}$
and $\tilde p_i^\mu \tilde p_i^\nu$.
Thus, we can write
\begin{align}
  \langle
    g^{\mathrm{(sub)}}_{W j, \mu \nu}
    (p_i,p_j,k)
  \rangle_{\varphi_{ij}}
  =
  \bar g^{\mathrm{(sub)}}_{W j, \mathrm{W}} (p_i,p_j,k)
  \bigg(
    -g_{\mu\nu}
    +
    \frac{
      \tilde p_{i,\mu} \tilde p_{i,\nu}
    }{m_i^2}
  \bigg)
  +
  \bar g^{\mathrm{(sub)}}_{W j, \mathrm{G}} (p_i,p_j,k)
  \frac{
    \tilde p_{i,\mu} \tilde p_{i,\nu}
  }{m_i^2}
  ,
  \label{eq:dipsub-ff-wpw-gfunc-azavg}
\end{align}
with
\begin{align}
  \bar g^{\mathrm{(sub)}}_{W j,\mathrm{W}} (p_i,p_j,k)
  =
  \frac{1}{(p_i k) R_{ij}(y_{ij})}
  \bigg(
    &{}
    \frac{2}{1-z_{ij}(1-y_{ij})}
    +\frac{2}{1-(1-z_{ij})(1-y_{ij})}
    -4
    +2 z_{ij}
    -2 z_{ij}^2
  \nonumber\\*
  &{}
    -
    (2 - 2 z_{ij} + z_{ij}^2)
    \frac{m_i^2}{p_i k}
  \bigg)
  ,
  \nonumber\\
  \bar g^{\mathrm{(sub)}}_{W j,\mathrm{G}} (p_i,p_j,k)
  =
  \frac{-1}{(p_i k) R_{ij}(y_{ij})}
  \bigg(
    &
    \frac{2}{1-(1-z_{ij})(1-y_{ij})}
    - 2
    + 2 z_{ij}
    - 2 z_{ij}^2
    - 3
    (z_{ij}-1)^2
    \frac{m_i^2}{p_i k}
  \bigg)
  .
  \label{eq:dipsub-ff-wpw-gfunc-azavg-auxfunc}
\end{align}
Accordingly, we define
\begin{align}
  G^{\mathrm{(sub)}}_{W j,X}(P_{ij}^2)
  &=
  \frac{\bar P_{ij}^4}{2 \sqrt{\lambda_{ij}}}
  \int_{y_1}^{y_2} \D y_{ij} \, (1-y_{ij})
  \int_{z_1(y_{ij})}^{z_2(y_{ij})} \D z_{ij} \,
  \bar{g}^{\mathrm{(sub)}}_{W j,X}(p_i,p_j,k)
  ,
\quad X=\mathrm{W},\mathrm{G},
  \label{eq:dipsub-ff-wpw-cap-g-def}
\end{align}
so that the integrated contribution to the subtraction function becomes
\begin{align}
  \int \D \Phi_1 \,
  \left|\mathcal{M}_{\mathrm{sub},W j}(\Phi_1)\right|^2
  =
  -
  \frac{\alpha}{2 \pi}
  \sigma^\mathrm{ph}_i
  Q^\mathrm{ph}_i
  \sigma^\mathrm{ph}_j
  Q^\mathrm{ph}_j
  \,
  \int \D \tilde \Phi_{0,ij} \,
  \Big(
    &
    G^\mathrm{(sub)}_{W j,\mathrm{W}}(P_{ij}^2)
    \left|\mathcal{M}_{\mathrm{W},0}(\tilde p_i, \tilde p_j)\right|^2
    \nonumber\\
    &{}
    +
    G^\mathrm{(sub)}_{W j,\mathrm{G}}(P_{ij}^2)
    \left|\mathcal{M}_{\mathrm{G},0}(\tilde p_i, \tilde p_j)\right|^2
  \Big)
  .
  \label{eq:dipsub-ff-wpw-msubij-int}
\end{align}
The squared matrix element for the hard process without the external
photon is denoted by $\left|\mathcal{M}_{\mathrm{W},0}\right|^2$,
while~$\left|\mathcal{M}_{\mathrm{G},0}\right|^2$ corresponds to the hard process
obtained by additionally replacing the W boson with the associated
would-be Goldstone boson.
We note that this formula
can be evaluated straightforwardly in arbitrary frames, because
$\left|\mathcal{M}_{\mathrm{W},0}\right|^2$ is summed over all
(transverse and longitudinal) polarizations of the W boson
and because the Goldstone-boson amplitude $\mathcal{M}_{\mathrm{G},0}$
is Lorentz invariant.\footnotemark\ 
We stress that the achieved simplicity 
is a result of the first redefinition
in~\eqref{eq:dipsub-ff-wpw-adaptions};
otherwise, transverse polarization vectors would remain in the result.
On the other hand, both the differential subtraction
terms and the integrated
counterparts~\eqref{eq:dipsub-ff-wpw-msubij-int} depend on the chosen
gauge.
\footnotetext{%
  Replacing the Goldstone-boson amplitude $\mathcal{M}_{\mathrm{G},0}$
  by the physical amplitude $\mathcal{M}_{\mathrm{W_L},0}$ with a longitudinally
  polarized W~boson would eliminate the gauge dependence, but introduce some
  dependence on the Lorentz frame, because
  whether a massive particle is in a helicity eigenstate depends on the
  reference frame.
  Frame dependences should be avoided
  in the definition of subtraction functions as much as possible.
}
This does not pose a problem for the validity of the subtraction
formalism, because the differential and integrated subtraction terms
cancel in the subtraction
formula~\eqref{eq:dipsub-master-formula-1} for \sigR.\footnotemark\
\footnotetext{%
  Moreover, in the soft and collinear limits, gauge invariance of the
  differential subtraction
  function~$\left|\mathcal{M}_\mathrm{sub}\right|^2$ is asymptotically
  restored, because the latter approaches the gauge-invariant squared matrix
  element~$\left|\mathcal{M}_1\right|^2$.
}

%%%%%

The integrals in~\eqref{eq:dipsub-ff-wpw-cap-g-def} are complicated and
can be computed with the techniques outlined in Appendix~C
of~\cite{dittmaier1999photonrad}.
We obtain
\begin{align}
  G^\mathrm{(sub)}_{W j,\mathrm{W}}(P_{ij}^2)
  ={}&
  \frac{\bar P_{ij}^2}{\sqrt{\lambda_{ij}}}
  \bigg[
    \ln(a_1) \ln\bigg(\frac{m_\gamma^2 m_j^2}{a_2 \lambda_{ij}}\bigg)
    + 2 \Li_2(a_1)
    + 8 \Li_2\bigg(-\sqrt{\frac{a_2}{a_1}}\bigg)
    + \ln^2(a_1)
  \nonumber\\
  &{}
    + \ln^2(a_2)
    + \pi^2
    + A(P_{ij})
  \bigg]
  + \ln \bigg(\frac{m_\gamma^2}{m_i^2}\bigg)
  - 2 \ln (1-a_3^2)
  + \frac{22}{3} \ln(a_3)
  \nonumber\\
  &{}
  + \frac{2 a_3^2 m_j^2}{3 \Big(m_j + \sqrt{P^2_{ij}}\Big)^2}
    \ln\bigg(\frac{2 a_3 m_i m_j}{\bar P_{ij}^2}\bigg)
  + \frac{a_3^2 \sqrt{P^2_{ij}} + m_j}{3 \Big(m_j + \sqrt{P^2_{ij}}\Big)}
  + \frac{5}{3}
  ,
  \nonumber\\
  G^\mathrm{(sub)}_{W j,\mathrm{G}}(P_{ij}^2)
  ={}&
  -
  \frac{\bar P_{ij}^2}{\sqrt{\lambda_{ij}}}
  \bigg[
    4 \Li_2\bigg(-\sqrt{\frac{a_2}{a_1}}\bigg)
    + 4 \Li_2(-\sqrt{a_1 a_2}) 
    + \frac{1}{2} \ln^2(a_1)
  \nonumber\\
  &{}
    + \ln^2(a_2)
    + \frac{4}{3} \pi^2
    + A(P_{ij})
  \bigg]
  - \frac{10}{3} \ln(a_3)
  \nonumber\\
  &{}
  + \frac{
      2 a_3^2 m_j^2
      (\bar P_{ij}^2 - 3 m_i^2)
    }{
      3
      \Big(\sqrt{P^2_{ij}}+m_j\Big)^3
      \Big(\sqrt{P^2_{ij}}-m_j\Big)
    }
    \ln\bigg(\frac{2 a_3 m_i m_j}{\bar P_{ij}^2}\bigg)
  \nonumber\\
  &{}
  + (1-a_3^2)
    \Vast[
      \frac{
        2 a_3^2
        \Big(2 m_j^2 - 3 m_j \sqrt{P_{ij}^2}-P_{ij}^2\Big)
      }{
        3 \Big(m_j + \sqrt{P_{ij}^2}\Big)^2
      }
      -
      \frac{
        m_j
      }{
        3 \Big(m_j + \sqrt{P_{ij}^2}\Big)
      }
      +
      1
    \Vast]
  ,
  \label{eq:dipsub-ff-wpw-cap-g-res}
\end{align}
with the abbreviations~\cite{dittmaier1999photonrad}
\begin{align}
  a_1
  =
  \frac
    {\bar P_{ij}^2 + 2 m_i^2 - \sqrt{\lambda_{ij}}}
    {\bar P_{ij}^2 + 2 m_i^2 + \sqrt{\lambda_{ij}}}
  ,\qquad
  a_2
  =
  \frac
    {\bar P_{ij}^2 - \sqrt{\lambda_{ij}}}
    {\bar P_{ij}^2 + \sqrt{\lambda_{ij}}}
  ,\qquad
  a_3
  =
  \frac{m_i}{\sqrt{P_{ij}^2}-m_j}
  ,
  \label{eq:dipsub-ff-wpw-cap-g-res-abb}
\end{align}
and the shorthand
\begin{align}
  A(P_{ij})
  =
  &{}
  -
  \frac{1}{2}
  \vast(
    \pi
    - 2 \arctan
      \vast(
        \frac{
          m_i (2 m_j^2 + \bar P_{ij}^2)
        }{
          \sqrt{\lambda_{ij}(m_j^2 + \bar P_{ij}^2)}
        }
      \vast)
  \vast)^2
  \nonumber\\
  &{}
  +
  8 \R \Li_2
  \vast(
    -\frac{
      m_i (2 m_j^2 + \bar P_{ij}^2)
      +
      \imagi \sqrt{\lambda_{ij} (m_j^2 + \bar P_{ij}^2)}
    }{
      \sqrt{a_2 P_{ij}^2} \bar P_{ij}^2
    }
  \vast)
  .
\end{align} 
The results~\eqref{eq:dipsub-ff-wpw-cap-g-res},
which implicitly assume $m_\gamma \ll m_i, m_j$,
are well behaved in the
limit of a massless spectator, $m_j \to 0$.
We find
\begin{align}
  G^\mathrm{(sub)}_{W j,\mathrm{W}}(P_{ij}^2)
  \Big|_{m_j=0}
  ={}&
  \ln\bigg(\frac{m_\gamma^2}{P_{ij}^2}\bigg)
  \bigg(1+\ln\bigg(\frac{m_i^2}{P_{ij}^2}\bigg)\bigg)
  +
  2 \Li_2\bigg(\frac{m_i^2}{P_{ij}^2}\bigg)
  -
  2 \ln\bigg(1-\frac{m_i^2}{P_{ij}^2}\bigg)
  +
  \frac{8}{3} \ln\bigg(\frac{m_i^2}{P_{ij}^2}\bigg)
  \nonumber\\
  &{}+
  2
  \vast(
    \arctan\vast(\frac{m_i}{\sqrt{\bar{P}_{ij}^2}}\vast)
    -
    \frac{\pi}{2}
  \vast)^2
  +
  \frac{m_i^2}{3 P_{ij}^2}
  -
  \frac{\pi^2}{3}
  +
  \frac{5}{3}
  ,
  \nonumber\\
  G^\mathrm{(sub)}_{W j,\mathrm{G}}(P_{ij}^2)
  \Big|_{m_j=0}
  ={}&
  -\frac{1}{2}
  \ln^2\bigg(\frac{m_i^2}{P_{ij}^2}\bigg)
  -
  \frac{5}{3}
  \ln\bigg(\frac{m_i^2}{P_{ij}^2}\bigg)
  - 2
  \vast(
    \arctan\vast(\frac{m_i}{\sqrt{\bar{P}_{ij}^2}}\vast)
    -
    \frac{\pi}{2}
  \vast)^2
  \nonumber\\
  &{}
  + \frac{\bar P_{ij}^2}{P_{ij}^2}\left(1 - \frac{2m_i^2}{3P_{ij}^2}\right)
  .
  \label{eq:dipsub-ff-wpw-cap-g-res-mk0}
\end{align}

\subsection{Final-state emitter and initial-state spectator}
\label{sect:dipsub-wpw-fi}
\paragraph{Kinematics.}
Similar to the \gls{ff} case, the kinematic setup for a W-boson
emitter~$i$ and an \gls{is} spectator~$a$ directly follows the
construction of the corresponding fermion dipole terms
from~\cite{dittmaier1999photonrad}.
For simplicity and due to phenomenological relevance, we only consider
massless spectators with $m_a=0$.
This is possible because the \gls{fi} dipole terms do not contain
singularities related to the spectator~$a$ and because all \gls{is}
particles may be considered as light when \gls{ew} corrections for
$\mathrm{e}^+\mathrm{e}^-$ or
hadron collisions are computed.\footnotemark\
\footnotetext{%
The construction of a subtraction function for the
case of a (massive) particle decay with a W~boson in the final state
can be treated as described in \cite{Basso:2015gca} for fermions.}
The definitions from below are straightforwardly obtained by taking the
limit $m_a \to 0$ of the corresponding formulas
in~\cite{dittmaier1999photonrad}, where the general situation
with $m_a \neq 0$ is considered.\footnotemark\
\footnotetext{%
  As described in detail in~\cite{dittmaier1999photonrad}, the case $m_a
  \neq 0$ presents several complications which are absent for $m_a=0$.
  The dipole subtraction formalism for light \gls{is} particles is
  therefore considerably simpler than the general case.
}%

%%%%%

First, we define the dipole variables~\cite{catani1996general,dittmaier1999photonrad,catani2002massivedipole}
\begin{align}
  x_{ia} = \frac{p_a p_i + p_a k - p_i k}{p_a p_i + p_a k}
  ,\qquad
  z_{ia} = \frac{p_a p_i}{p_a p_i + p_a k}
  ,
  \label{eq:dipsub-fi-dipvar}
\end{align}
with the asymptotic behavior
\begin{align}
  x_{ia}
  \xrightarrow[k \to 0]{}
  1
  ,\qquad
  z_{ia}
  &\xrightarrow[k \to 0]{}
  1
  ,\qquad
  x_{ia}
  \xrightarrow[p_i k \to 0]{}
  1
  ,\qquad
  z_{ia}
  \xrightarrow[p_i k \to 0]{}
  z
  \label{eq:dipsub-fi-dipvar-asymptotics}
\end{align}
in the \gls{ir} limits.
The mapping $\tilde \Phi_{0,ia}$ is defined by modifying the
momenta $k$, $p_i$, and $p_a$ only,
\begin{align}
  \tilde p_i^\mu
  =
  p_i^\mu
  +k^\mu
  -
  (1-x_{ia})
  p_a^\mu
  ,\qquad
  \tilde p_a^\mu
  =
  x_{ia}
  p_a^\mu
  .
  \label{eq:dipsub-fi-mapping}
\end{align}
This fulfills the mass-shell conditions
$\tilde p_i^2 = p_i^2 = m_i^2$
and
$\tilde p_a^2 = p_a^2 = m_a^2 =0$
as well as
total momentum conservation
$P_{ia} = p_i + k - p_a = \tilde p_i - \tilde p_a$.
We define
\begin{align}
  \bar{P}_{ia}^2 = P_{ia}^2 - m_i^2 - m_\gamma^2
\end{align}
and note that~$\bar{P}^2_{ia}<P^2_{ia}\leq0$ for massless incoming particles.
\paragraph{Differential subtraction function.}
We define 
\begin{align}
  g^{\mathrm{(sub)}}_{W a, \mu \nu}(p_i,p_a,k)
  =
  \frac{2}{(p_i k) x_{ia}}
  \bigg[
    &
    \bigg(
      \frac{1}{2-x_{ia}-z_{ia}}
      +\frac{1}{1-x_{ia}+z_{ia}}
      -2
      -\frac{m_i^2}{2 (p_i k)}
    \bigg)
    \nonumber\\
    &\hspace{8mm}
    \times
    \bigg(
      -g_{\mu\nu}
      +
      \frac{
        \tilde p_{i,\mu} \tilde p_{i,\nu}
      }{m_i^2}
    \bigg)
    \nonumber\\
    &{}
    +
    \bigg(
      - \frac{1}{1-x_{ia}+z_{ia}}
      + 1
      +
      (z_{ia}-1)^2
      \frac{m_i^2}{p_i k}
    \bigg)
    \frac{
      \tilde p_{i,\mu} \tilde p_{i,\nu}
    }{m_i^2}
    \nonumber\\
    &{}
    +
    \frac{1}{p_i k}
    \left(
      k_{\perp,\mu} k_{\perp,\nu}
      +
      \frac{k_\perp^2}{2}
      \tilde g_\mathrm{L, \mu \nu}
    \right)
    +
    \frac{z_{ia}-1}{p_i k}
    \big(
      k_{\perp,\mu} \tilde p_{i,\nu}
      +
      \tilde p_{i,\mu} k_{\perp,\nu}
    \big)
  \bigg]
  ,
  \label{eq:dipsub-fi-wpw-gfunc}
\end{align}
obtained from $g^{\mathrm{(out)}}_{W,\mu \nu}$
by multiplying 
with~$1/x_{ia}$, replacing $z \to
z_{ia}$, $\bar p \to \tilde p_i$, and substituting
\begin{align}
  k_\perp^\mu k_\perp^\nu
  \to
  k_\perp^\mu k_\perp^\nu
  +
  \frac{k_\perp^2}{2}
  \tilde g_\mathrm{L}^{\mu \nu}
  ,\quad
  \frac{1}{1-z_{ia}} \to \frac{1}{2-x_{ia}-z_{ia}}
  ,\quad
  \frac{1}{z_{ia}} \to \frac{1}{1-x_{ia}+z_{ia}}
  .
  \label{eq:dipsub-fi-wpw-adaptions}
\end{align}
Again, the first modification simplifies the azimuth-averaged form of
$g^{\mathrm{(sub)}}_{W a, \mu \nu}$, with $\tilde g_\mathrm{L}^{\mu
\nu}$ defined in the following paragraph.
The second adaption ensures the proper
asymptotic behavior for $k\to0$,
\begin{align}
  \frac{1}{2-x_{ia}-z_{ia}}
  \xsim{k \to 0}
  \frac
    {p_a p_i}
    {p_a k + p_i k}
  ,
  \label{eq:dipsub-fi-gfuncs-softmod}
\end{align}
while the third replacement is introduced in analogy to the gluon dipole
terms from~\cite{catani1996general}, with
\begin{align}
  \frac{1}{1-x_{ia}+z_{ia}}
  \xsim{p_i \to 0}
  \frac{p_a k}{p_i p_a + p_i k}
  .
\end{align}
Owing to $p_a^2=m_a^2=0$, we can choose $n^\mu\propto p^\mu_a\propto \tilde p^\mu_a$,
singling out the beam axis. Specifically, we pick
\begin{align}
  n^\mu 
  =
  \frac{2 \sqrt{-P^2_{ia}}}{P^2_{ia}-m_i^2} \,
  \tilde p_a^\mu
  =
  \frac{2 \sqrt{-P^2_{ia}}}{P^2_{ia}-(p_i+k)^2} \,
  p_a^\mu
  ,
\end{align}
so that the vectors $\bar p^\mu$ and $k_\perp^\mu$ may be evaluated
via~\eqref{eq:dipsub-ff-wpw-kperp-construction}, but with
\begin{align}
  z
  &=
  \frac{p_i n}{p_i n + k n}
  =
  \frac{
      2 (p_i p_a)
    }{
      (p_i+k)^2-P_{ia}^2
    }
  = z_{ia}
  .
  \label{eq:dipsub-fi-wpw-z-construction}
\end{align}
In particular, we get $\bar p^\mu = \tilde p^\mu_i$.

\paragraph{Integrated subtraction function.}

The separation~\eqref{eq:ps-fact}
of the \gls{ps} integral
$\int \D \Phi_1$
into integrals over
the $n$-particle \gls{ps} measure $\D \Tilde \Phi_{0,i a}$
and the photonic \gls{ps} measure $[\D k]$
is more intricate than in the \gls{ff} case.
With $\tilde \Phi_{0,i a}$, we denote the \gls{ps} spanned by
$\tilde p_a$, $\tilde p_i$, and all momenta not modified by the
mapping~\eqref{eq:dipsub-fi-mapping}.
Writing the second incoming momentum in $\Phi_1$ as $p_b$,
the mapping~\eqref{eq:dipsub-fi-mapping} reduces the squared
\glshyph{com} energy
$s = 2 (p_a p_b)$ of $\Phi_1$ to the squared
\glshyph{com} energy $\tilde s (x_{ia}) = 2 (\tilde p_a p_b) = x_{ia} s$
of $\tilde \Phi_{0,i a}$.
Thus, the latter \gls{ps}
explicitly depends on $x_{ia}$,
and the factorization~\eqref{eq:ps-fact} takes the form of a
convolution
over $x$, which plays the role of $x_{ia}$~\cite{dittmaier1999photonrad},
\begin{align}
  \int \D \Phi_1
  =
  \int_{0}^{x_1} \D x \,
  \int \D \tilde \Phi_{0,ia}(x)
  \int [\D k (P_{ia}^2, x, z_{ia})].
  \label{eq:dipsub-fi-ps-split}
\end{align}
Here we made the $x$-dependence in
the measure
$\D \tilde \Phi_{0,ia}(x)$
and in the integral
\begin{align}
  \int [\D k (P_{ia}^2, x, z_{ia})]
  =
  \frac{1}{4 (2 \pi)^3}
  \frac{-\bar P_{ia}^2}{x}
  \int_{z_1(x)}^{z_2(x)} \D z_{ia} \,
  \int_0^{2\pi} \D \varphi_\gamma
  \label{eq:dipsub-fi-dk-measure-def}
\end{align}
explicit.
The azimuthal angle $\varphi_\gamma$ of the photon is defined
in the \glshyph{com}
frame of $p_i+k$,
and~$\bar P_{ia}^2 = P_{ia}^2 - m_i^2 - m_\gamma^2$
with~$\bar P_{ia}^2 < 0$.
The $x$-dependent boundaries for the $z$-integral read
\begin{align}
  z_{1,2}(x)
  =
  \frac{
    \big[ \bar P_{ia}^2 - x (\bar P_{ia}^2 + 2 m_i^2) \big]
    \pm
    \sqrt{\bar P_{ia}^4 (1-x)^2 - 4 m_i^2 m_\gamma^2 x^2}
  }{
    2 \big[\bar P_{ia}^2 - x P_{ia}^2\big]
  }
  ,
  \label{eq:dipsub-fi-intbdy-z}
\end{align}
and the upper $x$-integration boundary
\begin{align}
  x_1
  =
  \frac{\bar P_{ia}^2}{\bar P_{ia}^2 - 2 m_i m_\gamma}
  =
  1 - \frac{2 m_i m_\gamma}{|\bar P_{ia}^2|}
  +\orderof{m_\gamma^2}
  \label{eq:dipsub-fi-intbdy-x}
\end{align}
is found by solving~$z_1(x_1) = z_2(x_1)$ for $x_1$.

%%%%%

Again, our construction of $g^{\mathrm{(sub)}}_{W a, \mu \nu}$ and
$k_\perp^\mu$ simplifies the computation of the azimuthal integral
in~\eqref{eq:dipsub-fi-dk-measure-def}.
In the \glshyph{com} frame of $p_i+k$, we have $\boldsymbol{p}_a
\parallel \tilde{\boldsymbol{p}}_i \parallel \bar{\boldsymbol{p}}
\parallel \boldsymbol{n}$.
Aligning these vectors with the 3-axis allows us to copy the
definitions~\eqref{eq:azavg-sudkt-form}--\eqref{eq:eps-tilde-def} from
the \gls{ff} case, after taking $\varphi_{ij} \to \varphi_\gamma$.
Once more, we obtain
\begin{align}
  \langle
    k_\perp^\mu k_\perp^\nu
  \rangle_{\varphi_\gamma}
  +
  \frac{k_\perp^2}{2}
  \tilde g_\mathrm{L}^{\mu \nu}
  =
  \frac{k_\perp^2}{2}
  g^{\mu\nu}
  ,
  \label{eq:azavg-adapted-ktmuktnu-av-fi}
\end{align}
where $\tilde g_\mathrm{L}^{\mu\nu}$ is defined as in the first equation of the
second line of~\eqref{eq:azavg-gt-gl-def}, but computed with
\begin{align}
  \tilde p_i n
  =
  - \sqrt{-P_{ia}^2}
  ,
\end{align}
or simply replacing $n^\mu\to \tilde p_a$ or $n^\mu\to p_a$.
Similar to the \gls{ff} case, we arrive at
\begin{align}
  \langle
    g^{\mathrm{(sub)}}_{W a, \mu \nu}
    (p_i,p_a,k)
  \rangle_{\varphi_\gamma}
  =
  \bar g^{\mathrm{(sub)}}_{W a, \mathrm{W}} (p_i,p_a,k)
  \bigg(
    -g_{\mu\nu}
    +
    \frac{
      \tilde p_{i,\mu} \tilde p_{i,\nu}
    }{m_i^2}
  \bigg)
  +
  \bar g^{\mathrm{(sub)}}_{W a, \mathrm{G}} (p_i,p_a,k)
  \frac{
    \tilde p_{i,\mu} \tilde p_{i,\nu}
  }{m_i^2}
  ,
  \label{eq:dipsub-fi-wpw-gfunc-azavg}
\end{align}
with
\begin{align}
  \bar g^{\mathrm{(sub)}}_{W a,\mathrm{W}} (p_i,p_a,k)
  =
  \frac{1}{(p_i k) x_{ia}}
  \bigg(
    &{}
    \frac{2}{2-x_{ia}-z_{ia}}
    +\frac{2}{1-x_{ia}+z_{ia}}
    -4
    +2 z_{ia} (1-z_{ia})
    \nonumber\\
    &{}
    -(2 - 2 z_{ia} + z_{ia}^2)
    \frac{m_i^2}{p_i k}
  \bigg)
  ,
  \nonumber\\
  \bar g^{\mathrm{(sub)}}_{W a,\mathrm{G}} (p_i,p_a,k)
  =
  \frac{-1}{(p_i k) x_{ia}}
  \bigg(
    &
    \frac{2}{1-x_{ia}+z_{ia}}
    - 2
    + 2 z_{ia} (1-z_{ia})
    - 3
    (z_{ia}-1)^2
    \frac{m_i^2}{p_i k}
  \bigg)
  ,
  \label{eq:dipsub-fi-wpw-gfunc-azavg-auxfunc}
\end{align}
and we define
\begin{align}
  \mathcal{G}^{\mathrm{(sub)}}_{W a,X}
  (P_{ia}^2,x_{ia})
  &=
  \frac{- \bar P_{ia}^2}{2}
  \int_{z_1(x_{ia})}^{z_2(x_{ia})} \D z_{ia} \,
  \bar g^{\mathrm{(sub)}}_{W a,X}(p_i,p_a,k) ,
  \quad X=\mathrm{W},\mathrm{G} .
  \label{eq:dipsub-fi-wpw-squigg-g-def}
\end{align}
As in \cite{catani1996general,dittmaier1999photonrad,catani2002massivedipole},
the endpoint singularity at 
$x_{ia}=x_1$ is split off
by a plus prescription when computing the convolution over $x$ in $\int \D \Phi_1 \,
\left|\mathcal{M}_{\mathrm{sub},W a}(\Phi_1)\right|^2$ numerically,
so that
the integration over $z_{ia}$ can be
carried out with $m_\gamma=0$ and the simple boundaries
\begin{align}
  x_1=1, \qquad
  z_1(x)
  =
  \frac{m_i^2 x}{m_i^2 + P_{ia}^2 (x-1)}
  ,\qquad
  z_2 = 1
  .
  \label{eq:dipsub-fi-intbdy-z-simp}
\end{align}
The result of this integration over $z_{ia}$ is
\begin{align}
  \mathcal{G}^{\mathrm{(sub)}}_{W a,\mathrm{W}} (P_{ia}^2,x)
  ={}&
  \frac{2}{1-x} \ln \bigg[ \frac{ 2-x-z_1(x) }{ 1-x+z_1(x) } \bigg]
  + \frac{2}{1-x} \ln \bigg[ \frac{ 2-x }{ 1-x } \bigg]
  - \frac{2}{1-x}
    \nonumber\\
    & {}
  -\frac{2\bar P_{ia}^2}{\bar P_{ia}^2 - P_{ia}^2 x}
  +\frac{\bar P_{ia}^4(1-x)}{3(\bar P_{ia}^2 - P_{ia}^2 x)^2}
  ,
  \nonumber\\[.5em]
  \mathcal{G}^{\mathrm{(sub)}}_{W a,\mathrm{G}} (P_{ia}^2,x)
  ={}&
  \frac{2}{1-x} \ln \bigg[ \frac{ 1-x+z_1(x) }{ 2-x } \bigg]
  +\frac{5}{3(1-x)} 
    \nonumber\\
    & {}
  -\frac{3m_i^4 x^2}{(1-x)(\bar P_{ia}^2 - P_{ia}^2 x)^2}
  -\frac{4m_i^6 x^3}{3(1-x)(\bar P_{ia}^2 - P_{ia}^2 x)^3}
  .
  \label{eq:dipsub-fi-wpw-squigg-g-explicit}
\end{align}
The plus prescription rewrites the integrated contribution for the considered dipole term as
\begin{alignat}{5}
  &\int \D \Phi_1 \,
  \left|\mathcal{M}_{\mathrm{sub},W a}(\Phi_1)\right|^2
  \hspace{-\linewidth}
  \nonumber\\*
  &=
  -
  \frac{\alpha}{2 \pi}
  \sigma^\mathrm{ph}_a
  Q^\mathrm{ph}_a
  \sigma^\mathrm{ph}_i
  Q^\mathrm{ph}_i
  \,
  \bigg\{
    &&
    \int_{0}^1 \D x \,
    \begin{aligned}[t]
      \bigg[
        &
        \int \D \tilde \Phi_{0,ia} (P_{ia}^2,x) \,
        \frac{1}{x}
        \hspace{-2.5mm}
        \begin{aligned}[t]
        \Big(
          &
          \mathcal{G}^{\mathrm{(sub)}}_{W a,\mathrm{W}} (P_{ia}^2,x)
          \left|\mathcal{M}_{\mathrm{W},0}\big(x p_a + P_{ia}, x p_a\big)\right|^2
          \nonumber\\
          {}+{}&
          \mathcal{G}^{\mathrm{(sub)}}_{W a,\mathrm{G}} (P_{ia}^2,x)
          \left|\mathcal{M}_{\mathrm{G},0}\big(x p_a + P_{ia}, x p_a\big)\right|^2
        \Big)
        \end{aligned}
        \\
        &{}
        -
        \int \D \tilde \Phi_{0,ia} (P_{ia}^2,1) \,
        \hspace{-3mm}
        \begin{aligned}[t]
        \Big(
          &
          \mathcal{G}^{\mathrm{(sub)}}_{W a,\mathrm{W}} (P_{ia}^2,x)
          \left|\mathcal{M}_{\mathrm{W},0}\big(p_a + P_{ia}, p_a\big)\right|^2
          \nonumber\\
          {}+{}&
          \mathcal{G}^{\mathrm{(sub)}}_{W a,\mathrm{G}} (P_{ia}^2,x)
          \left|\mathcal{M}_{\mathrm{G},0}\big(p_a + P_{ia}, p_a\big)\right|^2
        \Big)
      \bigg]
      \end{aligned}
    \end{aligned}
  \nonumber\\
    &&&+
    \int \D \tilde \Phi_{0,ia} (P_{ia}^2,1) \,
    \Big(
      G^{\mathrm{(sub)}}_{W a,\mathrm{W}}
      (P_{ia}^2)
      \left|\mathcal{M}_{\mathrm{W},0}\big(p_a + P_{ia}, p_a\big)\right|^2
  \hspace{-\linewidth}
  \nonumber\\
      &&&
      \hspace{36.5mm}
      +
      G^{\mathrm{(sub)}}_{W a,\mathrm{G}}
      (P_{ia}^2)
      \left|\mathcal{M}_{\mathrm{G},0}\big(p_a + P_{ia}, p_a\big)\right|^2
    \Big)
  \bigg\}
  ,
  \label{eq:dipsub-fi-wpw-msubia-int-plusdist}
\end{alignat}
with the endpoint contributions
\begin{align}
  G^{\mathrm{(sub)}}_{W a,X}
  (P_{ia}^2)
  =
  \int_{0}^{x_1} \D x \,
  \mathcal{G}^{\mathrm{(sub)}}_{W a,X}
  (P_{ia}^2,x)
  ,
  \quad X=\mathrm{W},\mathrm{G}.
  \label{eq:dipsub-fi-wpw-cap-g-def}
\end{align}
The analytical computation of the endpoint integrals
in~\eqref{eq:dipsub-fi-wpw-cap-g-def} with $m_\gamma \neq 0$ is
non-trivial and yields
\begin{align}
  G^\mathrm{(sub)}_{W a,\mathrm{W}}(P_{ia}^2)
  ={}&
  \ln\bigg(\frac{-\bar P_{ia}^2}{m_\gamma^2}\bigg)
    \ln\bigg(1-\frac{\bar P_{ia}^2}{m_i^2}\bigg)
  + 2 \ln\bigg(-\frac{m_\gamma m_i}{\bar P_{ia}^2}\bigg)
  +\Li_2\bigg(\frac{P_{ia}^2}{\bar P_{ia}^2}\bigg)
  -2 \Li_2\bigg(\frac{P_{ia}^2}{P_{ia}^2 - 2 m_i^2}\bigg)
  \nonumber\\
  &{}
  + \frac{1}{2} \ln^2\bigg(1-\frac{m_i^2}{\bar P_{ia}^2}\bigg)
  + \frac{\bar P_{ia}^2 (5 P_{ia}^2 + m_i^2)}{3 P_{ia}^4}
    \ln\bigg(-\frac{m_i^2}{\bar P_{ia}^2}\bigg)
  -\frac{\bar P_{ia}^2}{3 P_{ia}^2}
  +2
  ,
  \nonumber\\
  G^\mathrm{(sub)}_{W a,\mathrm{G}}(P_{ia}^2)
  ={}&
  \Li_2\bigg(\frac{P_{ia}^2}{m_i^2}\bigg)
  - \frac{
      \bar P_{ia}^2
      (5P_{ia}^4 +5 m_i^2 P_{ia}^2 - 4m_i^4)
    }{
      3 P_{ia}^6
    }
    \ln\bigg(-\frac{m_i^2}{\bar P_{ia}^2}\bigg)
  - \frac{
      \bar P_{ia}^2
      (m_i^2-3 \bar P_{ia}^2)
    }{
      3 P_{ia}^4
    }
  - \frac{\pi^2}{6}
  .
\label{eq:GWaX_fi}
\end{align}

\section{Numerical validation of dipole terms for W-boson emitter}
\label{sect:dipsub-wpw-validation}
In this section, we detail several numerical tests of the dipole
subtraction formalism for the emission of photons from W bosons.
For \gls{ff} dipole terms, we consider
the test process
$\nu_\mathrm{e} \bar \nu_\mathrm{e} \to \mathrm{W}^+ \mathrm{W}^- \gamma$
with no charged particles in the \gls{is}.
We validate both the differential and integrated subtraction
functions, as well as their consistency.
Similarly, the \gls{fi} dipole terms are investigated using
the test process
$\gamma \mathrm{e}^- \to \mathrm{W}^- \nu_\mathrm{e} \gamma$.
For both \gls{ff} and \gls{fi} dipole terms, we do not only assess the
technical validity of the subtraction formalism, but also its
performance in extracting collinearly enhanced contributions from the
real-emission cross section.

\subsection{Implementation of dipole subtraction formalism}
\label{sect:dipsub-wpw-implementation}
For this, we have
implemented the various ingredients for \gls{ff} and \gls{fi} dipoles
from Sections~\ref{sect:dipsub-wpw-ff} and~\ref{sect:dipsub-wpw-fi} into two
separate \gls{mc} computer codes, both of which employ \gls{dr} for
soft divergences.
This is supported
by Appendices~\ref{sect:dip-dimreg}, \ref{sect:ditt-fermion-dip-dimreg-if},
and~\ref{sect:implementation-sherpa},
which
discuss the translation of integrated, mass-regularized, \glshyph{ff} and \glshyph{fi}
dipole terms into the \gls{dr} scheme for soft singularities and the
conventions from~\cite{catani2002massivedipole,Schonherr:2017qcj}.

%%%%%

First, we have extended the 
implementation of the \gls{qed}+\gls{qcd} dipole subtraction
method~\cite{Schonherr:2017qcj} of the \gls{mc} event generator
\textsc{Sherpa}~\cite{Gleisberg:2008ta}.\footnotemark\
\footnotetext{%
  We work with a non-public development branch of
  \textsc{Sherpa}~2.
  }%
More specifically, we modified the subtraction
formalism from the tree-level matrix-element generator
\textsc{Amegic}~\cite{Krauss:2001iv}.
On top of our new W-boson dipole terms and the fermion and scalar dipole
terms from~\cite{catani2002massivedipole,Schonherr:2017qcj} that had
already been implemented
in~\textsc{Amegic}~\cite{Gleisberg:2007md,Schonherr:2017qcj}, we also
have implemented the unpolarized \glshyph{ff} fermion dipole terms
from~\cite{dittmaier1999photonrad};
they differ from the corresponding differential terms 
of~\cite{catani2002massivedipole,Schonherr:2017qcj} in non-singular
\gls{ps} regions,
while the differential \gls{fi} and \gls{if} fermion dipole
terms of both references agree for vanishing masses of \gls{is} particles.
The translation of the fermion dipoles from~\cite{dittmaier1999photonrad} to
\gls{dr} for soft singularities and the conventions
from~\cite{catani2002massivedipole,Schonherr:2017qcj} is discussed in
Appendix~\ref{sect:dip-dimreg}.

%%%%%

Second, we have
developed a separate \textsc{Mathematica}\footnotemark\
code~\textsc{wwpMC}, capable of computing dipole-subtracted
real-emission cross-section contributions and integrated subtraction
terms for \gls{ew} $2\to2$ processes.
\footnotetext{%
  We work with \textsc{Mathematica}~13.
}%
In this standalone program, the squared matrix elements
$|\mathcal{M}_1|^2$ for $2 \to 3$ real-emission processes are obtained
via \textsc{FeynArts}~3.11~\cite{Hahn:2000kx} and
\textsc{FormCalc}~9.10~\cite{Hahn:1998yk}.
The squared matrix elements $|\mathcal{M}_0|^2$ for the hard~$2\to2$
processes that appear in the differential and integrated dipole terms
are constructed with \textsc{FeynArts}~3.11 and
\textsc{FeynCalc}~9.3.1~\cite{Shtabovenko:2016sxi,Shtabovenko:2020gxv,Kublbeck:1990xc}.
They can be computed with completely general polarization sums
for the external particles.
In these evaluations, we retain full control over the numerical
precision of the results.
Once more, we did not only implement our new
\gls{ff} and \gls{fi}
W-boson dipole terms, but also the
unpolarized
\gls{ff}, \gls{fi}, and \gls{if}
fermion dipole terms from~\cite{dittmaier1999photonrad,catani2002massivedipole},
for light \glshyph{is} particles.
The integrated dipoles were implemented in \gls{dr} for soft
singularities.
For the numerical \gls{mc} integration of cross sections, we have interfaced
\textsc{wwpMC} to the Vegas~\cite{Lepage:1977sw,Lepage:1980dq}
implementation of \textsc{Cuba}~4.2.2~\cite{Hahn:2004fe}.
For the \gls{ps} with three \gls{fs} particles, we have implemented two different
parametrizations, as detailed in Appendix~\ref{sect:wwpmc-ps}.
In particular, we have developed a special parametrization that facilitates
the investigation of soft and collinear configurations by utilizing the
energy $p^0_1$ of the first \gls{fs} particle and the angle $\alpha$
between the 3-momenta of the first and second \gls{fs} particle in the
considered process.

%%%%%

In both implementations, gauge-dependent differential and integrated
W-boson dipole terms are computed in unitary gauge.
Despite this, the
amplitudes $\mathcal{M}_{\mathrm{G},0}(p)$
with an external would-be Goldstone-boson
in~\eqref{eq:dipsub-ff-wpw-msubij-int}
and~\eqref{eq:dipsub-fi-wpw-msubia-int-plusdist} do not vanish
and are replaced by
$T_{0}^\mu(p)\, p_\mu/M_W$, with $T_0^\mu(p)$ defined
in~\eqref{eq:stripped-me}, and $p_\mu$ the momentum of the corresponding
W boson.
We find \gls{ps}-point-wise agreement between the various 
results from \textsc{Sherpa}
and \textsc{wwpMC}, such as squared matrix elements and
differential/integrated subtraction functions, when evaluated
for the setups described below.

%\subsection{Final-state emitter and final-state spectator}
\subsection[Testing the FF case via 
$\nu_\mathrm{e} \bar \nu_\mathrm{e} \to \mathrm{W}^+ \mathrm{W}^- \gamma$]%
{Testing the FF case via 
\boldmath{$\nu_\mathrm{e} \bar \nu_\mathrm{e} \to \mathrm{W}^+ \mathrm{W}^- \gamma$}}

\subsubsection{Setup}
\label{sect:dipsub-wpw-validation-setup-ff}
\paragraph{Test process and parameters.}
All of the computations discussed below
for the test of \gls{ff} dipole terms with
W-boson emitter are conducted for the $2\to3$ real-emission process
\begin{align}
  \nu_\mathrm{e} \bar \nu_\mathrm{e} \to \mathrm{W}^+ \mathrm{W}^- \gamma
  ,
  \label{eq:nunuWWP-proc}
\end{align}
for a hypothetical neutrino collider with \glshyph{com} energy
$\sqrt{s}=\num{100}\,\unit{\tera\electronvolt}$.
We consistently use the following parameters,
\begin{align}
  G_\mu &= \num{1.1663788e-5} \, \unit{\giga\electronvolt^{-2}}
  ,\nonumber\\
  M_\mathrm{W} &= \num{80.3692} \, \unit{\giga\electronvolt}
  ,\qquad
  M_\mathrm{Z} = \num{91.1880} \, \unit{\giga\electronvolt}
  ,\qquad
  m_\mathrm{e} = \num{0.51099895} \, \unit{\mega\electronvolt}
  .
  \label{eq:nunuWWP-params}
\end{align}
The widths~$\Gamma_\mathrm{W}$ and~$\Gamma_\mathrm{Z}$ of the W and Z bosons are 
irrelevant in this context and neglected.
The sine and cosine of the weak mixing angle $\theta_\mathrm{W}$ are computed via
\begin{align}
  \cos \theta_\mathrm{W} = \frac{M_\mathrm{W}}{M_\mathrm{Z}}
  ,\qquad
  \sin \theta_\mathrm{W} = \sqrt{1-\cos^2 \theta_\mathrm{W}}
  ,
  \label{eq:nunuWWP-thetaW}
\end{align}
and the electromagnetic coupling constant is
\begin{align}
  \alpha = \frac{\sqrt{2} G_\mu M_\mathrm{W}^2 \sin^2 \theta_\mathrm{W}}{\pi}
  .
  \label{eq:nunuWWP-coupling}
\end{align}
Wherever explicitly needed, the scale $\mu$ of \gls{dr}
is set to $\mu=\sqrt{s}$.

%%%%%

\paragraph{W-boson dipole terms.}
The subtraction of the \gls{ir} singularities from the squared real-emission matrix
element $|\mathcal{M}_1|^2$ of the process
$\nu_\mathrm{e} \bar \nu_\mathrm{e} \to \mathrm{W}^+ \mathrm{W}^- \gamma$
requires two separate dipole terms, corresponding to the two possible
assignments of $\mathrm{W}^+$ and $\mathrm{W}^-$ to the roles of the emitter and
spectator.
Specifically, we have
\begin{align}
  \left|\mathcal{M}_\mathrm{sub}(p_+,p_-,k)\right|^2
  ={}&
  \left|\mathcal{M}_{\mathrm{sub}, \mathrm{W}^- \mathrm{W}^+}(p_-,p_+,k)\right|^2
  +
  \left|\mathcal{M}_{\mathrm{sub}, \mathrm{W}^+ \mathrm{W}^-}(p_+,p_-,k)\right|^2
  \nonumber\\*
  ={}&
  e^2
  \Big[
    g^{\mathrm{(sub)}}_{\mathrm{W}^- \mathrm{W}^+,\mu \nu}(p_-,p_+,k)
    T^{\mu}_{0,-}
    (\tilde p_+^1, \tilde p_-^1)
    T^{\nu \ast}_{0,-}
    (\tilde p_+^1, \tilde p_-^1)
    \nonumber\\
    &+
    g^{\mathrm{(sub)}}_{\mathrm{W}^+ \mathrm{W}^-,\mu \nu}(p_+,p_-,k)
    T^{\mu}_{0,+}
    (\tilde p_+^2, \tilde p_-^2)
    T^{\nu \ast}_{0,+}
    (\tilde p_+^2, \tilde p_-^2)
  \Big]
  ,
  \label{eq:nunuWWP-diff-subtr-function}
\end{align}
with $p_{\pm}$ denoting the momentum of $\mathrm{W}^{\pm}$.
For $l=1,2$, the pairs of momenta $(\tilde p_+^l,\tilde p_-^l)$ are
obtained from~\eqref{eq:dipsub-ff-mapping} by assigning~$p_i=p_-,
p_j=p_+$ and~$p_i=p_+, p_j=p_-$, respectively.
With the index $\pm$ in $T^{\mu}_{0,\pm}$, we denote the charge of the 
outgoing W~boson for which the polarization vector has been stripped off from the
hard amplitude~$\mathcal{M}_{\mathrm{W}^+ \mathrm{W}^-,0}$ to
obtain~$T^{\mu}_{0,\pm}$, according
to~\eqref{eq:stripped-me}.
The polarization vector of the respective other W boson remains
in~$T^{\mu}_{0,\pm}$.
The individual lines of~\eqref{eq:nunuWWP-diff-subtr-function} are
summed over all polarizations of that W boson.
Similarly, the integrated subtraction function reads
\begin{alignat}{3}
  &\lefteqn{
    \int \D \Phi(p_+,p_-,k) \,
    \left|\mathcal{M}_{\mathrm{sub}}(p_+,p_-,k)\right|^2
  }
  \nonumber\\*
  &&=
  \frac{\alpha}{2 \pi}
  \bigg[
    \int \D \tilde \Phi(\tilde p_+^1, \tilde p_-^1) \,
    \Big(
      &
      G^\mathrm{(sub)}_{\mathrm{W}^- \mathrm{W}^+,\mathrm{W}}(P^2_{\mathrm{W}^- \mathrm{W}^+})
      \left|\mathcal{M}_{\mathrm{W}^+ \mathrm{W}^-,0}(\tilde p_+^1, \tilde p_-^1)\right|^2
      \nonumber\\
      &&&
      {}+
      G^\mathrm{(sub)}_{\mathrm{W}^- \mathrm{W}^+,\mathrm{G}}(P^2_{\mathrm{W}^- \mathrm{W}^+})
      \left|\mathcal{M}_{\mathrm{W}^+ \mathrm{G}^-,0}(\tilde p_+^1, \tilde p_-^1)\right|^2
    \Big)
    \nonumber\\
    &&
    \phantom{{}=\frac{\alpha}{2 \pi}\bigg[{}}
    {}+
    \int \D \tilde \Phi(\tilde p_+^2, \tilde p_-^2) \,
    \Big(
      &
      G^\mathrm{(sub)}_{\mathrm{W}^+ \mathrm{W}^-,\mathrm{W}}(P^2_{\mathrm{W}^+ \mathrm{W}^-})
      \left|\mathcal{M}_{\mathrm{W}^+ \mathrm{W}^-,0}(\tilde p_+^2, \tilde p_-^2)\right|^2
      \nonumber\\
      &&&
      {}+
      G^\mathrm{(sub)}_{\mathrm{W}^+ \mathrm{W}^-,\mathrm{G}}(P^2_{\mathrm{W}^+ \mathrm{W}^-})
      \left|\mathcal{M}_{\mathrm{G}^+ \mathrm{W}^-,0}(\tilde p_+^2, \tilde p_-^2)\right|^2
    \Big)
  \bigg]
  .
  \label{eq:nunuWWP-int-dipterms-raw}
\end{alignat}
Because $P_{\mathrm{W}^\pm \mathrm{W}^\mp}^2 = (p_+ + p_- + k)^2 = (p_\nu + p_{\bar
\nu})^2 = s$ is independent of the integration momenta on the r.h.s.,
the various functions~$G^\mathrm{(sub)}_{\mathrm{W}^\pm \mathrm{W}^\mp, X}(s)$ 
($X=\mathrm{W}/\mathrm{G}$) can actually be pulled out
of the \gls{ps} integrals and need to be evaluated only once.
On top, we have $G^\mathrm{(sub)}_{\mathrm{W}^+ \mathrm{W}^-, X} 
= G^\mathrm{(sub)}_{\mathrm{W}^- \mathrm{W}^+, X}$, such that we can write
\begin{alignat}{3}
  &\int \D \Phi(p_+,p_-,k) \,
  \left|\mathcal{M}_{\mathrm{sub}}(p_+,p_-,k)\right|^2
  \hspace{-\linewidth}
  \nonumber\\*
  &=
  \frac{\alpha}{2 \pi}
  \bigg[
    &&
    2
    G^\mathrm{(sub)}_{\mathrm{W}^- \mathrm{W}^+,\mathrm{W}}(s)
    \int \D \tilde \Phi(\tilde p_+, \tilde p_-) \,
    \left|\mathcal{M}_{\mathrm{W}^+ \mathrm{W}^-,0}(\tilde p_+, \tilde p_-)\right|^2
    \nonumber\\
    &&&{}
    +
    G^\mathrm{(sub)}_{\mathrm{W}^- \mathrm{W}^+,\mathrm{G}}(s)
    \int \D \tilde \Phi(\tilde p_+, \tilde p_-) \,
    \left|\mathcal{M}_{\mathrm{W}^+ \mathrm{G}^-,0}(\tilde p_+, \tilde p_-)\right|^2
    \nonumber\\
    &&&{}
    +
    G^\mathrm{(sub)}_{\mathrm{W}^+ \mathrm{W}^-,\mathrm{G}}(s)
    \int \D \tilde \Phi(\tilde p_+, \tilde p_-) \,
    \left|\mathcal{M}_{\mathrm{G}^+ \mathrm{W}^-,0}(\tilde p_+, \tilde p_-)\right|^2
  \bigg]
  .
  \label{eq:nunuWWP-int-dipterms-simp}
\end{alignat}

%%%%%

\paragraph{Surrogate dipole terms.}
As argued above, the finite W-boson mass implies that the soft
singularities of $|\mathcal{M}_1|^2$ may also be properly subtracted by
using fermion
or scalar
surrogates instead of dedicated W-boson
dipole terms.
Here, this is briefly discussed at hand of the unpolarized
fermion dipole terms from~\cite{dittmaier1999photonrad}.
Specifically, we construct a surrogate subtraction function
$\left|\mathcal{M}_\mathrm{sub}^\mathrm{ferm}\right|^2$
by replacing the W-boson functions $g^{\mathrm{(sub)}}_{W j,\mu \nu}$ in
\eqref{eq:nunuWWP-diff-subtr-function} with
\begin{align}
    g^{\mathrm{(sub),\,ferm}}_{W j,\mu \nu}(p_i,p_j,k)
    &=
    g^{\mathrm{(sub)}}_{f j}(p_i,p_j,k) \Big|_{m_f\to M_\mathrm{W}}
    \times
    \bigg(
      -g_{\mu\nu} + \frac{\tilde{p}_{i,\mu} \tilde{p}_{i,\nu}}{M_\mathrm{W}^2}
    \bigg)
    ,
\end{align}
where the function
\begin{align}
  g^{\mathrm{(sub)}}_{f j}(p_i,p_j,k)
  &=
  g^{\mathrm{(sub)}}_{f j, +}(p_i,p_j,k)
  +
  g^{\mathrm{(sub)}}_{f j, -}(p_i,p_j,k)
  \nonumber\\
  &=
  \frac{1}{(p_i k) R_{ij}(y_{ij})}
  \left(
    \frac{2}{1-z_{ij}(1-y_{ij})}
    - 1 - z_{ij} - \frac{m_i^2}{p_i k}
  \right)
\end{align}
for unpolarized \gls{fs} fermions $i=f$ is the sum of the functions
$g^{\mathrm{(sub)}}_{f j,\pm}$ from~(4.4)
of~\cite{dittmaier1999photonrad}.
The corresponding integrated subtraction
function is computed via
\begin{alignat}{3}
  \int \D \Phi(p_+,p_-,k) \,
  \left|\mathcal{M}_{\mathrm{sub}}^\mathrm{ferm}(p_+,p_-,k)\right|^2
  &=
  \frac{\alpha}{\pi}
  G^\mathrm{(sub),\,ferm}_{\mathrm{W}^- \mathrm{W}^+}(s)
  \int \D \tilde \Phi(\tilde p_+, \tilde p_-) \,
  \left|\mathcal{M}_{\mathrm{W}^+ \mathrm{W}^-,0}(\tilde p_+, \tilde p_-)\right|^2
  ,
  \label{eq:nunuWWP-int-dipterms-ferm-simp}
\end{alignat}
where
\begin{align}
  G^\mathrm{(sub),\,ferm}_{W j}(P_{ij}^2)
  =
  G^{\mathrm{(sub)}}_{f j}(P_{ij}^2)
  \Big|_{m_f\to M_\mathrm{W}}
  =
  \Big[
    G^{\mathrm{(sub)}}_{f j, +}(P_{ij}^2)
    +
    G^{\mathrm{(sub)}}_{f j, -}(P_{ij}^2)
  \Big]_{m_f\to M_\mathrm{W}}
\end{align}
and $G^{\mathrm{(sub)}}_{f j,\pm}$ can be found in~(4.10)
of~\cite{dittmaier1999photonrad}.
As mentioned before, the translation of
$G^\mathrm{(sub)}_{f j}$
to \gls{dr} is discussed in Appendix~\ref{sect:ditt-fermion-dip-dimreg-ff}.

%%%%%

While $\left|\mathcal{M}_\mathrm{sub}^\mathrm{ferm}\right|^2$
and $\left|\mathcal{M}_\mathrm{sub}^\mathrm{scal}\right|^2$
reproduce the
soft limit of the squared real-emission matrix element~$|\mathcal{M}_1|^2$,
they do not properly capture the enhancements in the collinear limits.
For this reason, we use the
fermion and scalar subtraction functions
$\left|\mathcal{M}_\mathrm{sub}^\mathrm{ferm}\right|^2$
and $\left|\mathcal{M}_\mathrm{sub}^\mathrm{scal}\right|^2$
as benchmark for the
performance of the full W-boson subtraction formalism.

\subsubsection{Test of differential subtraction terms}
\label{sect:dipsub-wpw-validation-diffterms-ff}
\paragraph{Evaluation on phase-space trajectories.}
\label{sect:dipsub-wpw-validation-trajectories-ff}
As a first check, we construct trajectories through the 3-body \gls{ps} that
separately approach
soft and collinear regions of the
process~\eqref{eq:nunuWWP-proc}.
This is most easily accomplished with the second parametrization of the
3-body \gls{ps} detailed in Appendix~\ref{sect:wwpmc-ps}.
Choosing the assignment~$p_1=k$, $p_2=p_-$, $p_3=p_+$, the \gls{ps} of
our test process is parametrized via the following quantities:
\begin{itemize}
  \item the photon energy~$k^0$,
  \item the azimuthal angle $\phi_{\gamma \nu_\mathrm{e}}$ of the photon with respect to the incoming neutrino,
  \item the polar angle $\theta_{\gamma \nu_\mathrm{e}}$ between the photon and the incoming neutrino,
  \item the azimuthal angle $\beta_{\mathrm{W}^- \gamma}$ of the $\mathrm{W}^-$ with respect to the photon,
  \item the polar angle $\alpha_{\mathrm{W}^- \gamma}$ between the $\mathrm{W}^-$ and the photon.
\end{itemize}
This gives direct control over the softness of the photon and the
collinearity between the photon and the~$\mathrm{W}^-$.
Specifically, the desired trajectories into soft and collinear configurations are
obtained by varying the parameters $p_1^0 = k^0$ or 
$\alpha_{\mathrm{W}^- \gamma}$,
respectively, while keeping all other parameters fixed.
In the following, we choose\footnotemark
\begin{align}
  \theta_{\gamma \nu_\mathrm{e}} = \frac{4 \pi}{5}
  ,\qquad
  \phi_{\gamma \nu_\mathrm{e}} = \frac{5\pi}{3}
  ,\qquad
  \beta_{\mathrm{W}^- \gamma} = \frac{\pi}{3}
  .
  \label{eq:traj-other-params-nunuWWP}
\end{align}
\footnotetext{%
  In the collinear limit, where $\boldsymbol{p}^- \parallel
  \boldsymbol{k}$, the angle $\theta_{\gamma \nu_\mathrm{e}}$ coincides with
  $\theta_{\mathrm{W}^- \nu_\mathrm{e}}$.
  Here, we choose $\theta_{\gamma \nu_\mathrm{e}} > \pi/2$ such that the
  collinear configuration approached by the trajectories lies in a \gls{ps}
  region for which $|\mathcal{M}_1|^2$ receives moderate $t$-channel
  enhancement.
  Note that for values of $\theta_{\gamma \nu_\mathrm{e}}$ very close to $\pi$,
  the subtraction function can, however, not be expected to properly
  describe the collinear limit of $|\mathcal{M}_1|^2$, because the
  smallness of the Mandelstam variable $t=(p_+ - p_\nu)^2$ violates the
  assumptions of quasi-collinear factorization.
  In computations for realistic scenarios, such \gls{ps} regions are always
  avoided by suitable cuts (for example~\eqref{eq:nunuWWP-cuts}).
  In addition, caution is advised when $\theta_{\gamma \nu_\mathrm{e}} \lesssim
  \pi/2$.
  Specifically, for $t \approx s$, the $t$- and $s$-channel diagrams for
  the hard process~$\nu_\mathrm{e} \bar\nu_\mathrm{e} \to \mathrm{W}^+
  \mathrm{W}^-$ partially cancel each other.
  This is due to the fact that the combination of couplings in the
  respective diagrams is $\pm1/2/\sin^2 \theta_\mathrm{W}$, respectively, i.e.\
  they only differ by a sign.
  As consequence, the real-emission diagrams with propagator enhancement
  in the quasi-collinear limit may become suppressed with respect to the
  remaining diagrams, deteriorating the quality of the quasi-collinear
  factorization. 
  The corresponding \gls{ps} regions are, however, suppressed
  relative to $\theta_{\gamma \nu_\mathrm{e}}\gtrsim\pi/2$,
  due to the $t$-channel diagrams.
}%
\begin{figure}
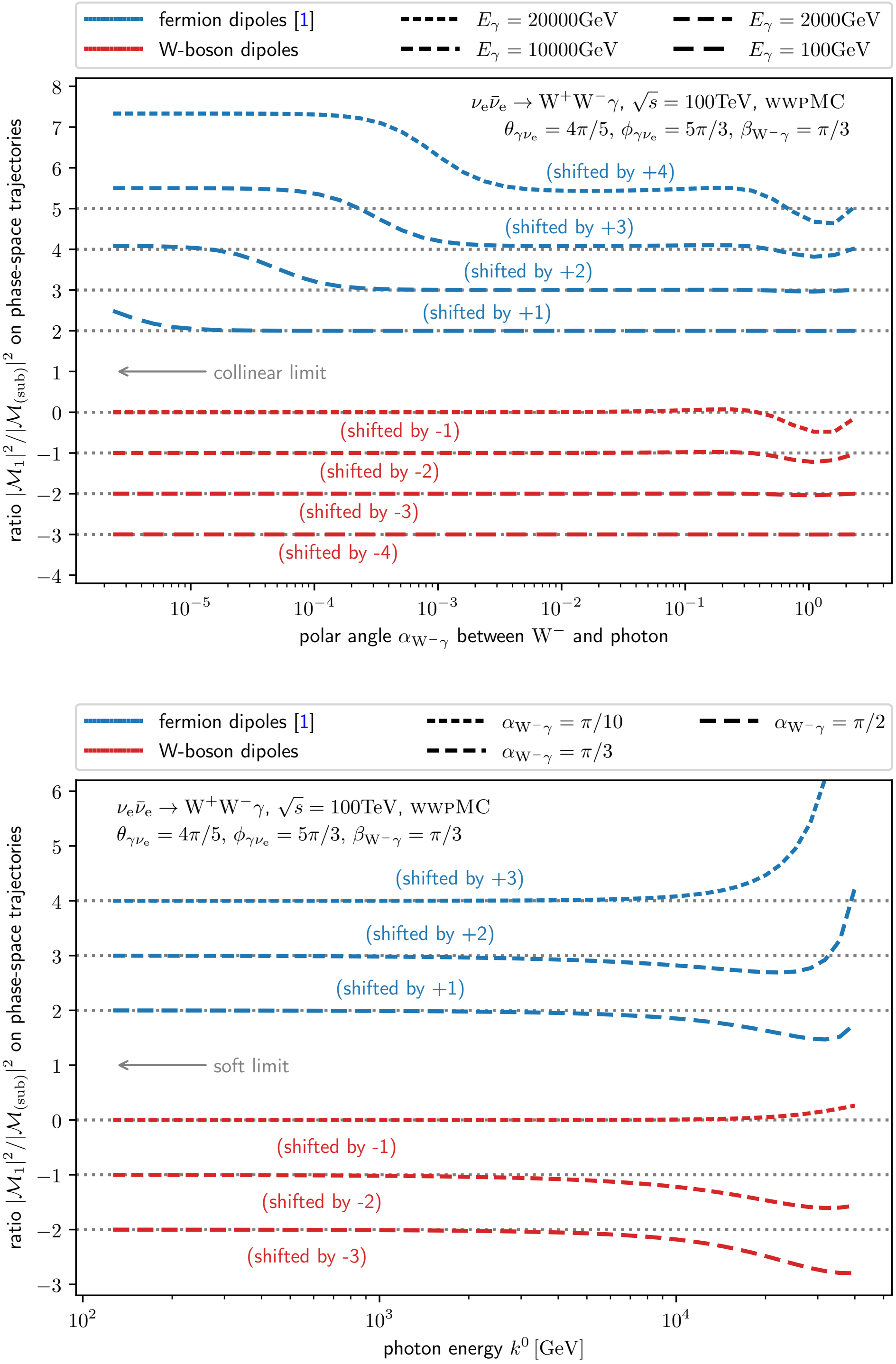
%
  \centering%
  \scalebox{0.80}{\input{./plots-nunuWWP/diptraj-coll.pgf}}
  \scalebox{0.80}{\input{./plots-nunuWWP/diptraj-pjs-soft.pgf}}
  \caption{%
    Computation of the ratio
    $|\mathcal{M}_1|^2/|\mathcal{M}_\mathrm{sub}|^2$ for the
    real-emission process~\eqref{eq:nunuWWP-proc} along various \gls{ps}
    trajectories into collinear (upper plot) and soft (lower plot) \gls{ps}
    regions.
    On the $x$-axes, we plot the respective variable that parametrizes
    the \gls{ps} trajectories, controlling the respective kinematic limit.
    We show trajectories for several values of $k^0$ in the upper plot,
    and for different~$\alpha_{\mathrm{W}^- \gamma}$ in the lower one.
    In both plots we compare the performance of the full W-boson
    subtraction function (red lines) with the surrogate fermion subtraction
    function from~\cite{dittmaier1999photonrad} (blue lines).
    The individual lines are shifted by the indicated integer values for
    better readability.
  }%
  \label{fig:diptraj-nunuWWP}%
\end{figure}%
In Figure~\ref{fig:diptraj-nunuWWP}, we plot the ratios
$|\mathcal{M}_1|^2/|\mathcal{M}_\mathrm{sub}|^2$ both for the W-boson
and the surrogate fermion subtraction function from~\cite{dittmaier1999photonrad}
against the parameters $k^0$ and
$\alpha_{\mathrm{W}^-\gamma}$ of the trajectories.
Trajectories into the collinear \gls{ps} region are considered for
several values of $k^0$, while trajectories into the soft region are investigated for
several values of $\alpha_{\mathrm{W}^-\gamma}$.
All computations are performed with \textsc{wwpMC}.
Note that the individual lines in the plots are shifted by the indicated
integer values for better readability.
We use red lines for results obtained with the W-boson subtraction
function and blue lines for the counterparts obtained with the fermion
subtraction function.
As expected, we observe for both types of dipole terms that the
respective ratios $|\mathcal{M}_1|^2/|\mathcal{M}_\mathrm{sub}|^2$
converge to 1 as the \gls{ps} trajectories approach the soft region.
This is the case for all scrutinized values of $\alpha_{\mathrm{W}^- \gamma}$.
Additionally, for the W-boson subtraction function, we obtain
$|\mathcal{M}_1|^2/|\mathcal{M}_\mathrm{sub}|^2 \to 1$ as the \gls{ps}
trajectories reach collinear configurations, independent of the
parameter $k^0$.
This, on the other hand, is not the case for the fermion subtraction
function.
Here, for $\alpha_{\mathrm{W}^- \gamma}\to0$, the ratio
$|\mathcal{M}_1|^2/|\mathcal{M}_\mathrm{sub}|^2$ saturates at different
values \emph{not} equal to 1 for different $k^0$.
This confirms that the W-boson subtraction function indeed properly
describes the quasi-collinear limit of $|\mathcal{M}_1|^2$, whereas the
fermion counterpart does \emph{not}.
We remark that as $k^0\to0$, also the lines for the fermion dipole terms
approach 1 over the whole displayed range of $\alpha_{\mathrm{W}^- \gamma}$.
Again, this is due to the fact that the fermion dipole terms correctly
capture the soft limit of $|\mathcal{M}_1|^2$. 

\paragraph{MC integration of the real-subtracted cross section.}
\label{sect:dipsub-wpw-validation-mcint-ff}
As further check, we numerically compute the real-subtracted cross
section contribution
\begin{align}
  \sigRS
  =
  \frac{1}{F} \int \D \Phi_1 \,
  \Big(
    \left|\mathcal{M}_1\right|^2
    -
    \left|\mathcal{M}_\mathrm{sub}\right|^2
  \Big)
  ,
  \label{eq:sigrs-def}
\end{align}
using the \gls{mc} codes \textsc{Sherpa} and \textsc{wwpMC}.
The integral is performed both for the full W-boson and surrogate fermion
subtraction function from~\cite{dittmaier1999photonrad}.
With \textsc{Sherpa}, we also repeat the computation for the alternative
surrogate fermion and scalar subtraction function
from~\cite{catani2002massivedipole,Schonherr:2017qcj}, which had
already been implemented in~\textsc{Sherpa}~\cite{Gleisberg:2007md,Schonherr:2017qcj}.
We define the cuts
\begin{align}
  10^\circ < \theta_{\mathrm{W}^\pm \nu_\mathrm{e}} < 170^\circ
  \label{eq:nunuWWP-cuts}
\end{align}
on the angle $\theta_{\mathrm{W}^\pm \nu_\mathrm{e}}$ between the
$\mathrm{W}^\pm$ and the beam 
axis in the \gls{com} frame of the process.
These cuts are applied both to the squared real-emission matrix element
(on the momenta $p_\pm$) and to the subtraction
function~\eqref{eq:nunuWWP-diff-subtr-function} (on the momenta $\tilde
p_\pm^{1/2}$).
Because the angles of $\boldsymbol{p}^\pm$ and
$\tilde{\boldsymbol{p}}^\pm_{1/2}$ agree if the photon is either soft or
collinear to a W boson, this procedure is collinear safe and does not
interfere with the subtraction of the \gls{ir} singularities/enhancements.
In the computation with~\textsc{wwpMC}, we use the first parametrization
from Appendix~\ref{sect:wwpmc-ps} for the 3-body \gls{ps} and employ the
assignment~$p_1=p_-$, $p_2=p_+$, $p_3=k$.
This ensures that Vegas can properly optimize the integration grid to
the $t$-channel enhancement of the integrand.
\begin{table}
  \centering
  \begin{tabular}{|l||c|c|l|l|l|}
    \hline
    $
    \nu_\mathrm{e} \bar \nu_\mathrm{e} \to \mathrm{W}^+ \mathrm{W}^- \gamma
    $
    & \gls{mc} code
    & \gls{mc} stat
    & ~~\sigRS \, [ab]
    & ~~\sigIfin \, [ab]
    & ~~\sigRfin \, [ab]
    \\
    \hline
    \hline
    \multirow{4}{*}{W-boson dipoles}
    & \multirow{2}{*}{Sherpa}
    & $10^7$
    &$-6.294(9)$&$-9.60348(20)$&$-15.897(9)$
    \\
    \cline{3-6}
    &
    & $10^6$
    &$-6.27(3)$&$-9.6015(14)$&$-15.87(3)$
    \\
    \cline{2-6}
    & \multirow{2}{*}{wwpMC}
    & $10^7$
    &$-6.276(15)$&$-9.6039(5)$&$-15.880(15)$
    \\
    \cline{3-6}
    &
    & $10^6$
    &$-6.22(5)$&$-9.6039(15)$&$-15.83(5)$
    \\
    \hline
    \hline
    \multirow{4}{*}{fermion dipoles~\cite{dittmaier1999photonrad}}
    & \multirow{2}{*}{Sherpa}
    & $10^7$
    &14.601(9)&$-30.5012(7)$&$-15.901(9)$
    \\
    \cline{3-6}
    &
    & $10^6$
    &14.57(6)&$-30.495(5)$&$-15.93(6)$
    \\
    \cline{2-6}
    & \multirow{2}{*}{wwpMC}
    & $10^7$
    &14.612(11)&$-30.5022(14)$&$-15.890(11)$
    \\
    \cline{3-6}
    &
    & $10^6$
    &14.61(4)&$-30.503(5)$&$-15.89(4)$
    \\
    \hline
    \hline
    \multirow{4}{*}{fermion dipoles~\cite{catani2002massivedipole,Schonherr:2017qcj}}
    & \multirow{2}{*}{Sherpa}
    & $10^7$
    &15.098(8)&$-30.9951(7)$&$-15.897(8)$
    \\
    \cline{3-6}
    &
    & $10^6$
    &15.11(3)&$-30.989(5)$&$-15.88(4)$
    \\
    \cline{2-6}
    & \multirow{2}{*}{wwpMC}
    & $10^7$
    &\multicolumn{1}{c|}{$-$}&\multicolumn{1}{c|}{$-$}&\multicolumn{1}{c|}{$-$}
    \\
    \cline{3-6}
    &
    & $10^6$
    &\multicolumn{1}{c|}{$-$}&\multicolumn{1}{c|}{$-$}&\multicolumn{1}{c|}{$-$}
    \\
    \hline
    \hline
    \multirow{4}{*}{scalar dipoles~\cite{catani2002massivedipole,Schonherr:2017qcj}}
    & \multirow{2}{*}{Sherpa}
    & $10^7$
    &16.791(8)&$-32.6863(7)$&$-15.896(8)$
    \\
    \cline{3-6}
    &
    & $10^6$
    &16.80(3)&$-32.680(5)$&$-15.88(4)$
    \\
    \cline{2-6}
    & \multirow{2}{*}{wwpMC}
    & $10^7$
    &\multicolumn{1}{c|}{$-$}&\multicolumn{1}{c|}{$-$}&\multicolumn{1}{c|}{$-$}
    \\
    \cline{3-6}
    &
    & $10^6$
    &\multicolumn{1}{c|}{$-$}&\multicolumn{1}{c|}{$-$}&\multicolumn{1}{c|}{$-$}
    \\
    \hline
  \end{tabular}
  \caption{
    Integrated \gls{nlo} cross-section contributions $\sigRS, \sigIfin,
    \sigRfin$ for the real-emission process~\eqref{eq:nunuWWP-proc}.
    The definition of these quantities, the setup of the computations,
    and the employed \gls{ps} cuts are described in the main text.
    We compare the results obtained with distinct types of dipole terms
    and with the two different \gls{mc} codes~\textsc{Sherpa} and
    \textsc{wwpMC}.
    The results from the first row are computed with the dedicated
    \gls{ff} W-boson dipole terms from Section~\ref{sect:dipsub-wpw-ff},
    while the second row is obtained with the surrogate fermion dipole terms
    from~\cite{dittmaier1999photonrad}.
    The third and fourth row correspond to the surrogate fermion and scalar dipole
    terms
    from~\cite{catani2002massivedipole,Schonherr:2017qcj},
    which had already been implemented
    in~\textsc{Sherpa}~\cite{Gleisberg:2007md,Schonherr:2017qcj}.
    The data from the last column is also plotted in
    Figure~\ref{fig:sigr-fin-plot-nunuWWP}.
  }
  \label{tab:xs-tab-nunuWWP}
\end{table}
The results for \sigRS\ are shown in Table~\ref{tab:xs-tab-nunuWWP}.
All \gls{mc} integration runs properly converge,
which indicates that the soft singularity is properly subtracted from
$|\mathcal{M}_1|^2$.
The results from \textsc{Sherpa} and \textsc{wwpMC} agree within the
quoted statistical uncertainty. 
Furthermore, the absolute value of~$\sigRS$ obtained with the full
W-boson subtraction function is significantly smaller than the results
for both types of the surrogate fermion and the surrogate scalar
subtraction function.
This indicates that the W-boson subtraction function indeed provides a
better overall approximation of the squared matrix element
$|\mathcal{M}_1|^2$ than the fermion and scalar counterparts.
The statistical errors of the $\sigRS$ results, however, do not
significantly differ between the various subtraction strategies.
This indicates that the \gls{mc} integration algorithms
(the multi-channel integrator \textsc{Phasic} in the case of
\textsc{Sherpa} and \textsc{Vegas} in the case of \textsc{wwpMC})
are, with the employed parametrizations, capable of adapting to the
collinear enhancements of the integrand reasonably well.
We attribute the slightly lower statistical errors of the
\textsc{Sherpa} results with respect to \textsc{wwpMC} to the difference between the \gls{mc}
integration algorithms.

%%%%%

For $10^5$ further \gls{mc} points generated after the
integration runs with $10^6$ points from Table~\ref{tab:xs-tab-nunuWWP}, we write
out the particle momenta $p_+,p_-,k$ and the ratios
$|\mathcal{M}_1|^2/|\mathcal{M}_\mathrm{sub}|^2$.\footnotemark\
\footnotetext{%
  In this way, the adaptive integration algorithms
  had time to optimize their weights and integration grids to the
  integrand when starting the write-out.
}%
Points with $|\mathcal{M}_1|^2=0$ or $|\mathcal{M}_\mathrm{sub}|^2=0$ (``edge-of-PS effects'' due to cuts) are 
excluded from the plots, which show the first (at most) 50000 remaining points.
\newcommand{\figcaptshort}[1]{%
  Ratios $|\mathcal{M}_1|^2/|\mathcal{M}_\mathrm{sub}|^2$,
  evaluated for up to 50000 \gls{mc} points after the \gls{mc} integration of
  $|\mathcal{M}_1|^2-|\mathcal{M}_\mathrm{sub}|^2$ for the
  process~\eqref{eq:nunuWWP-proc} with~\textsc{#1}.
}%
\begin{figure}%
  \scalebox{0.49}{\input{./plots-nunuWWP/ros-int-Sherpa-1-w2wp.pgf}}%
  \scalebox{0.49}{\input{./plots-nunuWWP/ros-int-Sherpa-2-w2wp.pgf}}
  \scalebox{0.49}{\input{./plots-nunuWWP/ros-int-Sherpa-1-f2fp.pgf}}%
  \scalebox{0.49}{\input{./plots-nunuWWP/ros-int-Sherpa-2-f2fp.pgf}}
  \caption{%
    \figcaptshort{Sherpa}%
    We plot against the variables $y_{ij}$ and $1-z_{ij}$
    from~\eqref{eq:dipsub-ff-dipvar}, as well as the angle
    $\alpha_{i\gamma}$
    (the polar angle between the photon and the particle $i$),
    to disentangle soft and collinear
    configurations.
    The assignment $i,j=\mathrm{W}^-,\mathrm{W}^+$ is used in the plots on the l.h.s.,
    while $i,j=\mathrm{W}^+,\mathrm{W}^-$ is used for the r.h.s.
    The dedicated \gls{ff} W-boson dipole terms are used to obtain the results from
    the upper plots (red), whereas the surrogate \gls{ff} fermion dipole terms
    from~\cite{dittmaier1999photonrad} are used for the lower plots
    (blue).
    }%
  \label{fig:ros-int-plot-nunuWWP-sherpa}%
\end{figure}%
\begin{figure}
  \scalebox{0.49}{\input{./plots-nunuWWP/ros-int-wwpMC-1-w2wp-WWP.pgf}}%
  \scalebox{0.49}{\input{./plots-nunuWWP/ros-int-wwpMC-2-w2wp-WWP.pgf}}
  \scalebox{0.49}{\input{./plots-nunuWWP/ros-int-wwpMC-1-f2fp-WWP.pgf}}%
  \scalebox{0.49}{\input{./plots-nunuWWP/ros-int-wwpMC-2-f2fp-WWP.pgf}}
  \caption{%
    \figcaptshort{wwpMC}%
    Otherwise as described in the caption of
    Figure~\ref{fig:ros-int-plot-nunuWWP-sherpa}.
  }%
  \label{fig:ros-int-plot-nunuWWP-wwpmc}%
\end{figure}%
In Figures~\ref{fig:ros-int-plot-nunuWWP-sherpa}
and~\ref{fig:ros-int-plot-nunuWWP-wwpmc}, we plot
$|\mathcal{M}_1|^2/|\mathcal{M}_\mathrm{sub}|^2$
of each \gls{mc} point against the variables
$y_{ij}$,
$1-z_{ij}$, and $\alpha_{i\gamma}$
(the polar angle between the photon and the particle $i$),
for both possible assignments of $i,j$ to $\mathrm{W^\pm}$.
While $y_{ij}\to0$ collectively classifies the soft and/or
collinear \gls{ps}
regions, $z_{ij}\to1$ and $\alpha_{i\gamma}\to0$ individually single out
soft and collinear configurations, respectively.
Investigating these variables thus allows us to assess the soft and
collinear limits separately.
The assignment $i,j=\mathrm{W}^-,\mathrm{W}^+$ is used for the plots on the l.h.s., while
$i,j=\mathrm{W}^+,\mathrm{W}^-$ is used for those on the r.h.s., so
that both kinds of
collinear \gls{ps} regions can be studied separately.
We show results for the dedicated W-boson subtraction function (upper
plots, red color) and the surrogate fermion subtraction function
from~\cite{dittmaier1999photonrad} (lower plots, blue color).

%%%%%

We begin with the discussion of Figure~\ref{fig:ros-int-plot-nunuWWP-sherpa},
displaying the data obtained with~\textsc{Sherpa}.
Independent of the considered $x$-variable ($y_{ij}$,
$1-z_{ij}$, or
$\alpha_{i\gamma}$), all points in the plots for the W-boson subtraction
function collapse onto the line
$|\mathcal{M}_1|^2/|\mathcal{M}_\mathrm{sub}|^2 = 1$ for $x \to 0$.
For large values of $x$, on the other hand, the entries for the
individual \gls{mc} points are spread irregularly over the displayed range of
$|\mathcal{M}_1|^2/|\mathcal{M}_\mathrm{sub}|^2$.
Similar to the discussion of Figure~\ref{fig:diptraj-nunuWWP}, this indicates that
the W-boson subtraction function indeed properly approximates
$|\mathcal{M}_1|^2$ in the various soft and collinear \gls{ps} regions.
This check provides an important complement to the computation of
$|\mathcal{M}_1|^2/|\mathcal{M}_\mathrm{sub}|^2$ on individual
trajectories, because we do not single out specific combinations of
parameters such as~\eqref{eq:traj-other-params-nunuWWP}.
Instead, the \gls{mc} integrator may generate all possible combinations
of \gls{ps} parameters, with probabilities according to the integration
grid (and possibly multi-channel weights) adapted to
the integrand.
In particular, if a singularity or strong enhancement of
$|\mathcal{M}_1|^2$ was 
not subtracted properly in
$|\mathcal{M}_1|^2-|\mathcal{M}_\mathrm{sub}|^2$, the
correspondingly optimized integrator
would produce \gls{mc} points in the associated
\gls{ps} regions (at low $x$) with higher probability, serving as a
``magnifying glass'' of potential issues in the subtraction.
Such effects are not observed.

%%%%%

The figures for the surrogate fermion subtraction function show a
different behavior.
First, the points plotted in $x=y_{ij}$ and
$x=1-z_{ij}$ eventually do
converge to $|\mathcal{M}_1|^2/|\mathcal{M}_\mathrm{sub}|^2 = 1$ for $x
\to 0$.
This convergence, however, is much slower as compared to the case with
the dedicated W-boson subtraction function.
For $x=\alpha_{i\gamma}$, on the other hand, no collapse of the points onto the
line $|\mathcal{M}_1|^2/|\mathcal{M}_\mathrm{sub}|^2 = 1$ can be
observed for $x\to0$ at all.
The points remain distributed over the displayed range of
$|\mathcal{M}_1|^2/|\mathcal{M}_\mathrm{sub}|^2$ even for small~$x$.
Yet again, this showcases that the fermion subtraction function is
only able to reproduce $|\mathcal{M}_1|^2$ in soft, but not in collinear
\gls{ps} regions.

%%%%%

Lastly, we comment on the slight difference in the distribution of
points between the plots on the l.h.s.\ and r.h.s.\ of
Figure~\ref{fig:ros-int-plot-nunuWWP-sherpa}.
As explained above, the distribution of \gls{mc} points over the \gls{ps} is
determined by the integration grids in the parameter space of the
adaptive \gls{mc} integration algorithms.
If the parametrization is not symmetric in the exchange of the two
W bosons, we can generally not expect the distribution of points in the
plots on both sides to be identical.

%%%%%

Finally, Figure~\ref{fig:ros-int-plot-nunuWWP-wwpmc} displays the data generated
with \textsc{wwpMC}.
All plots fully agree with the counterparts for \textsc{Sherpa} from
Figure~\ref{fig:ros-int-plot-nunuWWP-sherpa}.
The minor qualitative differences with respect to the distribution of points can
be attributed to the use of different \gls{ps} parametrizations and numerical
integration algorithms between \textsc{Sherpa} and \textsc{wwpMC}.

\subsubsection{Test of integrated subtraction terms}
\label{sect:dipsub-wpw-validation-intsubterms-ff}
\begin{figure}
  \centering
  \scalebox{.80}{\input{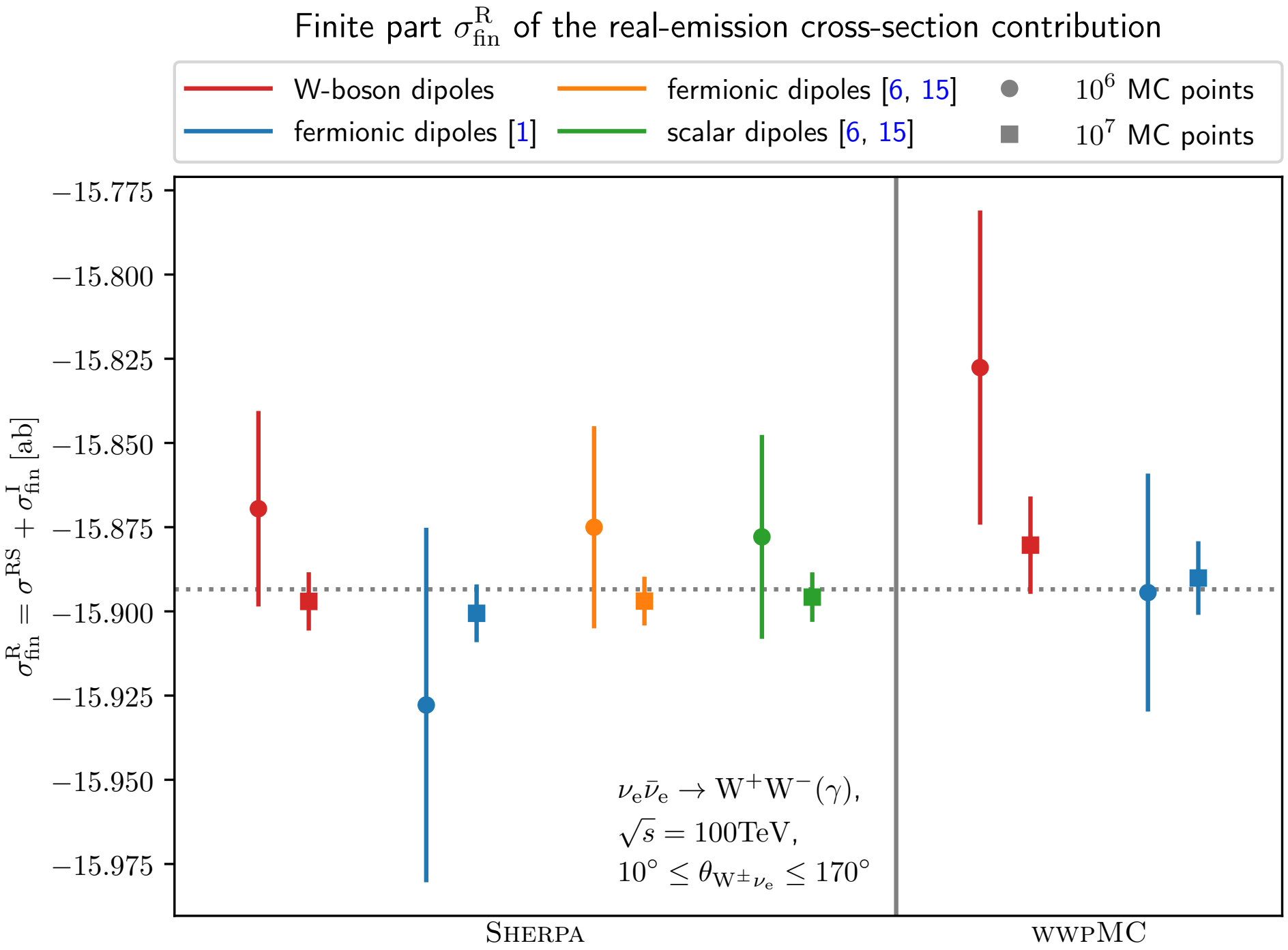}}
  \caption{%
    Comparison of $\sigRfin$ from Table~\ref{tab:xs-tab-nunuWWP},
    obtained in different subtraction schemes with the \gls{mc}
    codes~\textsc{Sherpa} and~\textsc{wwpMC}.
    For more detail, see Table~\ref{tab:xs-tab-nunuWWP} and the main
    text.
    The dashed gray line shows the average of all results for $\sigRfin$
    that have been computed with $10^7$ \gls{mc} points.
  }
  \label{fig:sigr-fin-plot-nunuWWP}
\end{figure}
Our final check concerns the computation of the integrated subtraction
terms.
In particular, we are concerned with their finite contributions in
\gls{dr},
\begin{align}
  \sigIfin
  = \frac{1}{F}
  \int \D \Phi_1 \,
  \left|\mathcal{M}_\mathrm{sub,\,dimreg,\,fin}\right|^2
  ,
  \label{eq:def-sigIfin-nunuWWP}
\end{align}
defined via substituting
\begin{align}
  G^{\mathrm{(sub)}}_{W j,X}
  \to
  G^{\mathrm{(sub)}}_{W j,\,X,\, \mathrm{dimreg,\, fin}},
\quad X= \mathrm{W},\mathrm{G},
\end{align}
in~\eqref{eq:nunuWWP-int-dipterms-simp}
and~\eqref{eq:nunuWWP-int-dipterms-ferm-simp},
with\footnotemark
\begin{align}
  G^{\mathrm{(sub)}}_{W j, \mathrm{W},\, \mathrm{dimreg}}
  &=
  \frac{(4 \pi)^\epsilon}{\Gamma(1-\epsilon)}
  \frac{1}{\epsilon}
  \bigg(1+
    \frac{2 \ln \rho_i}{v_{ij}}
  \bigg)
  +
  G^{\mathrm{(sub)}}_{W j, \mathrm{W} ,\, \mathrm{dimreg,\, fin}}
  ,\quad
  G^{\mathrm{(sub)}}_{W j, \mathrm{G},\, \mathrm{dimreg}}
  =
  G^{\mathrm{(sub)}}_{W j, \mathrm{G},\, \mathrm{dimreg,\, fin}}
  ,
  \nonumber\\
  G^{\mathrm{(sub),\,ferm}}_{W j,\, \mathrm{dimreg}}
  &=
  \frac{(4 \pi)^\epsilon}{\Gamma(1-\epsilon)}
  \frac{1}{\epsilon}
  \bigg(1+
    \frac{2 \ln \rho_i}{v_{ij}}
  \bigg)
  +
  G^{\mathrm{(sub),\,ferm}}_{W j,\, \mathrm{dimreg,\, fin}}
  ,
  \label{eq:def-Gfin-nunuWWP}
\end{align}
for $W=\mathrm{W}^\pm$, and the definition of the various
$G^{\mathrm{(sub)}}_{ij,\mathrm{dimreg}}$ is given in
Appendix~\ref{sect:dip-dimreg}.
\footnotetext{%
  Since 
  $
    (4 \pi)^\epsilon/\Gamma(1-\epsilon)/\epsilon
    =
    1/\epsilon - \gamma_\mathrm{E} + \ln 4 \pi
    +\orderof{\epsilon}
  $,
  this procedure is referred to as $\overline{\mathrm{MS}}$ scheme.
}
Accordingly, we write
\begin{align}
  \sigRfin = \sigRS + \sigIfin
  .
  \label{eq:def-sigRfin-nunuWWP}
\end{align}
As main principle of the dipole formalism, the terms subtracted from and
added back to the real-emission cross-section contribution \sigR\
in~\eqref{eq:dipsub-master-formula-1} must cancel after performing the
respective \gls{ps} integrals.
This, in particular, needs to apply to the finite contributions, as defined above.
Therefore, computing~$\sigRfin$ in different subtraction schemes
must yield the same result.
In Table~\ref{tab:xs-tab-nunuWWP}, we show results for $\sigRS$,
$\sigIfin$, and $\sigRfin$, obtained with
\textsc{Sherpa} and \textsc{wwpMC} for
the dedicated W-boson
subtraction terms from Section~\ref{sect:dipsub-wpw-ff} and the
surrogate fermion subtraction terms from~\cite{dittmaier1999photonrad}.
On top, for \textsc{Sherpa} only, we list results for the
surrogate fermion and scalar subtraction terms
from~\cite{catani2002massivedipole,Schonherr:2017qcj}.
Again, the cuts~\eqref{eq:nunuWWP-cuts} are used for the evaluation
of~\eqref{eq:def-sigIfin-nunuWWP} (more precisely, they are applied to $\tilde
p_\pm$ in~\eqref{eq:nunuWWP-int-dipterms-simp}
and~\eqref{eq:nunuWWP-int-dipterms-ferm-simp}).
The data for $\sigRfin$ is also plotted in
Figure~\ref{fig:sigr-fin-plot-nunuWWP} to facilitate comparison.
Indeed, we observe agreement between all reported values of $\sigRfin$
within the statistical uncertainties.

%\subsection{Final-state emitter and initial-state spectator}
\subsection[Testing the FI case via
$\gamma \mathrm{e}^- \to \mathrm{W}^- \nu_\mathrm{e} \gamma$]%
{Testing the FI case via
\boldmath{$\gamma \mathrm{e}^- \to \mathrm{W}^- \nu_\mathrm{e} \gamma$}}

\subsubsection{Setup}
\label{sect:dipsub-wpw-validation-setup-fi}
\paragraph{Test process and parameters.}
For the test of \gls{fi} dipole terms, we employ the $2\to3$ real-emission process
\begin{align}
  \gamma \mathrm{e}^- \to \mathrm{W}^- \nu_\mathrm{e} \gamma.
  \label{eq:PeWnuP-proc}
\end{align}
We consider this process within two hypothetical collider setups with \glshyph{com} energy
$\sqrt{s}=\num{100}\,\unit{\tera\electronvolt}$:
first, for a photon--electron collider (\textsc{wwpMC} and
\textsc{Sherpa}); second, for a proton--proton collider with
non-vanishing photon and lepton content parametrized through the
\gls{pdf} {\tt
LUXlep-NNPDF31\_nlo\_as\_0118\_luxqed}~\cite{Bertone:2017bme,Manohar:2017eqh,Manohar:2016nzj,Buonocore:2020nai}
(interfaced through
\textsc{LHAPDF}~\cite{Buckley:2014ana}; \textsc{Sherpa} only). 
We take over all numerical parameters from
Section~\ref{sect:dipsub-wpw-validation-setup-ff}, with the exception that
we set $m_\mathrm{e}=0$
wherever possible.
Within \textsc{wwpMC}, we keep $m_\mathrm{e} = \num{0.51099895} \, \unit{\mega\electronvolt}$ as small regulator for the \glshyph{is} singularities 
$\propto \ln(m_\mathrm{e})$, which remain
in the final result for the \gls{nlo} $\gamma \mathrm{e}^-$ 
cross section.
These contributions are captured
entirely by
integrated dipole terms for a light electron emitter.
In computations 
of pp~cross sections
with~\textsc{Sherpa} that involve the lepton PDF set, on
the other hand, the
collinear
\gls{is} singularity is regularized using \gls{dr}
and absorbed by a collinear counterterm
according to the $\overline{\mathrm{MS}}$ factorization scheme,
allowing us to set $m_\mathrm{e}=0$ throughout.
In this sense, the \gls{is} electron is treated on the same footing as
massless \gls{is} quarks in~\cite{Schonherr:2017qcj}.
A related treatment of massless \gls{is} electrons, with an electron
structure function and a different factorization scheme, can be found
in~\cite{Flower:2026ydf}.

%%%%%

\paragraph{W-boson dipole terms.}
Again, the isolation of \gls{ir} singularities from the squared real-emission matrix
element of the process~\eqref{eq:PeWnuP-proc}
requires two separate dipole terms, corresponding to the two possible
assignments of the \gls{fs} $\mathrm{W}^-$ and the \gls{is} $\mathrm{e}^-$ as emitter or
spectator,
\begin{align}
  \left|\mathcal{M}_\mathrm{sub}(p_\mathrm{e},p_\mathrm{W},k)\right|^2
  ={}&
  \left|\mathcal{M}_{\mathrm{sub}, \mathrm{W}^- \mathrm{e}^-}(p_\mathrm{W},p_\mathrm{e},k)\right|^2
  +
  \left|\mathcal{M}_{\mathrm{sub}, \mathrm{e}^- \mathrm{W}^-}(p_\mathrm{e},p_\mathrm{W},k)\right|^2
  \nonumber\\*
  ={}&
  e^2
  \Big[
    g^{\mathrm{(sub)}}_{\mathrm{W}^- \mathrm{e}^-,\mu \nu}(p_\mathrm{W},p_\mathrm{e},k)
    T^{\mu}_{0}
    (\tilde p_\mathrm{e}, \tilde p_\mathrm{W})
    T^{\nu \ast}_{0}
    (\tilde p_\mathrm{e}, \tilde p_\mathrm{W})
    \nonumber\\
    &+
    g^{\mathrm{(sub)}}_{\mathrm{e}^- \mathrm{W}^-}(p_\mathrm{e},p_\mathrm{W},k)
    |\mathcal{M}_{\mathrm{W}^- \nu_\mathrm{e},0}(\tilde p_\mathrm{e}, \tilde p_\mathrm{W})|^2
  \Big]
  .
  \label{eq:PeWnuP-diff-subtr-function}
\end{align}
The first contribution represents an \gls{fi} dipole term with W-boson emitter,
as detailed in Section~\ref{sect:dipsub-wpw-fi}.
The second contribution, on the other hand, represents an \gls{if}
dipole term with (unpolarized) fermion emitter, taken
from~\cite{dittmaier1999photonrad}.\footnotemark\
\footnotetext{%
  These differential dipole terms (with massless
  \gls{is} particles) agree with the counterparts
  from~\cite{catani2002massivedipole,Schonherr:2017qcj}.
}
Note that the corresponding mappings $\tilde\Phi_{0,ai}$
from~\eqref{eq:dipsub-fi-mapping} above and $\tilde\Phi_{0,ia}$ from (3.12)
of~\cite{dittmaier1999photonrad}, agree.
Accordingly, for both dipole terms, the pair $(\tilde
p_\mathrm{e},\tilde p_\mathrm{W})$ is obtained
from~\eqref{eq:dipsub-fi-mapping} by assigning~$p_i=p_\mathrm{W}$ and
$p_a=p_\mathrm{e}$.
Finally, to obtain $T^{\mu}_{0}$, we strip off the W-boson polarization
vector from the hard amplitude~$\mathcal{M}_{\mathrm{W}^- \nu_\mathrm{e},0}$
according to~\eqref{eq:stripped-me}.

%%%%%

The evaluation of the \gls{fi} and \gls{if} integrated dipole terms
involves a convolution over the variable $x$ of the
form~\eqref{eq:dipsub-fi-wpw-msubia-int-plusdist}.
Once more, we refer to~\cite{dittmaier1999photonrad} for details
on~\gls{if} dipoles. 
Here, we elaborate on the setup of the computation for fixed beam particles
and energies from \textsc{wwpMC}.
The generalization to \gls{pdf}-parametrized proton \gls{is},
as implemented in \textsc{Sherpa}, is discussed
in~\cite{Gleisberg:2007md,Schonherr:2017qcj}.

%%%%%

Owing to $m_\mathrm{e} \to \num{0}$ and rotational invariance of
the integrand, the integral over the
Born-type \gls{ps} measure may be parametrized as
\begin{align}
  \int \D \tilde \Phi_{0,ia} (t,x)
  =
  \frac{1}{8 \pi x s} \int_{-(xs-M_\mathrm{W}^2)}^0 \D t
  ,
\end{align}
where $t=P_{ia}^2=(k^\prime-p_\nu)^2$ and $k^\prime$ is the
momentum of the incoming photon.
Further, the matrix elements
$\mathcal{M}_{X \nu_\mathrm{e},0}\big(p_a + P_{ia}, p_a\big)$
and
$\mathcal{M}_{X \nu_\mathrm{e},0}\big(x p_a + P_{ia}, x p_a\big)$
with $X=\mathrm{W^-,G^-}$
are fully determined by
the Mandelstam invariants $s$ and $t$, respectively, $x s$ and $t$.
For the \gls{fi} dipole with W-boson emitter, we get 
\begin{alignat}{5}
  &\int \D \Phi(p_\mathrm{e},p_\mathrm{W},k) \,
  \left|\mathcal{M}_{\mathrm{sub},\mathrm{W}^- \mathrm{e}^-}(p_\mathrm{W},p_\mathrm{e},k)\right|^2
  \hspace{-\linewidth}
  \nonumber\\*
  &=
  \frac{\alpha}{16 \pi^2 s}
  \,
  \bigg\{
    &&
    \int_{0}^1 \D x \,
    \begin{aligned}[t]
      \bigg[
        &
        \int_{-(xs-M_\mathrm{W}^2)}^0 \frac{\D t}{x^2} \,
        \Big(
          \mathcal{G}^{\mathrm{(sub)}}_{\mathrm{W}^- \mathrm{e}^-,\mathrm{W}} (t,x)
          \left|\mathcal{M}_{\mathrm{W}^- \nu_\mathrm{e},0}\big(t,x s\big)\right|^2
          +
          (\mathrm{W} \leftrightarrow \mathrm{G})
        \Big)
        \\
        &{}
        -
        \int_{-(s-M_\mathrm{W}^2)}^0 \D t \,
        \Big(
          \mathcal{G}^{\mathrm{(sub)}}_{\mathrm{W}^- \mathrm{e}^-,\mathrm{W}} (t,x)
          \left|\mathcal{M}_{\mathrm{W}^- \nu_\mathrm{e},0}\big(t,s\big)\right|^2
          +
          (\mathrm{W} \leftrightarrow \mathrm{G})
        \Big)
      \bigg]
    \end{aligned}
  \nonumber\\
    &&&+
    \int_{-(s-M_\mathrm{W}^2)}^0 \D t \,
    \Big(
      G^{\mathrm{(sub)}}_{\mathrm{W}^- \mathrm{e}^-,\mathrm{W}}(t)
      \left|\mathcal{M}_{\mathrm{W}^- \nu_\mathrm{e},0}\big(t,s\big)\right|^2
      +
      (\mathrm{W} \leftrightarrow \mathrm{G})
    \Big)
  \bigg\}
  ,
  \label{eq:PeWnuP-int-dipterms-simp-fi}
\end{alignat}
where, here and in the following, we set
$\left|\mathcal{M}_{\mathrm{W}^- \nu_\mathrm{e},0}\big(t,x s\big)\right|^2 = 0$
below the $\mathrm{W}^-\nu_\mathrm{e}$ production threshold, i.e.\ for $x < M_\mathrm{W}^2/s$.
A similar expression is found for the \gls{if} dipole,
\begin{alignat}{5}
  &\int \D \Phi(p_\mathrm{e},p_\mathrm{W},k) \,
  \left|\mathcal{M}_{\mathrm{sub},\mathrm{e}^- \mathrm{W}^-}(p_\mathrm{e},p_\mathrm{W},k)\right|^2
  \hspace{-\linewidth}
  \nonumber\\*
  &=
  \frac{\alpha}{16 \pi^2 s}
  \,
  \bigg\{
    &&%
    \int_{0}^1 \D x \,
    \begin{aligned}[t]
      \bigg[
        &
        \int_{-(xs-M_\mathrm{W}^2)}^0 \frac{\D t}{x^2} \,
        \mathcal{G}^{\mathrm{(sub)}}_{\mathrm{e}^- \mathrm{W}^-} (t,x)
        \left|\mathcal{M}_{\mathrm{W}^- \nu_\mathrm{e},0}\big(t,x s\big)\right|^2
        \\
        &{}
        -
        \int_{-(s-M_\mathrm{W}^2)}^0 \D t \,
        \mathcal{G}^{\mathrm{(sub)}}_{\mathrm{e}^- \mathrm{W}^-} (t,x)
        \left|\mathcal{M}_{\mathrm{W}^- \nu_\mathrm{e},0}\big(t,s\big)\right|^2
      \bigg]
    \end{aligned}
  \nonumber\\
  &&&{\phantom{=}}+
    \int_{-(s-M_\mathrm{W}^2)}^0 \D t \,
    G^{\mathrm{(sub)}}_{\mathrm{e}^- \mathrm{W}^-}(t)
    \left|\mathcal{M}_{\mathrm{W}^- \nu_\mathrm{e},0}\big(t,s\big)\right|^2
  \bigg\}
  ,
  \label{eq:PeWnuP-int-dipterms-simp-if}
\end{alignat}
where
$\mathcal{G}^{\mathrm{(sub)}}_{a i}$
and
$G^{\mathrm{(sub)}}_{a i}$
are the sums of the respective 
$\tau=\pm$ expressions from~(4.33) and~(4.34)
of~\cite{dittmaier1999photonrad}.
\paragraph{Surrogate dipole terms.}
As in the \gls{ff} case of
Section~\ref{sect:dipsub-wpw-validation-setup-ff}, the \gls{fi} unpolarized
fermion dipole term from~\cite{dittmaier1999photonrad} may be used in
place of the \gls{fi} W-boson dipole term for the construction of
a surrogate subtraction function
$\left|\mathcal{M}_\mathrm{sub}^\mathrm{ferm}\right|^2$
that properly isolates the soft
singularities, but not the collinear enhancements from~\MoneSq. 
More precisely, this is achieved by replacing the \gls{fi} W-boson
function $g^{\mathrm{(sub)}}_{W a,\mu \nu}$
in \eqref{eq:PeWnuP-diff-subtr-function}
(where $W=\mathrm{W}^-$ and $a=\mathrm{e}^-$)
with
\begin{align}
  g^{\mathrm{(sub),\,ferm}}_{W a,\mu \nu}(p_i,p_a,k)
  &=
  g^{\mathrm{(sub)}}_{f a}(p_i,p_a,k) \Big|_{m_f\to M_\mathrm{W}}
  \times
  \bigg(
    -g_{\mu\nu} + \frac{\tilde{p}_{i,\mu} \tilde{p}_{i,\nu}}{M_\mathrm{W}^2}
  \bigg)
  ,
  \nonumber\\
  g^{\mathrm{(sub)}}_{f a}(p_i,p_a,k)
  &=
  g^{\mathrm{(sub)}}_{f a, +}(p_i,p_a,k)
  +
  g^{\mathrm{(sub)}}_{f a, -}(p_i,p_a,k)
  \nonumber\\
  &=
  \frac{1}{(p_i k) x_{ia}}
  \left(
    \frac{2}{2-x_{ia}-z_{ia}}
    - 1 - z_{ia} - \frac{m_i^2}{p_i k}
  \right)
  .
\end{align}
The two functions
$g^{\mathrm{(sub)}}_{f a,\pm}$ can be found in~(4.16)
of~\cite{dittmaier1999photonrad}.
As already mentioned, the differential \gls{fi} dipole terms
from~\cite{dittmaier1999photonrad}
and~\cite{catani2002massivedipole,Schonherr:2017qcj} agree for massless
\gls{is} particles.
Note that we do \emph{not} replace the \gls{if} function
$g^{\mathrm{(sub)}}_{\mathrm{e}^- \mathrm{W}^-}$ in
\eqref{eq:PeWnuP-diff-subtr-function}, 
where the W~boson plays only the role of the spectator.
The corresponding integrated surrogate \gls{fi} dipole term becomes
\begin{alignat}{5}
  &\int \D \Phi(p_\mathrm{e},p_\mathrm{W},k) \,
  \left|\mathcal{M}^\mathrm{ferm}_{\mathrm{sub},\mathrm{W}^- \mathrm{e}^-}(p_\mathrm{e},p_\mathrm{W},k)\right|^2
  \hspace{-\linewidth}
  \nonumber\\*
  &=
  \frac{\alpha}{16 \pi^2 s}
  \,
  \bigg\{
    &&
    \int_{0}^1 \D x \,
    \begin{aligned}[t]
      \bigg[
        &
        \int_{-(xs-M_\mathrm{W}^2)}^0 \frac{\D t}{x^2} \,
        \mathcal{G}^{\mathrm{(sub),\,ferm}}_{\mathrm{W}^- \mathrm{e}^-} (t,x)
        \left|\mathcal{M}_{\mathrm{W}^- \nu_\mathrm{e},0}\big(t,x s\big)\right|^2
        \\
        &{}
        -
        \int_{-(s-M_\mathrm{W}^2)}^0 \D t \,
        \mathcal{G}^{\mathrm{(sub),\,ferm}}_{\mathrm{W}^- \mathrm{e}^-} (t,x)
        \left|\mathcal{M}_{\mathrm{W}^- \nu_\mathrm{e},0}\big(t,s\big)\right|^2
      \bigg]
    \end{aligned}
  \nonumber\\
    &&&+
    \int_{-(s-M_\mathrm{W}^2)}^0 \D t \,
    G^{\mathrm{(sub),\,ferm}}_{\mathrm{W}^- \mathrm{e}^-}(t)
    \left|\mathcal{M}_{\mathrm{W}^- \nu_\mathrm{e},0}\big(t,s\big)\right|^2
  \bigg\}
  ,
  \label{eq:PeWnuP-int-dipterms-ferm-simp-fi}
\end{alignat}
where
\begin{align}
  \mathcal{G}^\mathrm{(sub),\,ferm}_{W a}(P_{ia}^2,x)
  &=
  \mathcal{G}^{\mathrm{(sub)}}_{f a}(P_{ia}^2,x)
  \Big|_{m_f\to M_\mathrm{W}}
  =
  \Big[
    \mathcal{G}^{\mathrm{(sub)}}_{f a, +}(P_{ia}^2,x)
    +
    \mathcal{G}^{\mathrm{(sub)}}_{f a, -}(P_{ia}^2,x)
  \Big]_{m_f\to M_\mathrm{W}}
  ,
  \nonumber\\
  G^\mathrm{(sub),\,ferm}_{W a}(P_{ia}^2)
  &=
  G^{\mathrm{(sub)}}_{f a}(P_{ia}^2)
  \Big|_{m_f\to M_\mathrm{W}}
  =
  \Big[
    G^{\mathrm{(sub)}}_{f a, +}(P_{ia}^2)
    +
    G^{\mathrm{(sub)}}_{f a, -}(P_{ia}^2)
  \Big]_{m_f\to M_\mathrm{W}}
  ,
\end{align}
and
$\mathcal{G}^{\mathrm{(sub)}}_{f a,\pm}$
and
$G^{\mathrm{(sub)}}_{f a,\pm}$
can be found in~(4.25) and~(4.28) of~\cite{dittmaier1999photonrad}.

\subsubsection{Test of differential subtraction terms}
\label{sect:dipsub-wpw-validation-diffterms-fi}
\paragraph{Evaluation on phase-space trajectories.}
\label{sect:dipsub-wpw-validation-trajectories-fi}
The construction of \gls{ps} trajectories
into the soft and collinear regions of the
process $\gamma \mathrm{e}^- \to \mathrm{W}^- \nu_\mathrm{e} \gamma$
proceeds as discussed in Section~\ref{sect:dipsub-wpw-validation-trajectories-ff}, but with the assignment~$p_1=k$, $p_2=p_\mathrm{W}$, $p_3=p_\nu$.
The softness of the \gls{fs} photon and the collinearity between the
\gls{fs} photon and the~$\mathrm{W}^-$ can be controlled directly
by varying the parameters $p_1^0 = k^0$ and $\alpha_{\mathrm{W}^- \gamma}$.
We keep the parameters
\begin{align}
  \theta_{\gamma \gamma} = \frac{4 \pi}{5}
  ,\qquad
  \phi_{\gamma \gamma} = \frac{5\pi}{3}
  ,\qquad
  \beta_{\mathrm{W}^- \gamma} = \frac{\pi}{3}
  \label{eq:traj-other-params-PeWnuP}
\end{align}
fixed, where $\phi_{\gamma \gamma}$ and $\theta_{\gamma \gamma}$ are the
azimuthal and polar angle of the \gls{fs} photon with respect 
to the \gls{is} photon, respectively.
\begin{figure}
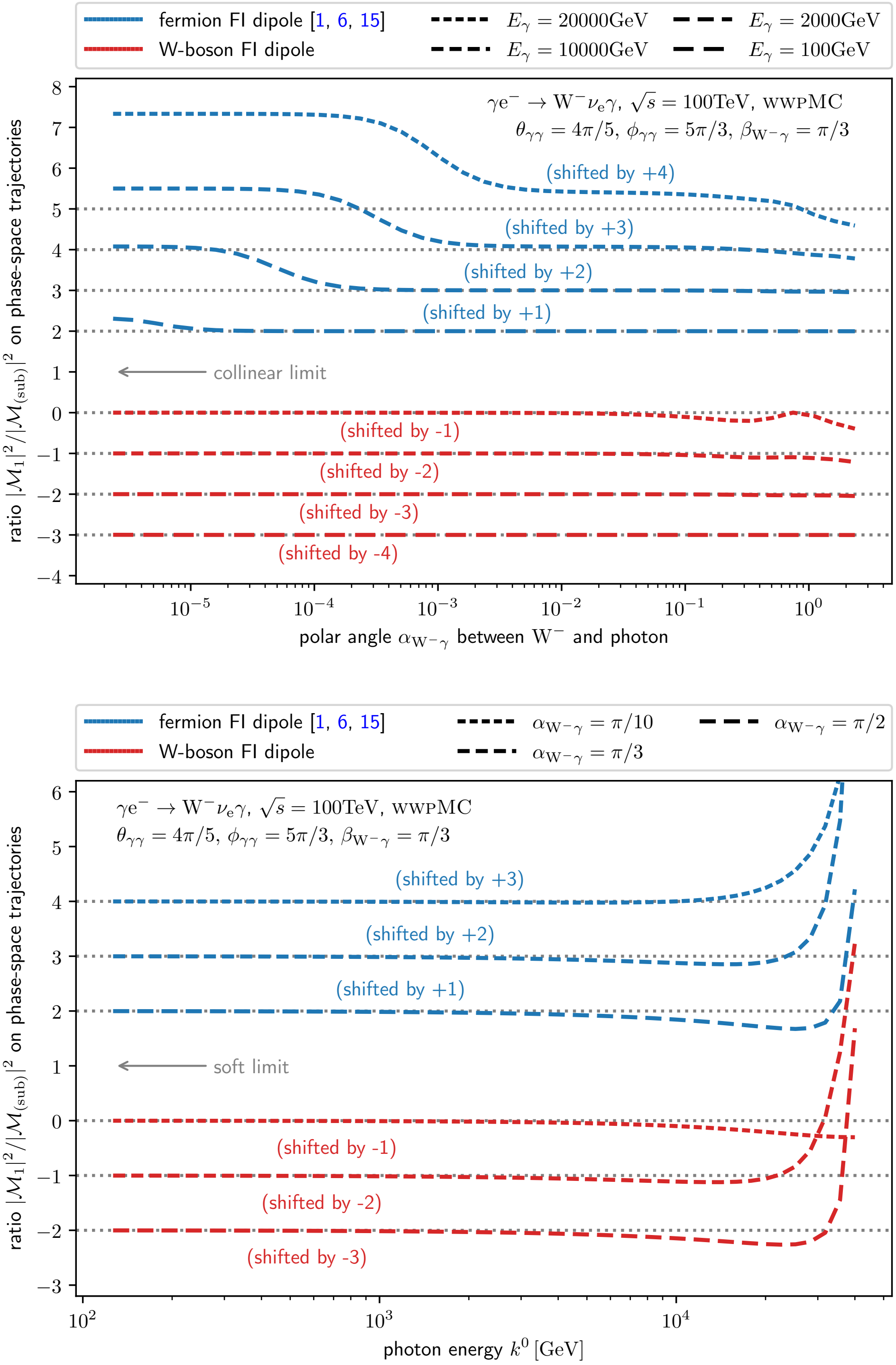
%
  \centering%
  \scalebox{0.80}{\input{./plots-PeWnuP/diptraj-coll.pgf}}
  \scalebox{0.80}{\input{./plots-PeWnuP/diptraj-pjs-soft.pgf}}
  \caption{%
    Computation of the ratio
    $|\mathcal{M}_1|^2/|\mathcal{M}_\mathrm{sub}|^2$ for the
    real-emission process $\gamma \mathrm{e}^- \to \mathrm{W}^- \nu_\mathrm{e} \gamma$
    along various \gls{ps}
    trajectories into collinear (upper plot) and soft (lower plot) \gls{ps}
    regions.
    Otherwise as described in the caption of Figure~\ref{fig:diptraj-nunuWWP}.
  }%
  \label{fig:diptraj-PeWnuP}%
\end{figure}%
In Figure~\ref{fig:diptraj-PeWnuP}, we plot the ratios
$|\mathcal{M}_1|^2/|\mathcal{M}_\mathrm{sub}|^2$, computed with
\textsc{wwpMC} both for the W-boson and the surrogate fermion
subtraction function from~\cite{dittmaier1999photonrad,catani2002massivedipole,Schonherr:2017qcj},
against the parameters $k^0$ and
$\alpha_{\mathrm{W}^-\gamma}$ of the trajectories.
All observations and their interpretation from
Section~\ref{sect:dipsub-wpw-validation-trajectories-ff} regarding the
corresponding plots for the process~\eqref{eq:nunuWWP-proc} with
\gls{ff} W-boson dipole terms apply here, too.

\paragraph{MC integration of the real-subtracted cross section.}
\label{sect:dipsub-wpw-validation-mcint-fi}
Once more, we compute the real-subtracted cross section
contribution~\eqref{eq:sigrs-def} with \textsc{Sherpa} and
\textsc{wwpMC} for the full \gls{fi} W-boson dipole term, as well as
the surrogate \gls{fi} dipole term.
We assume the hypothetical photon--electron collider setup with fixed
beam particles/energies throughout and employ the cuts
\begin{align}
  10^\circ <
  \theta_{\mathrm{W}^- \gamma}
  < 170^\circ
  \label{eq:PeWnuP-cuts}
\end{align}
on the angle $\theta_{\mathrm{W}^- \gamma}$ between the $\mathrm{W}^-$
and the \gls{is} photon, i.e.\ the beam axis.
For the subtraction function~\eqref{eq:PeWnuP-diff-subtr-function},
these cuts are applied to the mapped momentum $\tilde p_\mathrm{W}$ in
the rest frame of the \emph{original} incoming momenta (and \emph{not}
in the rest frame of the mapped incoming momenta involving $\tilde
p_\mathrm{e}$).
This represents a collinear-safe prescription 
for treating photon radiation from the W~boson;
the application of this cut to the integrated subtraction function is
described in more detail in Section 5.2
of~\cite{dittmaier1999photonrad}.
As such, the procedure guarantees
the cancellation of all auxiliary terms of the subtraction procedure.
In the computation with~\textsc{wwpMC}, we use the first parametrization
from Appendix~\ref{sect:wwpmc-ps} for the 3-body \gls{ps} and employ the
assignment~$p_1=p_\nu$, $p_2=p_\mathrm{W}$, $p_3=k$.
\begin{table}
\setlength{\tabcolsep}{5pt}
  \centering
  \begin{tabular}{|l||c|c|l|l|l|l|}
    \hline
    $
    \gamma \mathrm{e}^- \to \mathrm{W}^- \nu_\mathrm{e} \gamma
    $
    & \gls{mc} code
    & \gls{mc} stat
    & \sigRS \, [fb]
    & \sigIendpfin \, [fb]
    & ~\sigIconv \, [fb]
    & ~~\sigRfin \, [fb]
    \\
    \hline
    \hline
    \multirow{2}{*}{W-boson dipole}
    & Sherpa
    & $10^7$
    &0.4083(6)&\multicolumn{1}{c|}{$-$}&\multicolumn{1}{c|}{$-$}&\multicolumn{1}{c|}{$-$}
    \\
    \cline{2-7}
    & wwpMC
    & $10^7$
    &0.4066(11)&$-3.6304(3)$&$-0.038(4)$&$-3.261(4)$
    \\
    \hline
    \hline
    \multirow{2}{*}{\makecell{%
      fermion dipole\\%
      \cite{dittmaier1999photonrad,catani2002massivedipole,Schonherr:2017qcj}%
      }}
    & Sherpa
    & $10^7$
    &0.7494(5)&\multicolumn{1}{c|}{$-$}&\multicolumn{1}{c|}{$-$}&\multicolumn{1}{c|}{$-$}
    \\
    \cline{2-7}
    & wwpMC
    & $10^7$
    &0.7483(11)&$-3.9711(3)$&$-0.040(4)$&$-3.263(4)$
    \\
    \hline
  \end{tabular}
  \caption{
    Integrated \gls{nlo} cross-section
    contributions $\sigRS, \sigIendpfin, \sigIconv, \sigRfin$
    for the real-emission process~\eqref{eq:PeWnuP-proc} at a
    hypothetical photon--electron collider.
    The definition of these quantities, the setup of the computations,
    and the employed \gls{ps} cuts are described in the main text.
    We compare the results obtained with distinct types of dipole terms
    and with the two different \gls{mc} codes~\textsc{Sherpa} and
    \textsc{wwpMC}.
    The results from the first row are computed with the dedicated
    \gls{fi} W-boson dipole terms from Section~\ref{sect:dipsub-wpw-fi},
    while the second row is obtained with the surrogate fermion dipole terms
    from~\cite{dittmaier1999photonrad,catani2002massivedipole,Schonherr:2017qcj}.
    The data from the last column is also plotted in
    Figure~\ref{fig:sigr-fin-plot-PeWnuP}.
  }
  \label{tab:xs-tab-PeWnuP}
\end{table}
The results for \sigRS\ are shown in Table~\ref{tab:xs-tab-PeWnuP}.

%%%%%

For $10^5$ further \gls{mc} points generated after an
integration run with $10^6$ points, we write
out the particle momenta $p_\mathrm{W},p_\nu,k$ and the ratios
$|\mathcal{M}_1|^2/|\mathcal{M}_\mathrm{sub}|^2$.
Points with $|\mathcal{M}_1|^2=0$ or $|\mathcal{M}_\mathrm{sub}|^2=0$ (``edge-of-PS effects'' due to cuts) are 
excluded from the plots, which show the first (at most) 50000 remaining points.
\begin{figure}
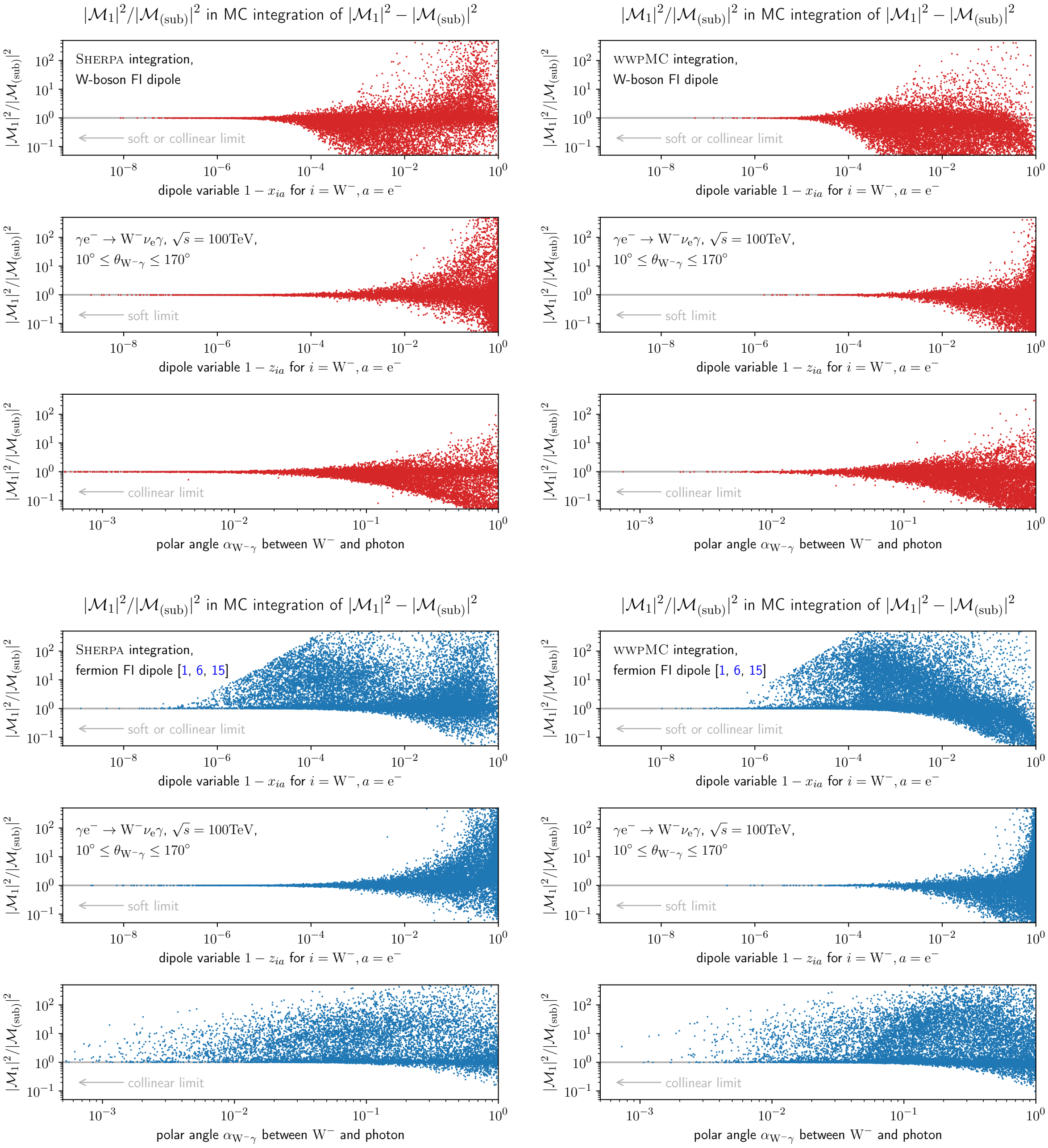
%
  \scalebox{0.49}{\input{./plots-PeWnuP/ros-int-Sherpa-1-w2wp-firstAngleCutFct.pgf}}%
  \scalebox{0.49}{\input{./plots-PeWnuP/ros-int-wwpMC-1-w2wp-firstAngleCutFct-nuWP.pgf}}
  \scalebox{0.49}{\input{./plots-PeWnuP/ros-int-Sherpa-1-f2fp-firstAngleCutFct.pgf}}%
  \scalebox{0.49}{\input{./plots-PeWnuP/ros-int-wwpMC-1-f2fp-firstAngleCutFct-nuWP.pgf}}
  \caption{%
    Plot of the ratios $|\mathcal{M}_1|^2/|\mathcal{M}_\mathrm{sub}|^2$,
    evaluated for up to 50000 \gls{mc} points after the \gls{mc} integration of
    $|\mathcal{M}_1|^2-|\mathcal{M}_\mathrm{sub}|^2$ for the
    process~\eqref{eq:PeWnuP-proc} with~\textsc{Sherpa} (l.h.s.) and \textsc{wwpMC} (r.h.s.).
    We plot against the variables $1-x_{ia}$ and $1-z_{ia}$
    from~\eqref{eq:dipsub-fi-dipvar} as well as the polar angle
    $\alpha_{i\gamma}$ between the \gls{fs} photon and the particle $i$,
    with $i=\mathrm{W}^-$ and $a=\mathrm{e}^-$, 
    to disentangle soft and collinear
    configurations.
    The dedicated \gls{fi} W-boson dipole terms are used to obtain the results from
    the upper plots (red), whereas the surrogate \gls{fi} fermion dipole terms
    from~\cite{dittmaier1999photonrad,catani2002massivedipole,Schonherr:2017qcj}
    are used for the lower plots (blue).
    }%
  \label{fig:ros-int-plot-PeWnuP}%
\end{figure}%
In Figure~\ref{fig:ros-int-plot-PeWnuP}, we plot
$|\mathcal{M}_1|^2/|\mathcal{M}_\mathrm{sub}|^2$
of each \gls{mc} point against the variables
$1-x_{ia}$, $1-z_{ia}$, and $\alpha_{i\gamma}$
(the polar angle between the photon and the particle $i$),
for $i=\mathrm{W}^-$ and $a=\mathrm{e}^-$.
While $x_{ia}\to1$ collectively classifies the soft and collinear \gls{ps}
regions, $z_{ia}\to1$ and $\alpha_{i\gamma}\to0$ individually zoom into the
soft and collinear configurations, respectively.
We show results for the dedicated W-boson subtraction function (upper
plots, red color) and the surrogate fermion subtraction function
from~\cite{dittmaier1999photonrad,catani2002massivedipole,Schonherr:2017qcj}
(lower plots, blue color) both for \textsc{Sherpa} (l.h.s.) and
\textsc{wwpMC} (r.h.s.).
The discussion of the corresponding plots for the
process~\eqref{eq:nunuWWP-proc} with \gls{ff} W-boson dipole terms from
Section~\ref{sect:dipsub-wpw-validation-mcint-ff} also applies here,
swapping $y_{ij}$ with $1-x_{ia}$ and $z_{ij}$ with $z_{ia}$.
Most importantly, for small values of
$1-x_{ia}$, $1-z_{ia}$, or $\alpha_{\mathrm{W}^-\gamma}$, the points in the
corresponding W-boson subtraction plots of
Figure~\ref{fig:ros-int-plot-PeWnuP} collapse onto
$|\mathcal{M}_1|^2/|\mathcal{M}_\mathrm{sub}|^2 = 1$.
Again, this indicates that the proposed W-boson subtraction function
properly approximates $|\mathcal{M}_1|^2$ in the various soft and
collinear \gls{ps} regions.
For the surrogate fermion subtraction function, on the other hand, the
plotted points do not concentrate around
$|\mathcal{M}_1|^2/|\mathcal{M}_\mathrm{sub}|^2 = 1$ for
$\alpha_{\mathrm{W}^-\gamma}\to0$, implying that the fermion subtraction
function only reproduces $|\mathcal{M}_1|^2$ in soft, but not in
collinear \gls{ps} regions.
These observations are consistent between the plots for \textsc{Sherpa}
and \textsc{wwpMC}.

\subsubsection{Test of integrated subtraction terms}
\label{sect:dipsub-wpw-validation-intsubterms-fi}
\begin{figure}
  \centering
  \scalebox{.80}{\input{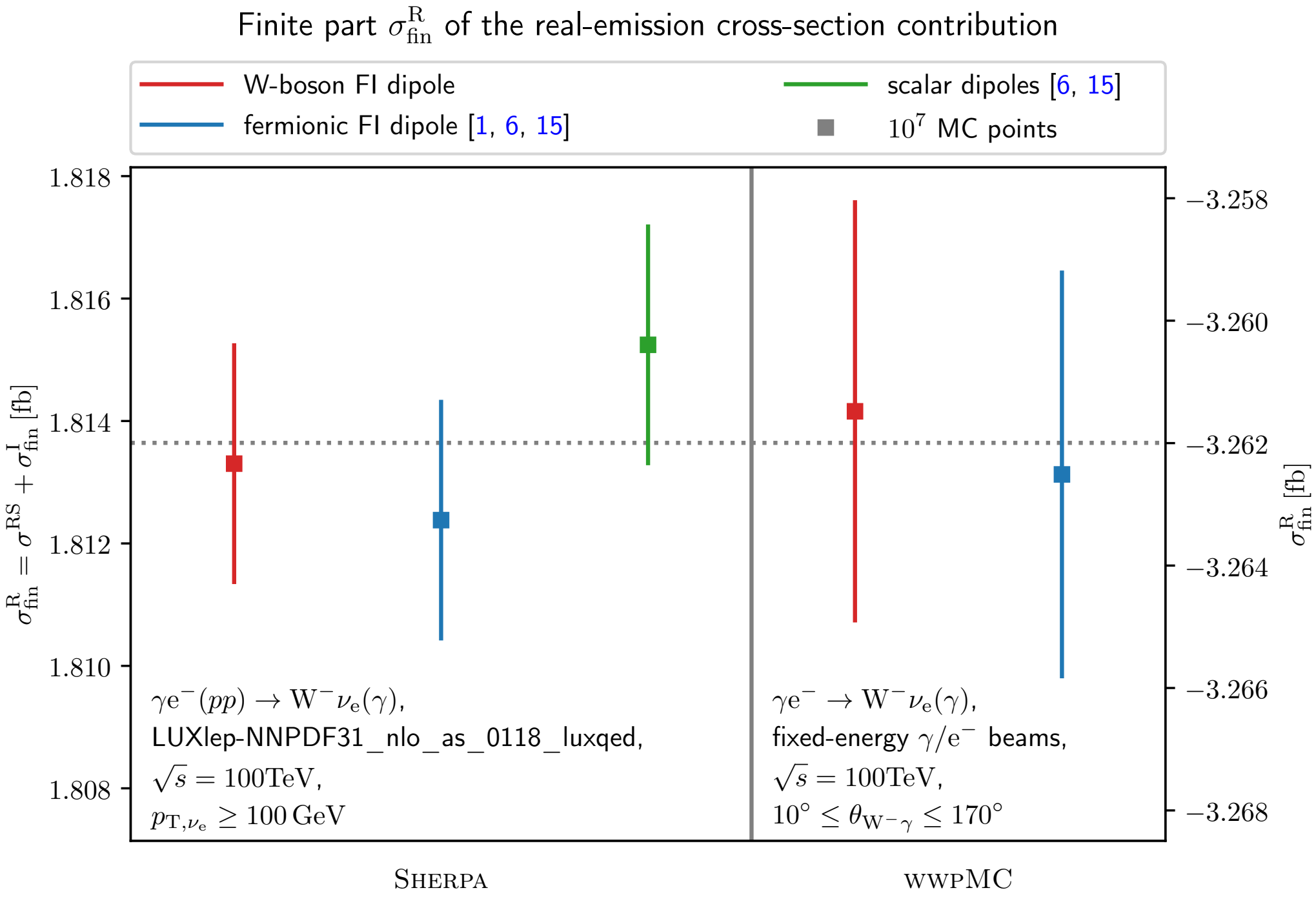}}
  \caption{%
    Comparison of $\sigRfin$ from Table~\ref{tab:xs-tab-PeWnuP},
    obtained in different subtraction schemes with the \gls{mc}
    codes~\textsc{Sherpa} and~\textsc{wwpMC}.
    The~\textsc{wwpMC} computations are performed for a photon-electron
    collider with fixed beam energies, the~\textsc{Sherpa} results are
    obtained for collisions of protons with non-zero photon/lepton
    content parametrized through the \gls{pdf} {\tt
    LUXlep-NNPDF31\_nlo\_as\_0118\_luxqed}.
    While the collinear \gls{is} singularity is regularized by a
    non-zero electron mass in the~\textsc{wwpMC} calculation, it is
    treated in \gls{dr} and combined with a
    collinear counterterm in the~\textsc{Sherpa} setup.
    All results have been computed with $10^7$ \gls{mc} points;
    the dashed gray lines show their average.
  }
  \label{fig:sigr-fin-plot-PeWnuP}
\end{figure}
\paragraph{Photon--electron collider with fixed beam energies; wwpMC.}
In the computation of the integrated subtraction terms, we are, once
more, concerned with their finite contributions in \gls{dr} for the soft singularity,
\begin{align}
  \sigIfin
  &= \frac{1}{F}
  \int \D \Phi_1 \,
  \left|\mathcal{M}_\mathrm{sub,\,dimreg,\,fin}\right|^2
  \nonumber\\
  &= \frac{1}{F}
  \int \D \Phi(p_\mathrm{e},p_\mathrm{W},k) \,
  \left|\mathcal{M}_{\mathrm{sub,\,dimreg,\,fin},\mathrm{W}^- \mathrm{e}^-}(p_\mathrm{W},p_\mathrm{e},k)\right|^2
  \nonumber\\
  &\phantom{{}={}}
  + \frac{1}{F}
  \int \D \Phi(p_\mathrm{e},p_\mathrm{W},k) \,
  \left|\mathcal{M}_{\mathrm{sub,\,dimreg,\,fin},\mathrm{e}^- \mathrm{W}^-}(p_\mathrm{e},p_\mathrm{W},k)\right|^2
  ,
  \label{eq:def-sigIfin-PeWnuP-if}
\end{align}
where the terms on the r.h.s.\ are defined by substituting
\begin{align}
  G^{\mathrm{(sub)}}_{\mathrm{W}^- \mathrm{e}^-,X}
  \to
  G^{\mathrm{(sub)}}_{\mathrm{W}^- \mathrm{e}^-,X,\, \mathrm{dimreg,\, fin}}
  ,\qquad
  G^{\mathrm{(sub)}}_{\mathrm{e}^- \mathrm{W}^-}
  \to
  G^{\mathrm{(sub)}}_{\mathrm{e}^- \mathrm{W}^-,\, \mathrm{dimreg,\, fin}},
  \quad X=\mathrm{W},\mathrm{G},
  \label{eq:fi-if-finite-endpoints}
\end{align}
in~\eqref{eq:PeWnuP-int-dipterms-simp-fi}, \eqref{eq:PeWnuP-int-dipterms-simp-if}
and~\eqref{eq:PeWnuP-int-dipterms-ferm-simp-fi},
with
\begin{align}
  G^{\mathrm{(sub)}}_{\mathrm{W}^- \mathrm{e}^-, \mathrm{W},\, \mathrm{dimreg}}
  &=
  \frac{(4 \pi)^\epsilon}{\Gamma(1-\epsilon)}
  \frac{1}{\epsilon}
  \bigg[1-\ln \bigg(1-\frac{\bar{P}_{ia}^2}{m_i^2}\bigg)\bigg]
  +
  G^{\mathrm{(sub)}}_{\mathrm{W}^- \mathrm{e}^-, \mathrm{W} ,\, \mathrm{dimreg,\, fin}}
  ,
  \nonumber\\
  G^{\mathrm{(sub)}}_{\mathrm{W}^- \mathrm{e}^-, \mathrm{G},\, \mathrm{dimreg}}
  &=
  G^{\mathrm{(sub)}}_{\mathrm{W}^- \mathrm{e}^-, \mathrm{G},\, \mathrm{dimreg,\, fin}}
  ,
  \nonumber\\
  G^{\mathrm{(sub),\,ferm}}_{\mathrm{W}^- \mathrm{e}^-,\, \mathrm{dimreg}}
  &=
  \frac{(4 \pi)^\epsilon}{\Gamma(1-\epsilon)}
  \frac{1}{\epsilon}
  \bigg[1-\ln \bigg(1-\frac{\bar{P}_{ia}^2}{m_i^2}\bigg)\bigg]
  +
  G^{\mathrm{(sub),\,ferm}}_{\mathrm{W}^- \mathrm{e}^-,\, \mathrm{dimreg,\, fin}}
  ,
  \nonumber\\
  G^{\mathrm{(sub)}}_{\mathrm{e}^- \mathrm{W}^-,\, \mathrm{dimreg}}
  &=
  \frac{(4 \pi)^\epsilon}{\Gamma(1-\epsilon)}
  \frac{1}{\epsilon}
  \bigg[1+\ln \bigg(\frac{m_a^2 \big( m_i^2 - \bar{P}_{ia}^2\big)}{\bar{P}_{ia}^4}\bigg)\bigg]
  +
  G^{\mathrm{(sub)}}_{\mathrm{e}^- \mathrm{W}^- ,\, \mathrm{dimreg,\, fin}}
  .
  \label{eq:def-Gfin-PeWnuP-if-and-fi}
\end{align}
The functions
$G^{\mathrm{(sub)}}_{ia,\mathrm{dimreg}}$ are derived in
Appendix~\ref{sect:dip-dimreg}.

%%%%%

We further split
\begin{align}
  \sigIfin = \sigIconv + \sigIendpfin
  ,
  \label{eq:def-sigIfin-PeWnuP-split}
\end{align}
where $\sigIconv$ collects the $x$-convolution contributions
from~\eqref{eq:PeWnuP-int-dipterms-simp-fi}, \eqref{eq:PeWnuP-int-dipterms-simp-if},
and~\eqref{eq:PeWnuP-int-dipterms-ferm-simp-fi},
while $\sigIendpfin$ represents the endpoint contributions after
performing~\eqref{eq:fi-if-finite-endpoints} and \eqref{eq:def-Gfin-PeWnuP-if-and-fi}.
As noted before, the collinear \gls{is} singularity is regularized using
a small electron mass that appears explicitly in the \gls{if} functions
$\mathcal{G}^{\mathrm{(sub)}}_{\mathrm{e}^- \mathrm{W}^-}$
and~$G^{\mathrm{(sub)}}_{\mathrm{e}^- \mathrm{W}^-}$.
The quantity
\begin{align}
  \sigRfin
  = \sigRS + \sigIconv + \sigIendpfin
  \label{eq:def-sigRfin-PeWnuP}
\end{align}
must yield the same result in different subtraction schemes.
In Table~\ref{tab:xs-tab-PeWnuP}, we show results for $\sigRS$,
$\sigIconv$, $\sigIendpfin$, and $\sigRfin$, obtained with
\textsc{wwpMC} for
the dedicated W-boson
subtraction terms from Section~\ref{sect:dipsub-wpw-fi} and the
surrogate fermion subtraction terms from~\cite{dittmaier1999photonrad}.
The data for $\sigRfin$ is also plotted in
Figure~\ref{fig:sigr-fin-plot-PeWnuP} to facilitate comparison.
Indeed, we observe consistency between the computed $\sigRfin$ values.
We note that $10^7$ \gls{mc} points are required for the \gls{ps}
integrations to converge.
\paragraph{Proton-proton collider with photon/lepton \gls{pdf}; Sherpa.}
Finally, for our proton-proton collider setup, we compute $\sigRfin$
with \textsc{Sherpa} using the dedicated W-boson
subtraction terms from Section~\ref{sect:dipsub-wpw-fi}, the surrogate
fermion subtraction terms
from~\cite{dittmaier1999photonrad,catani2002massivedipole}, and the
scalar subtraction terms
from~\cite{catani2002massivedipole,Schonherr:2017qcj}.
Instead of the angular cut on the W boson, we require that the
transverse momentum of the neutrino is larger than $100\,\GeV$.
We show our results in
Figure~\ref{fig:sigr-fin-plot-PeWnuP}, observing consistency between all
computed values.
In these computations, we use the \gls{if} dipoles
from~\cite{catani2002massivedipole}, regularizing both soft and
collinear \gls{is} singularities with \gls{dr}; the electron mass is
strictly set to zero.
Instead, the collinear \gls{is} singularity is absorbed into a collinear
counterterm.
The scale of \gls{dr} is computed as $H_T$, the scalar sum of transverse momenta of the \gls{fs} particles.
Again, only the finite parts of all integrated dipole contributions are
kept in the computation of \sigIfin.

\section{Summary and outlook}
\label{sect:summary}
In this paper, we have employed
the \gls{ew} splitting functions for
unpolarized $\mathrm{W} \to \mathrm{W} \gamma$ branchings
from~\cite{ewsplittings2025} to work out the dipole subtraction
formalism for the emission of photons from W bosons.
Our extended dipole subtraction formalism is capable of extracting all
singularities and enhancements associated to the emission of soft and/or
collinear \glshyph{fs} photons in generic processes of the 
electroweak Standard Model
for \gls{ir}-safe
observables and massless \gls{is} particles.
For this, we formulate differential \gls{ff} and \gls{fi} subtraction
terms and perform their 
analytic integration over the
\gls{ps} of the emitted photon.
Therein, special care is taken
to render the evaluation of the azimuthal part of the integral over the
photon \gls{ps} as simple as possible. 
Specifically, the integrated subtraction function may be evaluated in
arbitrary frames of reference without ambiguities regarding the
definition of longitudinal and transverse W-boson polarization vectors.
The general structure of our formalism closely follows that
of~\cite{dittmaier1999photonrad,dittmaier2008polarized}
for massive fermions.
While we work in mass regularization for soft and collinear
singularities, we also give
the translation into the \gls{dr} scheme
for soft singularities.

%%%%%

We have implemented the 
new formalism into the \gls{mc} event generator
\textsc{Sherpa} and a custom computer program \textsc{wwpMC}.
We have thoroughly checked the results between these two numerical frameworks
and assessed the performance of the new subtraction method for the
processes
$\nu_\mathrm{e}\bar\nu_\mathrm{e} \to \mathrm{W}^+ \mathrm{W}^- \gamma$
and
$\gamma \mathrm{e}^- \to \mathrm{W}^- \nu_\mathrm{e} \gamma$.
We observe that the new formalism properly isolates the soft
singularities and collinear enhancements from the squared real-emission
matrix element, as required.
This is assessed in two ways:
first, using deliberately constructed trajectories into
soft and collinear \gls{ps} regions;
second, performing the \gls{mc}
integration of the real-subtracted cross section.
On top of that,
the cancellation of the differential and integrated
subtraction terms after their integration over the respective \gls{ps}
is confirmed numerically
by comparing \gls{nlo} cross-section results to counterparts obtained
with fermionic and scalar surrogate subtraction functions.

%%%%%

The presented formalism is, in first place, designed for collinear-safe
observables which do not resolve W~bosons and collinear photons, but
still can be used for collinear-unsafe observables, though
at the cost of
some non-perfect isolation of collinear logarithms. 
Specifically, this is relevant in view of experimental analyses
that recombine near-collinear pairs of
photons and the decay products of W bosons before
reconstructing the latter.
We have also described the generalization of the formalism to 
collinear-unsafe observables in the case of ultra-high scattering 
energies (see appendix).

%%%%%

Several further developments are left for future work.
First, our formalism could be extended to dipole terms 
for further splittings involving photons and W~bosons.
Of particular phenomenological relevance in this context
are the \gls{ii} and \gls{if} dipole terms for
the \gls{is}
splitting process $\gamma \to \mathrm{W}^+ \mathrm{W}^-$.
Second, in the development of the dipole formalism for the specific case
of photon radiation off
W~bosons, we have addressed and solved several
technical issues that occur in the same way for more general \gls{ew}
emission processes.
This facilitates the extension of the subtraction formalism to 
virtually all EW splittings for which quasi-collinear factorization
formulas have already been worked out in~\cite{ewsplittings2025}.
This EW subtraction formalism would enable us to extract all
soft--collinear singularities from any LO amplitude squared 
in the ultra-high-energy limit, where energies $E$ are much larger than
any particle mass $m$ and amplitudes can essentially be
evaluated in the unbroken phase of the theory.
The integrated EW subtraction function then provides a ``massification''
of the underlying amplitude in the various soft--collinear emission limits.
The logarithms $\ln^2(m/E)$ and $\ln(m/E)$ provide the leading contributions
from any possible emission of EW particles in the high-energy limit,
i.e.\ the real-emission counterpart to the logarithms of the virtual EW
corrections originating from soft--collinear exchange of EW particles,
which have been calculated in \cite{Denner:2000jv,Denner:2001gw}
at the one-loop level.
According to the \gls{kln}
theorem~\cite{kinoshita1962mass,lee1964degenerate},
the mass-singular logarithms of the real and virtual corrections have to cancel
for sufficiently inclusive observables, a fact that could be used
as check on the singular parts of the integrated EW subtraction function.

%%%%% appendix
  
\appendix
\section*{Appendix}

\section{Translation of
  %mass-regularized
  integrated dipole terms to dimensional regularization
  for soft singularities
  and CSDT convention}
\label{sect:dip-dimreg}
\subsection{FF dipoles for W-boson emitters}
\label{sect:w-dip-dimreg-ff}
We now discuss the translation of the functions
$G^{\mathrm{(sub)}}_{W j,\mathrm{W}}$ and $G^{\mathrm{(sub)}}_{W j,\mathrm{G}}$
from~\eqref{eq:dipsub-ff-wpw-cap-g-res} and~\eqref{eq:dipsub-ff-wpw-cap-g-res-mk0}
into the \gls{dr} scheme for
soft singularities via~\eqref{eq:trans-massreg-dimreg}.
Specifically, we write the resulting objects
$G^{\mathrm{(sub)}}_{W j,\mathrm{W},\mathrm{dimreg}}$
and
$G^{\mathrm{(sub)}}_{W j,\mathrm{G},\mathrm{dimreg}}$
in the conventions
from~\cite{catani2002massivedipole,Schonherr:2017qcj}, which are
employed by \textsc{Sherpa}'s implementation of the dipole subtraction
algorithm, see~\cite{Gleisberg:2007md,Schonherr:2017qcj}.
In detail, we decompose
\begin{align}
  G^{\mathrm{(sub)}}_{W j, \mathrm{W}, \mathrm{dimreg}}
  &=
  \frac{1}{\big(Q^\mathrm{ph}_i\big)^2}
  \frac{(4 \pi)^\epsilon}{\Gamma(1-\epsilon)}
  \begin{aligned}[t]
    \bigg[
      &
      \big(Q^\mathrm{ph}_i\big)^2
      \bigg(\frac{\mu^2}{s_{ij}}\bigg)^\epsilon
      \bigg(
        \mathcal{V}_\mathrm{W} (s_{ij},m_i,m_j;\epsilon)
        + \mathcal{V}^- (s_{ij},m_i,m_j;\epsilon)
        - \frac{\pi^2}{3}
      \bigg)
      \\
      &{}
      +\Gamma_\mathrm{W}(\mu,s_{ij};\epsilon)
      +\gamma_\mathrm{W} \ln \frac{\mu^2}{s_{ij}} + \gamma_\mathrm{W} + K_\mathrm{W}
      +\orderof{\epsilon}
    \bigg]
    ,
  \end{aligned}
  \nonumber\\
  G^{\mathrm{(sub)}}_{W j, \mathrm{G}, \mathrm{dimreg}}
  &=
  \mathcal{V}_\mathrm{G} (s_{ij},m_i,m_j;\epsilon) - \frac{\pi^2}{3}
  +\orderof{\epsilon}
  ,
  \label{eq:Gij-decomp}
\end{align}
with $s_{ij} = 2 \tilde p_i \tilde p_j = \bar P_{ij}^2$.
Here, we choose
\begin{align}
  \Gamma_\mathrm{W} (\mu,s_{ij};\epsilon)
  =
  \frac{1}{\epsilon}
  + \ln \bigg(\frac{\mu^2}{s_{ij}}\bigg)
  ,\qquad
  \gamma_\mathrm{W} = 0
  ,\qquad
  K_\mathrm{W}=0
  \label{eq:gam-k-w}
\end{align}
and further split
\begin{align}
  \mathcal{V}_\mathrm{W} (s_{ij},m_i,m_j;\epsilon)
  &=
  \mathcal{V}^\mathrm{(S)} (s_{ij},m_i,m_j;\epsilon)
  +
  \mathcal{V}^\mathrm{(NS)}_\mathrm{W} (s_{ij},m_i,m_j;\epsilon)
  ,
  \nonumber\\
  \mathcal{V}_\mathrm{G} (s_{ij},m_i,m_j;\epsilon)
  &=
  \mathcal{V}^\mathrm{(NS)}_\mathrm{G} (s_{ij},m_i,m_j;\epsilon)
  ,
  \label{eq:iop-vs-vns-decomposition}
\end{align}
with~\cite{catani2002massivedipole}
\begin{align}
  \mathcal{V}^\mathrm{(S)} (s_{ij},m_i,m_j;\epsilon)
  &=
  \frac{1}{v_{ij}}
  \bigg(\frac{P_{ij}^2}{s_{ij}}\bigg)^\epsilon
  \bigg[
      \frac{1}{\epsilon^2}
      \bigg(
        1
        -\frac{1}{2} \rho_i^{-2\epsilon}
        -\frac{1}{2} \rho_j^{-2\epsilon}
      \bigg)
      -
      \frac{\pi^2}{12}
      \big(
        \theta(m_i)+\theta(m_j)
      \big)
  \bigg]
  \label{eq:vs-def}
\end{align}
and the following expansion in $\epsilon$,
\begin{align}
  \mathcal{V}^\mathrm{(S)} (s_{ij},m_i>0,m_j>0;\epsilon)
  &=
  \frac{1}{v_{ij}}
  \bigg[
      \frac{1}{\epsilon}
      \ln \rho
      -
      \frac{1}{4}
      \ln^2 \rho_i^2
      -
      \frac{1}{4}
      \ln^2 \rho_j^2
      -
      \frac{\pi^2}{6}
      +
      \ln \rho
      \ln \bigg(\frac{P_{ij}^2}{s_{ij}}\bigg)
  \bigg]
  +\orderof{\epsilon},
  \nonumber\\
  \mathcal{V}^\mathrm{(S)} (s_{ij},m_i>0,m_j=0;\epsilon)
  &=
  \frac{1}{2\epsilon^2}
  +\frac{1}{2\epsilon} \ln \bigg(\frac{m_i^2}{s_{ij}}\bigg)
  -\frac{1}{4} \ln^2 \bigg(\frac{m_i^2}{s_{ij}}\bigg)
  -\frac{\pi^2}{12}
  \nonumber\\
  &\phantom{{}={}}{}
  -\frac{1}{2} \ln \bigg(\frac{m_i^2}{s_{ij}}\bigg) \ln \bigg(\frac{s_{ij}}{P_{ij}^2}\bigg)
  -\frac{1}{2} \ln \bigg(\frac{m_i^2}{P_{ij}^2}\bigg) \ln \bigg(\frac{s_{ij}}{P_{ij}^2}\bigg)
  +\orderof{\epsilon}
  ,
  \label{eq:vs-exp}
\end{align}
for $m_i>0,m_j>0$ and $m_i>0,m_j=0$, respectively.
Here, the variables
\begin{align}
  v_{ij}^2 =  \frac{\lambda_{ij}}{\bar P_{ij}^4}
  ,\qquad
  \rho_i^2 = a_1
  ,\qquad
  \rho^2 = a_2
  ,\qquad
  \rho_j = \frac{\rho}{\rho_i} = \sqrt{\frac{a_2}{a_1}}
  \label{eq:vij-rho-def}
\end{align}
have been introduced.
In~\eqref{eq:Gij-decomp}, we extended the structure found in~(6.16)
of~\cite{catani2002massivedipole} by the term
\begin{align}
  \mathcal{V}^- (s_{ij},m_i>0,m_j>0;\epsilon)
  &=
  \frac{1}{v_{ij}}
  \left[
    \frac{\ln \rho_i}{\epsilon}
    - \frac{\ln \rho_j}{\epsilon}
  \right],
  \nonumber\\
  \mathcal{V}^- (s_{ij},m_i>0,m_j=0;\epsilon)
  &=
  -\frac{1}{2\epsilon^2}
  +\frac{1}{2\epsilon} \ln \bigg(\frac{m_i^2}{P_{ij}^2}\bigg)
  +\frac{1}{2\epsilon} \ln \bigg(\frac{s_{ij}}{P_{ij}^2}\bigg)
  ,
  \label{eq:vmin-def}
\end{align}
which absorbs remaining poles in $\epsilon$.
These contributions do not appear in the integrated dipoles
from~\cite{catani2002massivedipole}.
Here, they are part of the antisymmetric contributions
\begin{align}
  I^\mathrm{eik}_-\left(\mu_i,\mu_j;\epsilon\right)
  =
  \frac{1}{2}
  \left(
    I^\mathrm{eik}\left(\mu_i,\mu_j;\epsilon\right)
    -
    I^\mathrm{eik}\left(\mu_j,\mu_i;\epsilon\right)
  \right)
  ,\quad
  \mu_i=\frac{m_i}{\sqrt{P_{ij}^2}}
  ,\quad
  \mu_j=\frac{m_j}{\sqrt{P_{ij}^2}}
  \label{eq:Ieik-}
\end{align}
to the \emph{eikonal integral} $I^\mathrm{eik}$, see Section~5.1.3 and
Appendix~A of~\cite{catani2002massivedipole}.
The antisymmetric parts 
drop out when summed over all possible
combinations of emitter $i$ and spectator $j$.
Hence, $I^\mathrm{eik}_-$ is explicitly removed from the results for
the individual integrated dipole terms
of~\cite{catani2002massivedipole}, while
the corresponding contributions remain in our functions
from~\eqref{eq:Gij-decomp}.
Thus, the naive combination of the latter
with integrated dipole terms from~\cite{catani2002massivedipole,Schonherr:2017qcj}
would lead to inconsistencies.
When implementing our W-boson dipole subtraction formalism into
\textsc{Sherpa}, we take care of this issue by adding a term 
\begin{alignat}{3}
  \mathcal{V}^{-}_{\mathrm{CSDT}} (s_{ij},m_i,m_j;\epsilon)
  &
  \lefteqn{
    {}=
    \mathcal{V}^{\mathrm{(S)},-}_{\mathrm{CSDT}} (s_{ij},m_i,m_j;\epsilon)
    +
    \mathcal{V}^{\mathrm{(NS)},-}_{\mathrm{CSDT}} (s_{ij},m_i,m_j)
    ,
  }
  \nonumber\\
  \mathcal{V}^{\mathrm{(S)},-}_{\mathrm{CSDT}} (s_{ij},m_i,m_j;\epsilon)
  &
  \lefteqn{
    {}=
    \frac{1}{v_{ij}}
    \bigg(\frac{P_{ij}^2}{s_{ij}}\bigg)^\epsilon
    \bigg[
        \frac{1}{\epsilon^2}
        \bigg(
          -\frac{1}{2} \rho_i^{-2\epsilon}
          +\frac{1}{2} \rho_j^{-2\epsilon}
        \bigg)
        -
        \frac{\pi^2}{12}
        \big(
          \theta(m_i)-\theta(m_j)
        \big)
    \bigg]
    ,
  }
  \nonumber\\
  \mathcal{V}^{\mathrm{(NS)},-}_{\mathrm{CSDT}} (s_{ij},m_i,m_j)
  &=
  -\frac{1}{v_{ij}}
  \bigg[
    &&
    2\ln\bigg(\frac{\rho_i}{\rho_j}\bigg) \ln\bigg(1-\frac{2 m_i m_j}{s_{ij}}\bigg)
    +\Li_2(1-\rho_i^2)
    -\Li_2(1-\rho_j^2)
    \nonumber\\
    &&&{}+2\Big(f(\mu_i,\mu_j)-f(\mu_j,\mu_i)\Big)
  \bigg]
  ,
  \label{eq:vmin-csdt}
\end{alignat}
to the functions $\mathcal{V}_i$
from~\cite{catani2002massivedipole,Schonherr:2017qcj},
where $f$ is given in Appendix~A of~\cite{catani2002massivedipole} and
$\mathcal{V}^\mathrm{(S),-}_{\mathrm{CSDT}}$ has the following
expansions in $\epsilon$,
\begin{align}
  \mathcal{V}^\mathrm{(S),-}_{\mathrm{CSDT}} (s_{ij},m_i>0,m_j>0;\epsilon)
  &=
  \frac{1}{v_{ij}}
  \bigg[
      \frac{1}{\epsilon}
      \ln \frac{\rho_i}{\rho_j}
      -
      \ln \frac{\rho_i}{\rho_j}
      \bigg(
        \ln \rho - \ln \frac{P_{ij}^2}{s_{ij}}
      \bigg)
  \bigg]
  +\orderof{\epsilon}
  \nonumber\\
  \mathcal{V}^\mathrm{(S),-}_{\mathrm{CSDT}} (s_{ij},m_i>0,m_j=0;\epsilon)
  &=
  -\frac{1}{2\epsilon^2}
  +\frac{1}{2\epsilon} \bigg(
    \ln \frac{m_i^2}{P_{ij}^2}
    +
    \ln \frac{s_{ij}}{P_{ij}^2}
    \bigg)
  -\frac{1}{4} \bigg(
    \ln \frac{m_i^2}{P_{ij}^2}
    +
    \ln \frac{s_{ij}}{P_{ij}^2}
    \bigg)^2
  \nonumber\\
  &\phantom{{}={}}{}
  -\frac{\pi^2}{12}
  +\orderof{\epsilon}
  \nonumber\\
  \mathcal{V}^\mathrm{(S),-}_{\mathrm{CSDT}} (s_{ij},m_i=0,m_j>0;\epsilon)
  &= - \mathcal{V}^\mathrm{(S),-}_{\mathrm{CSDT}} (s_{ij},m_j>0,m_i=0;\epsilon)
  ,
  \nonumber\\
  \mathcal{V}^\mathrm{(S),-}_{\mathrm{CSDT}} (s_{ij},m_i=0,m_j=0;\epsilon)
  &= 0
  .
  \label{eq:vsmin-exp}
\end{align}
For a massless spectator, the non-singular part $\mathcal{V}^\mathrm{(NS),-}_{\mathrm{CSDT}}$ is to be understood as the limit $m_j\to0$,
\begin{align}
  \mathcal{V}^\mathrm{(NS),-}_{\mathrm{CSDT}}
  (s_{ij},m_i>0,m_j=0)
  &=
  \frac{\pi^2}{2}
  -3\,\Li_2\big(1-m_i^2/P_{ij}^2\big)
  .
  \label{eq:vnsmin-mj0}
\end{align}
This ensures that our new integrated W-boson dipole terms can be used
consistently together with the integrated dipole terms
from~\cite{catani2002massivedipole,Schonherr:2017qcj} that had already
been implemented into \textsc{Sherpa}.

%%%%%

The inclusion of the terms~\eqref{eq:vmin-def} in~\eqref{eq:Gij-decomp}
ensures that the expression $\mathcal{V}^\mathrm{(NS)}_\mathrm{W}$ is
free of poles in~$\epsilon$.
Specifically, comparing with~\eqref{eq:dipsub-ff-wpw-cap-g-res}
and~\eqref{eq:dipsub-ff-wpw-cap-g-res-mk0},
we obtain
\begin{align}
  \mathcal{V}^\mathrm{(NS)}_\mathrm{W} (s_{ij},m_i,m_j)
  ={}&
  \frac{1}{3}
  \begin{aligned}[t]
    \vast[
      &
      \frac{2 a_3^2 m_j^2}{\Big(m_j + \sqrt{P^2_{ij}}\Big)^2}
        \ln\bigg(\frac{2 a_3 m_i m_j}{s_{ij}}\bigg)
      + \frac{a_3^2 \sqrt{P^2_{ij}} + m_j}{m_j + \sqrt{P^2_{ij}}}
      \\*
      &{} 
      + 22 \ln(a_3)
      - 6 \ln(1-a_3^2)
      - 3 \ln\bigg(\frac{m_i^2}{s_{ij}}\bigg)
      + \pi^2
      + 5
    \vast]
  \end{aligned}
  \nonumber\\*
  &+
  \frac{1}{v_{ij}}
  \begin{aligned}[t]
    \bigg[
      &
      2 \ln(\rho_i) \ln\bigg(\frac{m_j^2}{\rho^2 v_{ij}^2 s_{ij}}\bigg)
      - \ln(\rho) \ln\bigg(\frac{P_{ij}^2}{s_{ij}}\bigg)
      + 2 \Li_2(\rho_i^2)
      \\*
      &{}
      + 8 \Li_2\bigg(-\frac{\rho}{\rho_i}\bigg)
      + 4 \ln^2(\rho)
      + 5 \ln^2(\rho_i)
      + \ln^2(\rho_j)
      + \frac{7 \pi^2}{6}
      + A(P_{ij})
    \bigg],
  \end{aligned}
  \nonumber\\
  \mathcal{V}^\mathrm{(NS)}_\mathrm{G} (s_{ij},m_i,m_j)
  ={}&
  -
  \frac{1}{v_{ij}}
  \bigg[
    4 \Li_2\bigg(- \frac{\rho}{\rho_i}\bigg)
    + 4 \Li_2(- \rho \rho_i) 
    + 4 \ln^2(\rho)
    + 2 \ln^2(\rho_i)
    + \frac{4}{3} \pi^2
    + A(P_{ij})
  \bigg]
  \nonumber\\*
  &{}
  - \frac{10}{3} \ln(a_3)
  + \frac{\pi^2}{3}
  + \frac{
      2 a_3^2 m_j^2
      (s_{ij} - 3 m_i^2)
    }{
      3
      \Big(\sqrt{P^2_{ij}}+m_j\Big)^3
      \Big(\sqrt{P^2_{ij}}-m_j\Big)
    }
    \ln\bigg(\frac{2 a_3 m_i m_j}{s_{ij}}\bigg)
  \nonumber\\*
  &{}
  + (1-a_3^2)
    \vast[
      \frac{
        2 a_3^2
        \Big(2 m_j^2 - 3 m_j \sqrt{P_{ij}^2}-P_{ij}^2\Big)
      }{
        3 \Big(m_j + \sqrt{P_{ij}^2}\Big)^2
      }
      -
      \frac{
        m_j
      }{
        3 \Big(m_j + \sqrt{P_{ij}^2}\Big)
      }
      +
      1
    \vast]
  .
  \label{eq:vns-def-massive}
\end{align}
For a massless spectator, $m_j=0$, we get
\begin{align}
  \mathcal{V}^\mathrm{(NS)}_\mathrm{W} (s_{ij},m_i,m_j=0)
  ={}&
  \ln\bigg(\frac{s_{ij}}{P_{ij}^2}\bigg)
  +\frac{8}{3}\ln\bigg(\frac{m_i^2}{P_{ij}^2}\bigg)
  -2\ln\bigg(1-\frac{m_i^2}{P_{ij}^2}\bigg)
  +\frac{1}{4}\ln^2\bigg(\frac{m_i^2}{s_{ij}}\bigg)
  \nonumber\\
  &{}
  +\ln\bigg(\frac{s_{ij}}{P_{ij}^2}\bigg)
  \bigg(
    \frac{3}{2} \ln\bigg(\frac{m_i^2}{P_{ij}^2}\bigg)
    +
    \frac{1}{2} \ln\bigg(\frac{m_i^2}{s_{ij}}\bigg)
  \bigg)
  +2\Li_2\bigg(\frac{m_i^2}{P_{ij}^2}\bigg)
  +\frac{m_i^2}{3 P_{ij}^2}
  \nonumber\\
  &{}
  +2\bigg(
    \arctan\left(\frac{m_i}{\sqrt{s_{ij}}}\right)
    -
    \frac{\pi}{2}
  \bigg)^2 
  +\frac{\pi^2}{12}
  +\frac{5}{3}
  ,
  \nonumber\\
  \mathcal{V}^\mathrm{(NS)}_\mathrm{G} (s_{ij},m_i,m_j=0)
  ={}&
  -\frac{5}{3}\ln\bigg(\frac{m_i^2}{P_{ij}^2}\bigg)
  -\frac{1}{2}\ln^2\bigg(\frac{m_i^2}{P_{ij}^2}\bigg)
  -2\bigg(
    \arctan\bigg(\frac{m_i}{\sqrt{s_{ij}}}\bigg)
    -
    \frac{\pi}{2}
  \bigg)^2 
  \nonumber\\
  &{}
  + \frac{\pi^2}{3}
  + \frac{s_{ij}}{P_{ij}^2}\left( 1-\frac{2m_i^2}{3 P_{ij}^2}\right)
  .
  \label{eq:vns-def}
\end{align}

\subsection{FF dipoles for fermion emitters from~\cite{dittmaier1999photonrad}}
\label{sect:ditt-fermion-dip-dimreg-ff}
We briefly repeat the procedure from the previous section for the
integrated,
unpolarized \gls{ff} dipole terms
from~\cite{dittmaier1999photonrad} with massive fermion emitters.
Performing the substitution~\eqref{eq:trans-massreg-dimreg} in
$G^{\mathrm{(sub)}}_{f j} = G^{\mathrm{(sub)}}_{f j,+}+G^{\mathrm{(sub)}}_{f j,-}$,
where the latter two functions are taken from (4.10) of~\cite{dittmaier1999photonrad},
we obtain
\begin{align}
  G^{\mathrm{(sub)}}_{f j, \mathrm{dimreg}}
  =
  \frac{1}{\big(Q^\mathrm{ph}_i\big)^2}
  \frac{(4 \pi)^\epsilon}{\Gamma(1-\epsilon)}
  \bigg[
    &
    \big(Q^\mathrm{ph}_i\big)^2
    \bigg(\frac{\mu^2}{s_{ij}}\bigg)^\epsilon
    \bigg(
      \mathcal{V}_f (s_{ij},m_i,m_j;\epsilon)
      + \mathcal{V}^- (s_{ij},m_i,m_j;\epsilon)
      - \frac{\pi^2}{3}
    \bigg)
    \nonumber
    \\
    &{}
    +\Gamma_f(\mu,m_i;\epsilon)
    +\gamma_f \ln \frac{\mu^2}{s_{ij}} + \gamma_f + K_f
    +\orderof{\epsilon}
  \bigg]
  ,
  \label{eq:Gij-decomp-ferm}
\end{align}
with~\cite{Schonherr:2017qcj}
\begin{align}
  \Gamma_f (\mu,m_f;\epsilon)
  =
  \big(Q^\mathrm{ph}_f\big)^2
  \bigg(
    \frac{1}{\epsilon}
    + \frac{1}{2} \ln \frac{m_f^2}{\mu^2}
    - 2
  \bigg)
  ,\qquad
  \gamma_f = \frac{3}{2} \big(Q^\mathrm{ph}_f\big)^2
  ,\qquad
  K_f = \bigg(\frac{7}{2} - \frac{\pi^2}{6}\bigg)\big(Q^\mathrm{ph}_f\big)^2
  ,
  \label{eq:gam-k-ferm}
\end{align}
and $\mathcal{V}^-$ as defined in~\eqref{eq:vmin-def}.
Finally, decomposing
\begin{align}
  \mathcal{V}_f (s_{ij},m_i,m_j;\epsilon)
  &=
  \mathcal{V}^\mathrm{(S)} (s_{ij},m_i,m_j;\epsilon)
  +
  \mathcal{V}^\mathrm{(NS)}_f (s_{ij},m_i,m_j)
  \label{eq:iop-vs-vns-decomposition-ferm}
\end{align}
yields the contribution
\begin{alignat}{3}
  \mathcal{V}^\mathrm{(NS)}_f (s_{ij},m_i,m_j)
  ={}&
  \lefteqn{
    \frac{1}{2}
    \bigg[
      - 4 \ln (1-a_3^2)
      + 6 \ln (a_3)
      - 3 \ln \bigg(\frac{m_i^2}{s_{ij}}\bigg)
      + a_3^2
      - 3
      + \pi^2
    \bigg]
    }
  \nonumber\\*
  &+
  \frac{1}{v_{ij}}
  \bigg[
    &&
    2 \ln(\rho_i)\ln\bigg(\frac{m_j^2}{\rho^2 v_{ij}^2 s_{ij}}\bigg)
    + 4 \Li_2\bigg(-\frac{\rho}{\rho_i}\bigg)
    - 4 \Li_2(-\rho \rho_i)
    \nonumber\\
    &&&{}
    + 2 \Li_2(\rho_i^2)
    - \ln(\rho) \ln\bigg(\frac{P_{ij}^2}{s_{ij}}\bigg)
    + 3 \ln^2 (\rho_i) + \ln^2 (\rho_j)
    - \frac{\pi^2}{6}
  \bigg]
  ,
\end{alignat}
which is free of $\epsilon$-poles.
In the case of a massless spectator, $m_j=0$, we obtain
\begin{align}
  \mathcal{V}^\mathrm{(NS)}_f (s_{ij},m_i,m_j=0)
  ={}&
  \frac{3}{2}\ln\bigg(\frac{s_{ij}}{P_{ij}^2}\bigg)
  -2\ln\bigg(1-\frac{m_i^2}{P_{ij}^2}\bigg)
  -\frac{1}{2}\ln^2\bigg(\frac{m_i^2}{P_{ij}^2}\bigg)
  +\frac{1}{4}\ln^2\bigg(\frac{m_i^2}{s_{ij}}\bigg)
  \nonumber\\
  &{}
  +\frac{1}{2} \ln\bigg(\frac{s_{ij}}{P_{ij}^2}\bigg)
  \bigg(
    3 \ln\bigg(\frac{m_i^2}{P_{ij}^2}\bigg)
    +
    \ln\bigg(\frac{m_i^2}{s_{ij}}\bigg)
  \bigg)
  \nonumber\\
  &{}
  +2 \Li_2 \bigg(\frac{m_i^2}{P_{ij}^2}\bigg)
  +\frac{m_i^2}{2 P_{ij}^2}
  +\frac{\pi^2}{4}-\frac{3}{2}
  .
\end{align}

\subsection{FI dipoles for W-boson emitters}
\label{sect:w-dip-dimreg-fi}
Employing dimensional regularization for soft singularities, our results
for the endpoints of the integrated \gls{fi} W-boson dipole functions translate into
\begin{align}
  G^{\mathrm{(sub)}}_{W a, \mathrm{W}, \mathrm{dimreg}}
  ={}&
  \frac{(4 \pi)^\epsilon}{\Gamma(1-\epsilon)}
  \bigg(\frac{\mu^2}{\tilde s_{ai}}\bigg)^\epsilon
  \frac{1}{\epsilon}\bigg[1-\ln\!\left(2-\dfrac{P_{ia}^2}{m_i^2}\right)\bigg]
  +\Li_2\!\left(\frac{P_{ia}^2}{P_{ia}^2-m_i^2}\right)
  -2\,\Li_2\!\left(\frac{P_{ia}^2}{P_{ia}^2-2m_i^2}\right)
  \nonumber\\
  &{}
  +\frac{1}{2}\ln^2\!\left(\frac{2m_i^2-P_{ia}^2}{m_i^2-P_{ia}^2}\right)
  +\frac{8P_{ia}^4-4m_i^2 P_{ia}^2 -m_i^4}{3P_{ia}^4}\ln\!\left(\dfrac{m_i^2}{m_i^2-P_{ia}^2}\right)
  +\frac{5}{3}
  +\frac{m_i^2}{3P_{ia}^2}
  \label{eq:Gia-W-csdt-convention}
  ,
  \\
  G^{\mathrm{(sub)}}_{W a, \mathrm{G}, \mathrm{dimreg}}
  ={}&
  \Li_2\!\left(\frac{P_{ia}^2}{m_i^2}\right)
  -\frac{4m_i^6-9m_i^4P_{ia}^2+5P_{ia}^6}{3P_{ia}^6}\ln\!\left(\dfrac{m_i^2}{m_i^2-P_{ia}^2}\right)
  -\frac{\pi^2}{6} +1
  -\frac{7m_i^2}{3P_{ia}^2}
  +\frac{4m_i^4}{3P_{ia}^4} 
  \label{eq:Gia-G-csdt-convention}
\end{align}
with $\tilde s_{ai} = 2 p_a \tilde{p}_i$; for $x=1$, one has $\tilde s_{ai} = m_i^2 - P_{ia}^2$.

%%%%%

To convert these results fully into the conventions
of~\cite{catani2002massivedipole,Schonherr:2017qcj} (required for the
implementation into~\textsc{Sherpa}), a further step needs to be taken.
Specifically, our conventions from this paper differ by the choice of
kinematical invariant $P^2$ that is kept fixed during the
$x$-integration over plus distributions $\big[f(x,P^2)]_+$.
While our paper uses the invariant $P^2 = P_{ia}^2 = m_i^2 - 2 x p_a
\tilde{p}_i$, in agreement with \cite{dittmaier1999photonrad}, the form
$P^2 = 2 p_a \tilde{p}_i = \tilde s_{ai}$ is employed
in~\cite{catani2002massivedipole,Schonherr:2017qcj}.
An in-depth discussion of this issue can be found in Appendix~B
of~\cite{catani2002massivedipole}.
To clarify this point, consider the plus distribution
$\big[g(x,y)]_+$ of a function $g(x,y)$ that is singular at $x\to1$.
Defining the endpoint
\begin{align}
  G(y;\delta) &\equiv \int_0^{1-\delta} \D x  \, g(x,y),
  \label{eq:endpoint-y}
\end{align}
where $\delta\to0$ defines a regularization parameter, and considering a test
function $f(x,y)$, we have
\begin{align}
  &\int_0^{1-\delta} \D x \int_{y_1(x)}^{y_2(x)} \D y \, g(x,y) \, f(x,y)
  \nonumber\\
  &=
  \int_0^1 \D x \,
  \bigg[
    \int_{y_1(x)}^{y_2(x)} \D y \, g(x,y) f(x,y)
    - \int_{y_1(1)}^{y_2(1)} \D y \, g(x,y) f(1,y)
  \bigg]
  +\int_{y_1(1)}^{y_2(1)} \D y \, G(y;\delta) f(1,y).
  \label{eq:plusdist-y}
\end{align}
Now, consider the alternative variable $\bar{y}(x,y)$.
Transforming the integral from above, we get
\begin{align}
  &\int_0^{1-\delta} \D x \int_{\bar{y}(x,y_1(x))}^{\bar{y}(x,y_2(x))} \D \bar{y} \, \mathcal{J}(x,\bar y) \, g(x,y(x,\bar{y})) \, f(x,y(x,\bar{y}))
  \nonumber\\
  &
  =
  \int_0^1 \D x\,
  \begin{aligned}[t]
  \bigg[
    &\int_{\bar{y}(x,y_1(x))}^{\bar{y}(x,y_2(x))} \D \bar{y} \, \mathcal{J}(x,\bar y) \,  g(x,y(x,\bar{y})) f(x,y(x,\bar{y}))
    \\
    &- \int_{\bar{y}(1,y_1(1))}^{\bar{y}(1,y_2(1))} \D \bar{y} \, \mathcal{J}(1,\bar y) \, g(x,y(x,\bar{y})) f(1,y(1,\bar{y}))
  \bigg]
  \end{aligned}
  \nonumber\\
  &\phantom{{}={}}{}+ \int_{\bar{y}(1,y_1(1))}^{\bar{y}(1,y_2(1))} \D \bar{y} \, \mathcal{J}(1,\bar y) \,  \bar{G}(\bar y; \delta) f(1,y(1,\bar{y}))
  \label{eq:plusdist-ybar}
\end{align}
with the endpoint
\begin{align}
  \bar{G}(\bar{y};\delta) = \int_0^{1-\delta} \D x \, g(x,y(x,\bar{y}))
  .
  \label{eq:endpoint-ybar}
\end{align}
Here, $\mathcal{J}=\partial y/ \partial \bar{y}$ denotes the Jacobian determinant of the
transformation $(x,y) \to (x,\bar{y})$.
Comparing the two endpoint contributions in~\eqref{eq:plusdist-y}
and~\eqref{eq:plusdist-ybar}, we obtain
\begin{align}
  &\int_{y_1(1)}^{y_2(1)} \D y \, G(y;\delta) f(1,y)
  - \int_{\bar{y}(1,y_1(1))}^{\bar{y}(1,y_2(1))} \D \bar{y} \, \mathcal{J}(1,\bar y) \,  \bar{G}(\bar y; \delta) f(1,y(1,\bar{y}))
  \nonumber
  \\
  &=
  \int_{\bar{y}(1,y_1(1))}^{\bar{y}(1,y_2(1))} \D \bar{y} \, \mathcal{J}(1,\bar y) \,  \Delta J(\bar{y}) f(1,y(1,\bar{y})),
\end{align}
with
\begin{align}
  \Delta J(\bar{y}) &= \int_0^{1} \D x \,\big[g(x,y(1,\bar{y})) - g(x,y(x,\bar{y})) \big]
  ,
  \label{eq:endp-conversion-deltaJ}
\end{align}
constituting an extra term that has to be taken into account 
when converting the endpoints between the two conventions, i.e.\
\begin{align}
  \bar{G}(\bar{y};\delta) &= G(y(1,\bar{y});\delta) - \Delta J(\bar{y}).
  \label{eq:endpoint-conversion-y2ybar}
\end{align}

%%%%%

Applying this strategy to our endpoints from above, we have
\begin{align}
  G^{\mathrm{(sub)}}_{W a, X, \mathrm{dimreg}, \mathrm{CSDT}}
  ={} &
  G^{\mathrm{(sub)}}_{W a, X, \mathrm{dimreg}}
  -\Delta J_X\bigg(\frac{m_i}{\sqrt{\tilde s_{ai}}}\bigg)
  ,
	\qquad X=\mathrm{W,G},
  \label{eq:Gia-W-csdt-convention-deltaJ}
\end{align}
with $\tilde \mu_i = m_i/\sqrt{\tilde s_{ai}}\leq1$ (since $P_{ia}^2\le0$) and the conversion terms
\begin{align}
  \Delta J_\mathrm{W} (\tilde\mu_i) ={} &
  -4\,\mathrm{Re}\Li_2\!\left(-\frac{\tilde\mu_i+\imagi\sqrt{4-\tilde\mu_i^2}}{2\tilde\mu_i}\right)
  +\Li_2\!\left(1-\frac{1}{\tilde\mu_i^2}\right)
  +2\,\Li_2\!\left(-\frac{1}{\tilde\mu_i^2+1}\right)
  \nonumber\\
  &{}
  -2\,\Li_2\!\left(1-\frac{2}{\tilde\mu_i^2+1}\right)
  -\frac{2\left(5\tilde\mu_i^2-4\right)\tilde\mu_i^2}{3\left(\tilde\mu_i^2-1\right)^2}\ln(\tilde\mu_i)
  +\frac{5}{3}\ln\!\left(\tilde\mu_i^2+1\right)
  +\frac{2\tilde\mu_i^2}{3\left(\tilde\mu_i^4-1\right)},
  \nonumber
  \\
  \Delta J_\mathrm{G} (\tilde\mu_i) ={} &
  4\,\mathrm{Re}\Li_2\!\left(-\frac{\tilde\mu_i+\imagi\sqrt{4-\tilde\mu_i^2}}{2\tilde\mu_i}\right)
  +2\,\Li_2\!\left(-\tilde\mu_i^2\right)
  -\Li_2\!\left(1-\tilde\mu_i^2\right)
  +2\ln^2(\tilde\mu_i)
  +\frac{\pi^2}{3}
  \nonumber\\
  &{}
  -\frac{2\left(9-5\tilde\mu_i^2\right)\tilde\mu_i^4}{3\left(\tilde\mu_i^2-1\right)^3}\ln(\tilde\mu_i)
  -\frac{5}{3}\ln\!\left(\tilde\mu_i^2+1\right)
  +\frac{4\left(\tilde\mu_i^2+3\right)\tilde\mu_i^2}{3\left(\tilde\mu_i^4-1\right)^2}
  .
\end{align}

\subsection{FI dipoles for fermion emitters from~\cite{dittmaier1999photonrad}}
\label{sect:ditt-fermion-dip-dimreg-fi}
Translating the mass-regularized \gls{fi} endpoint for an unpolarized,
massive fermion emitter and a massless spectator from (A.4)
of~\cite{dittmaier1999photonrad} into \gls{dr} for soft singularities,
we obtain
\begin{align}
  G^{\mathrm{(sub)}}_{f a, \mathrm{dimreg}}
  ={}&
  \frac{(4 \pi)^\epsilon}{\Gamma(1-\epsilon)}
  \bigg(\frac{\mu^2}{\tilde s_{ai}}\bigg)^\epsilon
  \frac{1}{\epsilon}\bigg[1-\ln\!\left(2-\dfrac{P_{ia}^2}{m_i^2}\right)\bigg]
  -2\,\Li_2\!\left(\frac{P_{ia}^2}{P_{ia}^2-2m_i^2}\right)
  -\frac{1}{2}\ln^2\!\left(\frac{m_i^2}{m_i^2-P_{ia}^2}\right)
  \nonumber\\
  &{}
  +\frac{1}{2}\ln^2\!\left(\frac{2m_i^2-P_{ia}^2}{m_i^2-P_{ia}^2}\right)
  -\frac{\pi^2}{6}
  +\frac{P_{ia}^4+2m_i^2 P_{ia}^2-m_i^4}{2P_{ia}^4}\ln\!\left(\frac{m_i^2}{m_i^2-P_{ia}^2}\right)
  +\frac{3}{2}
  +\frac{m_i^2}{2P_{ia}^2}
  .
  \label{eq:Gia-F-csdt-convention}
\end{align}
Adapting our endpoint conventions to those
of~\cite{catani2002massivedipole,Schonherr:2017qcj}, we find
\begin{align}
  G^{\mathrm{(sub)}}_{f a, \mathrm{dimreg}, \mathrm{CSDT}}
  ={}&
  G^{\mathrm{(sub)}}_{f a, \mathrm{dimreg}}
  -\Delta J_f\bigg(\frac{m_i}{\sqrt{\tilde s_{ai}}}\bigg)
  ,
  \label{eq:Gia-f-csdt-convention-deltaJ}
\end{align}
with
\begin{align}
  \Delta J_f (\tilde\mu_i) ={}&
   2\,\Li_2\!\left(1-\frac{1}{\tilde\mu_i^2}\right)
  -2\,\Li_2\!\left(-\frac{1}{\tilde\mu_i^2}\right)
  +2\,\Li_2\!\left(-\frac{1}{\tilde\mu_i^2+1}\right)
  -2\,\Li_2\!\left(1-\frac{2}{\tilde\mu_i^2+1}\right)
  \nonumber\\
  &{}
  +\frac{\left(\tilde\mu_i^2-2\right)\tilde\mu_i^2\ln(\tilde\mu_i)}{\left(\tilde\mu_i^2-1\right)^2}
  -\frac{1}{2}\ln\!\left(\tilde\mu_i^2+1\right)
  +\frac{\tilde\mu_i^2}{\tilde\mu_i^4-1}
  .
\end{align}
We stress that the l.h.s.\ of~\eqref{eq:Gia-f-csdt-convention-deltaJ}
differs from the endpoint $J_{gQ}^{a;\mathrm{S}} +
J_{gQ}^{a;\mathrm{NS}}$ of~\cite{catani2002massivedipole} (see (5.59) and (5.60) thereof), after
taking $\mu_Q \to \tilde\mu_i$, by $\delta_{fa} = -2\Li_2\big(-1/(1+\tilde\mu_i^2)\big)$.
This difference arises
because our formalism applies the plus
prescription to the whole distribution
$\mathcal{G}^{\mathrm{(sub)}}_{fa}(x)$, while $[J_{gQ}^a]_+$ from (5.58) of~\cite{catani2002massivedipole}
is not a pure plus distribution;
rewriting the term $\big[2/(1-x)\big]_+\ln(2+\tilde\mu_i^2-x)$ as a pure plus distribution generates precisely $\delta_{fa}$.
The sum of continuum and endpoint contributions, however, is identical, since
$\mathcal{G}^{\mathrm{(sub)}}_{fa}(x)$, evaluated at fixed $\tilde s_{ai}$,
coincides with $J_{gQ}^a(x,\mu_i)$.
Because of these non-plus parts, together with the analogous ones of
$[\bar J_{gQ}^a]_+$ in (B.9) of~\cite{catani2002massivedipole},
our $\Delta J_f$
differs from that of (B.12) from~\cite{catani2002massivedipole} by a term
$2 \Li_2\!\big(-1/(1+\tilde\mu_i^2)\big)
- 2 \Li_2\!\big((\tilde\mu_i^2-1)/(1+\tilde\mu_i^2)\big)$,
when the latter is expressed in terms of $\tilde\mu_i$ using $\bar\mu_i^2 = \tilde\mu_i^2/(1-\tilde\mu_i^2)$.

\subsection{IF dipoles for fermion emitters from~\cite{dittmaier1999photonrad}}
\label{sect:ditt-fermion-dip-dimreg-if}
The mass-regularized \gls{if} endpoint for a light, unpolarized fermion
emitter and a massive spectator, given in (A.4)
of~\cite{dittmaier1999photonrad}, translates into \gls{dr} for soft
singularities in the following way,
\begin{align}
  G^{\mathrm{(sub)}}_{if, \mathrm{dimreg}}
  ={}&
  \frac{(4 \pi)^\epsilon}{\Gamma(1-\epsilon)}
  \bigg(\frac{\mu^2}{\tilde s_{ai}}\bigg)^\epsilon
  \frac{1}{\epsilon}\left[1+\ln\!\left(\dfrac{m_a^2\left(2m_i^2-P_{ia}^2\right)}{\left(m_i^2-P_{ia}^2\right)^2}\right)\right]
  +2\,\Li_2\!\left(\frac{P_{ia}^2}{2m_i^2-P_{ia}^2}\right)
  \nonumber\\
   &{}
  +2\,\Li_2\!\left(\frac{m_i^2-P_{ia}^2}{2m_i^2-P_{ia}^2}\right)
  -\frac{1}{2}\ln\!\left(\frac{m_a^2}{2m_i^2-P_{ia}^2}\right)
  	\ln\!\left(\frac{m_a^2(2m_i^2-P_{ia}^2)}{(m_i^2-P_{ia}^2)^2}\right)
  \nonumber\\
   &{}
  +\frac{1}{2}\ln\!\left(\frac{m_a^2}{m_i^2-P_{ia}^2}\right)
  +\frac{m_i^2\left(m_i^2-4P_{ia}^2\right)}{2P_{ia}^4}\ln\!\left(\dfrac{m_i^2-P_{ia}^2}{m_i^2}\right)
  -1
  +\frac{m_i^2}{2P_{ia}^2}.
  \label{eq:Gai-F-csdt-convention}
\end{align}

\section{Treatment of collinear-unsafe observables in the high-energy limit}
\label{sect:coll-unsafe}

\subsection{Final-state emitter and final-state spectator}
\label{sect:appendix-coll-unsafe-dipsub-wpw-ff}
As briefly outlined in Section~\ref{sect:dipsub-unsafe-obs},
the generalization of dipole subtraction from collinear-safe to
collinear-unsafe observables requires two modifications,
both concerning the restoration of the momentum sharing of the
two particles resulting from the collinear final-state splitting,
controlled by the variable~$z$:
first in the difference 
$\left(|\mathcal{M}_1|^2 - |\mathcal{M}_\mathrm{sub}|^2\right)$
and second in the integration of $|\mathcal{M}_\mathrm{sub}|^2$
over the singular one-particle \gls{ps}.
Since the first modification literally follows the same logic described 
in Section~2.1 of \cite{dittmaier2008polarized}, we can concentrate
on the second in the following.

For the FF case, the structure of the integrated subtraction function 
is shown in \eqref{eq:dipsub-ff-wpw-msubij-int}, where the
process-independent radiator functions 
$G^{\mathrm{(sub)}}_{W j,\mathrm{W}}(P_{ij}^2)$ and 
$G^{\mathrm{(sub)}}_{W j,\mathrm{G}}(P_{ij}^2)$
give weight to the respective hard matrix elements for the production
of the W~boson and its corresponding Goldstone boson.
Our task is to keep the integration over $z_{ij}$ open in the integration
\eqref{eq:dipsub-ff-wpw-cap-g-def} leading to these functions.
Following \cite{dittmaier2008polarized}, we define
\begin{align}
\bar{\cal G}^{\mathrm{(sub)}}_{W j,X}(P_{ij}^2,z_{ij})
  =
  \frac{\bar P_{ij}^4}{2 \sqrt{\lambda_{ij}}}
  \int_{y_1(z_{ij})}^{y_2(z_{ij})} \D y_{ij} \, (1-y_{ij}) \,
  \bar{g}^{\mathrm{(sub)}}_{W j,X}(p_i,p_j,k),
\qquad X = \mathrm{W,G},
\label{eq:dipsub-ff-wpw-cal-G-def}
\end{align} 
where the $z_{ij}$ dependence in the integration limits results from 
interchanging the integration order in \eqref{eq:dipsub-ff-wpw-cap-g-def}.
As already explained in Section~\ref{sect:dipsub-unsafe-obs}, 
the calculation of the functions $\bar{\cal G}^{\mathrm{(sub)}}_{W j,X}(P_{ij}^2,z_{ij})$
is feasible analytically, and actually needed, 
only in the case of
very high energies where all masses become negligible w.r.t.\ typical
energies in the hard process. 
We therefore evaluate these functions for $m_j=0$ and
$m_i,m_\gamma\to0$ respecting the hierarchy $m_\gamma\ll m_i$.
For $0<z\equiv z_{ij}<1$, we can set $m_\gamma=0$ and directly solve the 
$y_{ij}$~integration for $m_i\to0$, with the result
\begin{align}
\bar{\cal G}^{\mathrm{(sub)}}_{W j,\mathrm{W}}(P_{ij}^2,z)
= {} &
-\frac{2}{1-z} \biggl[ \ln\biggl(\frac{m_i^2}{P_{ij}^2}\biggr) -\ln z + 1 \biggr]
-\frac{2}{z} \biggl[ \ln\biggl(\frac{m_i^2}{P_{ij}^2}\biggr)
        +\ln(1-z) -2\ln z \biggr]
\nonumber\\
& {} + 2(2-z+z^2) \biggl[ \ln\biggl(\frac{m_i^2}{P_{ij}^2}\biggr)
        +\ln(1-z) -\ln z \biggr] +2(1-z+z^2),
\\
\bar{\cal G}^{\mathrm{(sub)}}_{W j,\mathrm{G}}(P_{ij}^2,z)
= {} &
\frac{2}{z} \biggl[ \ln\biggl(\frac{m_i^2}{P_{ij}^2}\biggr) 
	+\ln(1-z) -2\ln z \biggr]
\nonumber\\
& {} - 2(1-z+z^2) \biggl[ \ln\biggl(\frac{m_i^2}{P_{ij}^2}\biggr)
        +\ln(1-z) -\ln z \biggr] + 6z(1-z),
\end{align} 
where we have used the asymptotic forms for the integration limits,
\begin{align}
y_1(z) = \frac{m_i^2(1-z)}{P_{ij}^2 z}, \qquad y_2(z) = 1.
\end{align} 
The endpoint singularity appearing in $\bar{\cal G}^{\mathrm{(sub)}}_{W j,\mathrm{W}}(P_{ij}^2,z)$
for $z\to1$ corresponds to the IR singularity for soft-photon emission
and can be treated similarly to the case of photon emission off fermions
described in \cite{dittmaier2008polarized}.
On the other hand, the endpoint singularities in 
$\bar{\cal G}^{\mathrm{(sub)}}_{W j,\mathrm{W}}(P_{ij}^2,z)$ and
$\bar{\cal G}^{\mathrm{(sub)}}_{W j,\mathrm{G}}(P_{ij}^2,z)$
for $z\to0$ correspond to the limit of a soft W or Goldstone boson and have
no counterpart in photon emission off fermions.
Owing to the endpoint singularities, we cannot simply integrate
$\bar{\cal G}^{\mathrm{(sub)}}_{W j,X}(P_{ij}^2,z)$ over $z$ from 0 to 1,
but we can split off the endpoint singularities with the help of plus
distributions, 
\begin{align}
\int_0^1 \D z\, \big[ g(z) \big]_{+,(a)}^{(z)} \, f(z) \equiv
\int_0^1 \D z\, \big[ g(z) \big]_{+,(a)} \, f(z) \equiv
\int_0^1 \D z\, g(z)\left[ f(z)-f(a) \right]
\label{eq:plusdista}
\end{align}
with $a=0$ or $a=1$ and $f(z)$ representing some test function; 
the superscript $(z)$ will only be kept in the
notation to avoid ambiguities
if more than one integration variable exists.
For photon emission off fermions~\cite{dittmaier2008polarized}
it was sufficient to apply the subtraction at $z=1$, but for
the W~case we have to introduce some subtraction at $z=0$
as well. Making use of the fact that the sum
$\bar{\cal G}^{\mathrm{(sub)}}_{W j,\mathrm{W}}(P_{ij}^2,z)
+\bar{\cal G}^{\mathrm{(sub)}}_{W j,\mathrm{G}}(P_{ij}^2,z)$
does not have an endpoint singularity at $z=0$, the subtraction procedure 
can be implemented without splitting
$\bar{\cal G}^{\mathrm{(sub)}}_{W j,\mathrm{W}}(P_{ij}^2,z)$
further into parts involving only a single endpoint singularity
at either $z=1$ or $z=0$.
In detail, we can use the following form of 
$\bar{\cal G}^{\mathrm{(sub)}}_{W j,X}(P_{ij}^2,z)$
in any integral over~$z$,
\begin{align}
\bar{\cal G}^{\mathrm{(sub)}}_{W j,\mathrm{W}}(P_{ij}^2,z)
= {} &
\left[ G^{\mathrm{(sub)}}_{W j,\mathrm{W}}(P_{ij}^2)
      +G^{\mathrm{(sub)}}_{W j,\mathrm{G}}(P_{ij}^2) \right] \delta(1-z)
+ \left[ \bar{\cal G}^{\mathrm{(sub)}}_{W j,\mathrm{W}}(P_{ij}^2,z)
        +\bar{\cal G}^{\mathrm{(sub)}}_{W j,\mathrm{G}}(P_{ij}^2,z) \right]_{+,(1)}
\label{eq:GbarW_ff}
\nonumber\\
& {} - G^{\mathrm{(sub)}}_{W j,\mathrm{G}}(P_{ij}^2) \, \delta(z)
- \left[ \bar{\cal G}^{\mathrm{(sub)}}_{W j,\mathrm{G}}(P_{ij}^2,z) \right]_{+,(0)},
\\
\bar{\cal G}^{\mathrm{(sub)}}_{W j,\mathrm{G}}(P_{ij}^2,z)
= {} &
G^{\mathrm{(sub)}}_{W j,\mathrm{G}}(P_{ij}^2) \, \delta(z)
+ \left[ \bar{\cal G}^{\mathrm{(sub)}}_{W j,\mathrm{G}}(P_{ij}^2,z) \right]_{+,(0)}.
\label{eq:GbarG_ff}
\end{align} 
The $\delta$-functions ensure that the results for the full integrals 
of $\bar{\cal G}^{\mathrm{(sub)}}_{W j,X}(P_{ij}^2,z)$ over $0<z<1$ 
are in fact given by $G^{\mathrm{(sub)}}_{W j,X}(P_{ij}^2)$.
These integrals can be simply read off from \eqref{eq:dipsub-ff-wpw-cap-g-res-mk0}
for $m_i\to0$,
\begin{align}
  G^\mathrm{(sub)}_{W j,\mathrm{W}}(P_{ij}^2)
  ={}&
  \ln\bigg(\frac{m_\gamma^2}{P_{ij}^2}\bigg)
  \bigg[1+\ln\bigg(\frac{m_i^2}{P_{ij}^2}\bigg)\bigg]
  + \frac{8}{3} \ln\bigg(\frac{m_i^2}{P_{ij}^2}\bigg)
  + \frac{\pi^2}{6} + \frac{5}{3} ,
  \\
  G^\mathrm{(sub)}_{W j,\mathrm{G}}(P_{ij}^2)
  ={}&
  - \frac{1}{2} \ln^2\bigg(\frac{m_i^2}{P_{ij}^2}\bigg)
  - \frac{5}{3} \ln\bigg(\frac{m_i^2}{P_{ij}^2}\bigg)
  - \frac{\pi^2}{2} +1.
\end{align}
The contributions to $\bar{\cal G}^{\mathrm{(sub)}}_{W j,X}(P_{ij}^2,z)$
involving plus distributions in \eqref{eq:GbarW_ff} and \eqref{eq:GbarG_ff}
are extra terms for collinear-unsafe observables in addition to the
terms that exist already for collinear-safe observables;
these terms vanish upon integration over the full $z$~range $0<z<1$.

\subsection{Final-state emitter and initial-state spectator}
\label{sect:appendix-coll-unsafe-dipsub-wpw-fi}
To restore the $z$~dependence in the FI case is somewhat more involved
than in the FF case, because the integrated subtraction function 
\eqref{eq:dipsub-fi-wpw-msubia-int-plusdist}
already involves a convolution over the variable~$x$.
Employing the notation of a plus distribution \eqref{eq:plusdista}, the curly
bracket of \eqref{eq:dipsub-fi-wpw-msubia-int-plusdist}
can be written as
\begin{align}
\sum_{X=\mathrm{W},\mathrm{G}}
\int_{0}^1 \D x \,
\int \D \tilde \Phi_{0,ia} (P_{ia}^2,x) \,
        \frac{1}{x}
 \mathcal{G}^{\mathrm{(sub)}}_{W a,X} (P_{ia}^2,x) \,
\left|\mathcal{M}_{X,0}\big(x p_a + P_{ia}, x p_a\big)\right|^2
\end{align}
with
\begin{align}
\mathcal{G}^{\mathrm{(sub)}}_{W a,X} (P_{ia}^2,x) = {} &
G^{\mathrm{(sub)}}_{W a,X} (P_{ia}^2) \, \delta(1-x)
+ \left[ \mathcal{G}^{\mathrm{(sub)}}_{W a,X} (P_{ia}^2,x) \right]_{+,(1)}.
\end{align}
We now have to decompose 
$\int \D x\,\mathcal{G}^{\mathrm{(sub)}}_{W a,X} (P_{ia}^2,x)$ further
to make the integration over $z\equiv z_{ia}$ from
\eqref{eq:dipsub-fi-wpw-squigg-g-def} explicit.
To this end, we again follow \cite{dittmaier2008polarized}
and introduce a double plus distribution,
\begin{align}
\int \D x \int \D z\,
\bigl[ g(x,z) \bigr]^{(x,z)}_{+,(a,b)} \, 
f(x,z) 
\equiv {}&
\int \D x \int \D z\,
\left[ \bigl[ g(x,z) \bigr]^{(x)}_{+,(a)}
\right]^{(z)}_{+,(b)} \, f(x,z) 
\nonumber\\
= {}&
\int \D x \int \D z\,
g(x,z) \big[ f(x,z) - f(a,z) - f(x,b) + f(a,b) \big],
\label{eq:plusdistab}
\end{align}
where $f(x,z)$ is some test function and $g(x,z)$ plays the role of
$\bar g^{\mathrm{(sub)}}_{W a,X}(p_i,p_a,k)$.
To apply \eqref{eq:plusdistab}, we define the distribution in $z$
analogously to the FF case,
\begin{align}
\bar{\mathcal{G}}^{\mathrm{(sub)}}_{W a,X} (P_{ia}^2,z) = {} &
\frac{- \bar P_{ia}^2}{2}
  \int_{0}^{x_1(z)} \D x_{ia} \,
  \bar g^{\mathrm{(sub)}}_{W a,X}(p_i,p_a,k),
\end{align}
which can be evaluated for $0<z<1$ in the massless limit $m_i\to0$
with $m_\gamma=0$ (recall that $m_a=0$), where the upper integration limit
asymptotically reads
\begin{align}
x_1(z) = \frac{\bar P_{ia}^2 z}{\bar P_{ia}^2 z-m_i^2(1-z)}.
\end{align}
For $\bar{\mathcal{G}}^{\mathrm{(sub)}}_{W a,X} (P_{ia}^2,z)$ we obtain
\begin{align}
\bar{\mathcal{G}}^{\mathrm{(sub)}}_{W a,\mathrm{W}} (P_{ia}^2,z) = {} &
-\frac{2}{1-z} \biggl[ \ln\bigg(-\frac{m_i^2}{P_{ia}^2}\bigg) + \ln(2-z) - \ln z + 1 \biggr]
\nonumber\\
& {}
- \frac{2}{z} \biggl[ \ln\bigg(-\frac{m_i^2}{P_{ia}^2}\bigg) + \ln(1-z) - 2\ln z + \ln(1+z) \biggr]
\nonumber\\
& {}
+2(2-z+z^2) \biggl[ \ln\bigg(-\frac{m_i^2}{P_{ia}^2}\bigg) + \ln(1-z) - \ln z  \biggr]
+ 2(1-z+z^2),
\\
\bar{\mathcal{G}}^{\mathrm{(sub)}}_{W a,\mathrm{G}} (P_{ia}^2,z) = {} &
\frac{2}{z} \biggl[ \ln\bigg(-\frac{m_i^2}{P_{ia}^2}\bigg) + \ln(1-z) - 2\ln z + \ln(1+z) \biggr]
\nonumber\\
& {}
- 2(1-z+z^2) \biggl[ \ln\bigg(-\frac{m_i^2}{P_{ia}^2}\bigg) + \ln(1-z) - \ln z  \biggr]
+ 6z(1-z). 
\end{align}
As in the FF case, we see that $\bar{\mathcal{G}}^{\mathrm{(sub)}}_{W a,\mathrm{W}} (P_{ia}^2,z)$
has endpoint singularities at $z=1$ and $z=0$, 
$\bar{\mathcal{G}}^{\mathrm{(sub)}}_{W a,\mathrm{G}} (P_{ia}^2,z)$ has only an endpoint
singularity at $z=0$, and the sum of the two functions only at $z=1$.
To regularize the integral 
$\int\D x\int\D z\,\bar g^{\mathrm{(sub)}}_{W a,X}(p_i,p_a,k)$,
we now proceed in two steps:
First we treat the sum 
$\bar g^{\mathrm{(sub)}}_{W a,\mathrm{W+G}} \equiv
\bar g^{\mathrm{(sub)}}_{W a,\mathrm{W}}+\bar g^{\mathrm{(sub)}}_{W a,\mathrm{G}}$,
which has only an endpoint singularity in $z$ at $z=1$, exactly as the corresponding
situation for photon radiation off fermions
(see (2.26) of \cite{dittmaier2008polarized}),
\begin{align}
\frac{-\bar P_{ia}^2}{2}\,
\bar g^{\mathrm{(sub)}}_{W a,\mathrm{W+G}}(p_i,p_a,k) = {}&
\frac{-\bar P_{ia}^2}{2}
\left[\bar g^{\mathrm{(sub)}}_{W a,\mathrm{W+G}}(p_i,p_a,k)\right]^{(x,z)}_{+,(1,1)}
+ \left[{\mathcal{G}}^{\mathrm{(sub)}}_{W a,\mathrm{W+G}}(P_{ia}^2,x) \right]^{(x)}_{+,(1)} \delta(1-z)
\nonumber\\
& {}
+ \left[\bar{\mathcal{G}}^{\mathrm{(sub)}}_{W a,\mathrm{W+G}}(P_{ia}^2,z) \right]^{(z)}_{+,(1)} \delta(1-x)
\nonumber\\
& {}
+ G^{\mathrm{(sub)}}_{W a,\mathrm{W+G}}(P_{ia}^2) \,\delta(1-x)\,\delta(1-z).
\end{align}
Second, we apply an analogous procedure to $\bar g^{\mathrm{(sub)}}_{W a,\mathrm{G}}$,
interchanging the role of the endpoints for~$z$,
\begin{align}
\frac{-\bar P_{ia}^2}{2}\,
\bar g^{\mathrm{(sub)}}_{W a,\mathrm{G}}(p_i,p_a,k) = {}&
\frac{-\bar P_{ia}^2}{2}
\left[\bar g^{\mathrm{(sub)}}_{W a,\mathrm{G}}(p_i,p_a,k)\right]^{(x,z)}_{+,(1,0)}
+ \left[{\mathcal{G}}^{\mathrm{(sub)}}_{W a,\mathrm{G}}(P_{ia}^2,x) \right]^{(x)} _{+,(1)}\delta(z)
\nonumber\\
& {}
+ \left[\bar{\mathcal{G}}^{\mathrm{(sub)}}_{W a,\mathrm{G}}(P_{ia}^2,z) \right]^{(z)}_{+,(0)} \delta(1-x)
+ G^{\mathrm{(sub)}}_{W a,\mathrm{G}}(P_{ia}^2) \,\delta(1-x)\,\delta(z).
\end{align}
Subtracting the last two equations, we get the regularization of $\bar g^{\mathrm{(sub)}}_{W a,\mathrm{W}}$,
\begin{align}
\frac{-\bar P_{ia}^2}{2}\,
\bar g^{\mathrm{(sub)}}_{W a,\mathrm{W}}(p_i,p_a,k) = {}&
\frac{-\bar P_{ia}^2}{2}
\left[\bar g^{\mathrm{(sub)}}_{W a,\mathrm{W+G}}(p_i,p_a,k)\right]^{(x,z)}_{+,(1,1)}
+ \frac{\bar P_{ia}^2}{2}
\left[\bar g^{\mathrm{(sub)}}_{W a,\mathrm{G}}(p_i,p_a,k)\right]^{(x,z)}_{+,(1,0)}
\nonumber\\
& {}
+ \left[{\mathcal{G}}^{\mathrm{(sub)}}_{W a,\mathrm{W+G}}(P_{ia}^2,x) \right]^{(x)}_{+,(1)} \delta(1-z)
- \left[{\mathcal{G}}^{\mathrm{(sub)}}_{W a,\mathrm{G}}(P_{ia}^2,x) \right]^{(x)} _{+,(1)}\delta(z)
\nonumber\\
& {}
+ \left[\bar{\mathcal{G}}^{\mathrm{(sub)}}_{W a,\mathrm{W+G}}(P_{ia}^2,z) \right]^{(z)}_{+,(1)} \delta(1-x)
- \left[\bar{\mathcal{G}}^{\mathrm{(sub)}}_{W a,\mathrm{G}}(P_{ia}^2,z) \right]^{(z)}_{+,(0)} \delta(1-x)
\nonumber\\
& {}
+ G^{\mathrm{(sub)}}_{W a,\mathrm{W+G}}(P_{ia}^2) \,\delta(1-x)\,\delta(1-z)
- G^{\mathrm{(sub)}}_{W a,\mathrm{G}}(P_{ia}^2) \,\delta(1-x)\,\delta(z).
\end{align}
In this form, all singularities are contained in the various ${\mathcal{G}}$, $\bar{\mathcal{G}}$,
and $G$ functions, and both the $x$ and $z$~integrations
are regular, i.e.\ they can be carried out for $m_i=m_\gamma=0$ with $x,z\in(0,1)$.

For completeness we also give the massless limits of
$\mathcal{G}^{\mathrm{(sub)}}_{W a,X} (P_{ia}^2,x)$ and 
$G^{\mathrm{(sub)}}_{W a,X} (P_{ia}^2)$ for $m_i,m_\gamma\to0$
with $m_\gamma\ll m_i$, which can be obtained from 
\eqref{eq:dipsub-fi-wpw-squigg-g-explicit} and
\eqref{eq:GWaX_fi}, respectively,
\begin{align}
\mathcal{G}^{\mathrm{(sub)}}_{W a,\mathrm{W}}(P_{ia}^2,x) 
={}&
  \frac{1}{1-x} \biggl[4 \ln \biggl( \frac{2-x}{1-x} \biggr) - \frac{11}{3}  \biggr] ,
\nonumber\\
\mathcal{G}^{\mathrm{(sub)}}_{W a,\mathrm{G}}(P_{ia}^2,x) 
={}&
  - \frac{1}{1-x} \biggl[ 2 \ln \biggl( \frac{2-x}{1-x} \biggr) - \frac{5}{3} \biggr],
\\
  G^\mathrm{(sub)}_{W a,\mathrm{W}}(P_{ia}^2)
  ={}&
  \ln\bigg(-\frac{m_\gamma^2}{P_{ia}^2}\bigg) 
	\biggl[ 1+ \ln\bigg(-\frac{m_i^2}{P_{ia}^2}\bigg) \biggr]
  + \frac{8}{3} \ln\bigg(-\frac{m_i^2}{P_{ia}^2}\bigg)
  -\frac{\pi^2}{6}
  +\frac{5}{3} ,
  \nonumber\\
  G^\mathrm{(sub)}_{W a,\mathrm{G}}(P_{ia}^2)
  ={}&
  - \frac{1}{2} \ln^2\bigg(-\frac{m_i^2}{P_{ia}^2}\bigg)
  - \frac{5}{3} \ln\bigg(-\frac{m_i^2}{P_{ia}^2}\bigg)
  - \frac{\pi^2}{3} + 1.
\end{align}

\section{Implementation of integrated dipoles into \textsc{Sherpa}}
\label{sect:implementation-sherpa}
In this section, we further bridge the gap between the notation
from~\cite{dittmaier1999photonrad,dittmaier2008polarized}, employed
throughout this paper, and the notation
of~\cite{catani1996general,catani2002massivedipole,Schonherr:2017qcj},
on which the implementation of the integrated dipole terms in
\textsc{Sherpa} is based.
Particular emphasis is put on the treatment of \gls{fi} dipole terms,
which requires further care on top of the derivation of the ingredients
from Appendix~\ref{sect:dip-dimreg}. 

%%%%%

Charged \gls{is} particles $a$ are parametrized through
a \gls{pdf} $f_a$, whose \gls{nlo} redefinition gives rise to a
\emph{collinear counterterm}
$\int\D\sigma_a^{\mathrm{C}}=\frac{1}{F}\int \D \Phi_0 \, \mathcal{C}_{a}$,
see (2.12) and (6.46) of~\cite{catani2002massivedipole}.
The continuum and endpoint contributions of the integrated dipole terms
are combined with the collinear counterterm, cancelling left-over
\gls{is} singularities from the integrated dipole terms that are not
absorbed by the virtual correction.
The sum is distributed over terms called $\mathbf{I}$, $\mathbf{K}$, and
$\mathbf{P}$, see (6.50) of~\cite{catani2002massivedipole} and (2.6) of~\cite{Schonherr:2017qcj}.
Here, $\mathbf{I}$ captures the singularities from the endpoint contributions of all integrated dipole subtraction functions,
$\mathbf{P}$ collects the collinear \gls{is} singularities from \gls{if} dipoles and cancels them against the collinear counterterm (it also carries its factorization-scale dependence),
and $\mathbf{K}$ holds the remaining, non-singular, terms.
Assuming
only one charged \gls{is} particle $a$, this
decomposition
reads~\cite{catani2002massivedipole,Schonherr:2017qcj}
\begin{align}
  &\sum_a \int_0^1 \frac{\D \xi}{\xi} \, f_a(\xi)
  \bigg[
    \int \D \Phi_1(\xi) \left|\mathcal{M}_\mathrm{sub,\,dimreg}\right|^2_{a}
    +
    \int \D \Phi_0(\xi) \, \mathcal{C}_{a}
  \bigg]
  \nonumber
  \\
  &=
  \sum_a \int_0^1 \frac{\D \xi}{\xi} \, f_a(\xi)
  \sum_{a^\prime} \int_0^1 \frac{\D x}{x} \, \int \D \tilde{\Phi}_0(\xi x) \,
  \MzroSq_{a^\prime} \cdot
  \big[
    \delta_{a a^\prime} \delta(1-x) \, \mathbf{I}(\epsilon)
    + \mathbf{K}_{a a^\prime}(x)
    + \mathbf{P}_{a a^\prime}(x)
  \big],
\end{align}
where the index on squared matrix elements denotes the flavor of the \gls{is} charged particle,
and the sum over $a^\prime$ on the r.h.s.\ indicates a potential flavor change thereof.
The factor $1/x$ is the flux ratio already present
in~\eqref{eq:dipsub-fi-wpw-msubia-int-plusdist} and the plus distributions
in $\mathbf{K}_{aa^\prime}(x)$ and $\mathbf{P}_{aa^\prime}(x)$ act on it as well;
the overall flux factor $1/F$ is suppressed on both sides.

%%%%%

Specifically, the $\mathbf{I}$ term
reads 
\begin{align}
  \mathbf{I}(\epsilon)
  =
  - \frac{\alpha}{2 \pi} 
  \sum_{r} \sum_{s \neq r}
  \sigma^\mathrm{ph}_r Q^\mathrm{ph}_r \sigma^\mathrm{ph}_s Q^\mathrm{ph}_s
  \tilde{G}^{\mathrm{(sub)}}_{r s, \mathrm{dimreg}}
  ,
\end{align}
where $r$ and $s$ run over all \gls{is} and \gls{fs} particles.
For any combination thereof,
$\tilde{G}^{\mathrm{(sub)}}_{r s, \mathrm{dimreg}}$
is simply given by the \gls{ff} expression
$G^{\mathrm{(sub)}}_{i j, \mathrm{dimreg}}$, evaluated
with emitter and spectator flavors $i=r$, $j=s$ and the
corresponding masses;
the invariant $s_{ij}$ is generalized to $2
\tilde p_r \tilde p_s$ (i.e.\ $\tilde{s}_{ai}$ for \gls{if} and \gls{fi}
dipoles with $r=a$, $s=i$; note that $x=1$).
The remaining, finite endpoint contributions
from the functions $G^{\mathrm{(sub)}}_{i a, \mathrm{dimreg}, \mathrm{CSDT}}$
and $G^{\mathrm{(sub)}}_{a i, \mathrm{dimreg}, \mathrm{CSDT}}$
are, instead, included in the $\mathbf{K}$ term. 
We remind the reader that $G^{\mathrm{(sub)}}_{W j, \mathrm{dimreg}}$
consists of two parts
that multiply
$\left|\mathcal{M}_{\mathrm{W},0}\right|^2$ and
$\left|\mathcal{M}_{\mathrm{G},0}\right|^2$, respectively.

%%%%%

The $\mathbf{K}$ term is split up into several pieces,
see (6.55) of~\cite{catani2002massivedipole} and (2.9) of~\cite{Schonherr:2017qcj},
\begin{align}
  \mathbf{K}_{a a^\prime}(x)
  =  \frac{\alpha}{2\pi}
  \bigg(
    \bar{K}_{a a^\prime}(x)
    -K_{\mathrm{FS},aa'}(x)
    +
    \sum_i
    Q^\mathrm{ph}_{a^\prime}
    Q^\mathrm{ph}_{i}
    \mathcal{K}_{i,a a^\prime}(x)
    +
    \sum_k
    \frac{
      Q^\mathrm{ph}_{k}
      Q^\mathrm{ph}_{a^\prime}
    }{
      (Q^\mathrm{ph}_{a^\prime})^2
    }
    K^t_{a a^\prime,k}(x)
  \bigg)
  ,
\end{align}
where $i$ and $k$ run over all \gls{fs} particles.
The charge factors follow~(6.55) of~\cite{catani2002massivedipole}
with
$\mathbf{T}_j\cdot\mathbf{T}_{a'}\to Q^\mathrm{ph}_{j}
Q^\mathrm{ph}_{a^\prime} \sigma^\mathrm{ph}_j\sigma^\mathrm{ph}_{a'} = -
Q^\mathrm{ph}_{j} Q^\mathrm{ph}_{a^\prime}$.
Here, we do not consider contributions from the photon splittings
$f\to f\gamma^*$ in the \gls{is} and $\gamma^*\to f\bar f$ in the
\gls{fs}, for which the charge factors above do not apply.
We also assume that the \gls{ps} of the dipoles is not restricted by a
technical cut ($\alpha_\mathrm{FF}=\alpha_\mathrm{FI}=\alpha_\mathrm{IF}=1$
in the language of~\cite{Schonherr:2017qcj}).
In this decomposition, $\bar{K}_{a a^\prime}$ collects process-independent
terms that depend only on $a$, $a^\prime$, and $x$.
$K_{\mathrm{FS},aa'}$ carries the factorization-scheme dependence from the
collinear counterterm, and the functions $\mathcal{K}_{i,a a^\prime}$
and $K^t_{a a^\prime,k}$
(notation of~\cite{Schonherr:2017qcj})
collect the remaining finite contributions from
integrated \gls{if} and \gls{fi} dipoles.
Apart from the charge correlators and masses, all dependence on
the flavor of a \gls{fs} particle enters through $\mathcal{K}_{i,a
a^\prime}$;
$K^t_{a a^\prime,k}$ depends on particle $k$ only through its mass $m_k$ and
vanishes for $m_k \to 0$.
Thus, in order to implement our integrated \gls{fi} dipole terms
from~\eqref{eq:Gia-W-csdt-convention} and \eqref{eq:Gia-G-csdt-convention},
only $\mathcal{K}_{i,a a^\prime}$ needs to be modified.

%%%%%

To derive it, we employ a trick; specifically, we replace the $\mathbf{I}$-term
contribution for \gls{fi} W-boson dipoles, including its Goldstone-boson part, with that for the corresponding fermionic dipole
(in~\cite{catani2002massivedipole,Schonherr:2017qcj} convention).
This enables us to obtain $\mathcal{K}_{W,a a}^X$, $X=\mathrm{W},\mathrm{G}$,
from $\mathcal{K}_{f,ff}$ of~\cite{Schonherr:2017qcj} simply by comparing
the \gls{fi} distribution $\mathcal{G}^{\mathrm{(sub)}}_{W a, \mathrm{W}}$ and the endpoint
$G^{\mathrm{(sub)}}_{W a, \mathrm{W}, \mathrm{dimreg}, \mathrm{CSDT}}$
with the fermionic counterparts,
\begin{align}
  \mathcal{K}_{W,a a}^\mathrm{W} (x)
  ={}&
      \mathcal{K}_{f,f f} (x)
      + \left[\mathcal{G}^{\mathrm{(sub)}}_{W a, \mathrm{W}}(x)\right]_+
      - \left[\mathcal{G}^{\mathrm{(sub)}}_{f a}(x)\right]_+
      \nonumber\\
      &{}
      + \delta(1-x)
      \left[
        G^{\mathrm{(sub)}}_{W a, \mathrm{W}, \mathrm{dimreg}, \mathrm{CSDT}}
        - G^{\mathrm{(sub)}}_{f a, \mathrm{dimreg}, \mathrm{CSDT}}
      \right]
    ,
  \nonumber\\
  \mathcal{K}_{W,a a}^\mathrm{G} (x)
  ={}&
      \left[\mathcal{G}^{\mathrm{(sub)}}_{W a, \mathrm{G}}(x)\right]_+
      + \delta(1-x) G^{\mathrm{(sub)}}_{W a, \mathrm{G}, \mathrm{dimreg}, \mathrm{CSDT}}
    .
    \label{eq:sherpa-implementation-if-kappa-master}
\end{align}
The subtraction of the fermionic terms in~\eqref{eq:sherpa-implementation-if-kappa-master}
is consistent, because the sum
$\big[\mathcal{G}^{\mathrm{(sub)}}_{f a}\big]_+
+\mbox{$\delta(1-x)$}\,G^{\mathrm{(sub)}}_{f a,\mathrm{dimreg},\mathrm{CSDT}}$
coincides with that of the corresponding \gls{fi} contributions
from~\cite{catani2002massivedipole,Schonherr:2017qcj} to $\mathbf{I}$ and
$\mathcal{K}_{f,ff}$, see Appendix~\ref{sect:ditt-fermion-dip-dimreg-fi}.
Moreover, only the flavor-diagonal case $a=a^\prime$ is needed:
for $a\ne a^\prime$, $\mathcal{K}_{i,a a^\prime}$ either stems from the
excluded splitting $f\to f\gamma^*$ or vanishes
(because $\mathcal{K}_{i,a a^\prime}$ then depends
on the spectator $i$ only through its mass and
$\mathcal{K}_{f,\gamma f}=0$~\cite{Schonherr:2017qcj}).\footnotemark\
\footnotetext{
  If photon splittings were included, we would have the additional contributions
  $\mathcal{K}_{W,f\gamma}^\mathrm{W}=\mathcal{K}_{f,f\gamma}$
  with $m_f\to M_\mathrm{W}$
  and $\mathcal{K}_{W,f\gamma}^\mathrm{G}=0$,
  because the W~boson enters the corresponding \gls{if} dipoles only as a
  spectator, i.e.\ through its mass.
}
Here, we understand
\begin{align}
  \MzroSq_{a} \cdot \mathcal{K}_{W,a a}(x)
  =
  \left|\mathcal{M}_{\mathrm{W},0}\right|^2_{a}  \,  \mathcal{K}_{W,a a}^\mathrm{W}(x)
  +\left|\mathcal{M}_{\mathrm{G},0}\right|^2_{a} \, \mathcal{K}_{W,a a}^\mathrm{G}(x)
  .
\end{align}
We find
\begin{align}
  \mathcal{K}_{W,a a}^\mathrm{W} (x)
  ={}&
  \delta(1-x)
    \vast[
      4\,\mathrm{Re}\Li_2\!\left(-\frac{\tilde{\mu}_i+\imagi\sqrt{4-\tilde{\mu}_i^2}}{2\tilde{\mu}_i}\right)
      +2\,\Li_2\!\left(-\tilde{\mu}_i^2\right)
      +\ln^2(\tilde{\mu}_i^2)
      +\frac{\pi^2}{2}
      \nonumber\\
      &\phantom{\delta(1-x) \vast[} {}
      +\frac{13}{6}\ln\!\left(\frac{\tilde{\mu}_i^2}{\tilde{\mu}_i^2+1}\right)
      +\frac{1}{6\left(\tilde{\mu}_i^2+1\right)}
      \vast]
    +\mathcal{K}_{f,f f} (x)
    \nonumber\\
    & {} +
    \vast[
      \frac{2}{1-x} \ln \left(\frac{(2-x)(1-x+\tilde{\mu}_i^2)}{(1-x)^2+\tilde{\mu}_i^2(2-x)}\right)
      +\frac{13(x-1)-12\tilde{\mu}_i^2}{6\left(\tilde{\mu}_i^2-x+1\right)^2}
    \vast]_+,
  \nonumber\\
  \mathcal{K}_{W,a a}^\mathrm{G} (x)
  ={} & \delta(1-x)
    \vast[
      -4\,\mathrm{Re}\Li_2\!\left(-\frac{\tilde{\mu}_i+\imagi\sqrt{4-\tilde{\mu}_i^2}}{2\tilde{\mu}_i}\right)
      -2\,\Li_2\!\left(-\tilde{\mu}_i^2\right)
      -\ln^2(\tilde{\mu}_i^2)
      - \frac{\pi^2}{2} 
      \nonumber\\
      &\phantom{\delta(1-x) \vast[} {}
      -\frac{5}{3}\ln\left(\frac{\tilde{\mu}_i^2}{\tilde{\mu}_i^2+1}\right)
      + \frac{3+\tilde{\mu}_i^2}{3\left(\tilde{\mu}_i^2+1\right)^2}
    \vast]
    \nonumber\\
    & {} +
    \vast[
      \frac{2}{1-x} \ln\left(\frac{(1-x)^2+\tilde{\mu}_i^2(2-x)}{(2-x)(1-x+\tilde{\mu}_i^2)}\right)
      + \frac{6\tilde{\mu}_i^4-15\tilde{\mu}_i^2(x-1)+5(x-1)^2}{3\left(\tilde{\mu}_i^2-x+1\right)^3}
    \vast]_+,
\end{align}
with $\tilde{\mu}_i = m_i/\sqrt{\tilde s_{ai}}$.
Because $\mathcal{K}_{f,f f}$ is already present in the \textsc{Sherpa}
code, only the remaining terms have to be implemented.
As a check of this procedure, inserting the surrogate fermionic
functions into~\eqref{eq:sherpa-implementation-if-kappa-master}, we
obtain $\mathcal{K}_{W,a a}^\mathrm{W} = \mathcal{K}_{f,f f}$ and
$\mathcal{K}_{W,a a}^\mathrm{G}=0$.

%%%%%

The $\mathbf{K}$ and $\mathbf{P}$ terms have the general structure
\begin{align}
  \big[g(x)\big]_+ + \delta(1-x)h(x) + k(x),
\end{align}
with some functions $g$, $h$, and $k$.
To avoid the necessity to evaluate the squared matrix element \MzroSq\ at two different
\gls{ps} points (caused by two different $x$~values) per event,
\textsc{Sherpa} employs the identity~\cite{Gleisberg:2007md,Schonherr:2017qcj}
\begin{align}
  &\int_0^1 \frac{\D \xi}{\xi} \, f(\xi)
  \int_0^1 \D x \, \frac{[g(x)]_+}{x}
  \int \D \tilde{\Phi}_0(\xi x) \,
  \MzroSq
  \nonumber
  \\
  &{}=
  \int_0^1 \frac{\D \xi}{\xi} \,
  \int \D \tilde{\Phi}_0(\xi) \,
  \MzroSq
  \left\{
    \int_\xi^1 \D x \, g(x) \bigg[\frac{1}{x} f\bigg(\frac{\xi}{x}\bigg) - f(\xi)\bigg]
    -
    f(\xi) G(\xi)
  \right\},
\end{align}
with
$G(\xi)=\int_0^\xi \D x\, g(x)$.
Thus, we provide
\begin{align}
  \int_0^\xi \D x \, 
  \left(
  \mathcal{G}^{\mathrm{(sub)}}_{W a, \mathrm{W}}(x)
  - \mathcal{G}^{\mathrm{(sub)}}_{f a}(x)
  \right)
  =
  \vast[
    &{}
    -4\,\mathrm{Re}\Li_2\!\left(\frac{\left(\tilde{\mu}_i+\imagi\sqrt{4-\tilde{\mu}_i^2}\right)(x-1)}{2\tilde{\mu}_i}\right)
    +2\,\Li_2\!\left(\frac{x-1}{\tilde{\mu}_i^2}\right)
    \nonumber\\
    &{}
    +2\,\Li_2\!\left(x-1\right)
    +\frac{13}{6}\ln\!\left(\tilde{\mu}_i^2-x+1\right)
    +\frac{\tilde{\mu}_i^2}{6\left(\tilde{\mu}_i^2-x+1\right)}
  \vast]_0^\xi
  ,
  \\
  \int_0^\xi \D x \, 
  \mathcal{G}^{\mathrm{(sub)}}_{W a, \mathrm{G}}(x)
  =     
  \vast[
    &{}
    4\,\mathrm{Re}\Li_2\!\left(\frac{\left(\tilde{\mu}_i+\imagi\sqrt{4-\tilde{\mu}_i^2}\right)(x-1)}{2\tilde{\mu}_i}\right)
    -2\,\Li_2\!\left(\frac{x-1}{\tilde{\mu}_i^2}\right)
    \nonumber\\
    &{}
    -2\,\Li_2\!\left(x-1\right)
    -\frac{5}{3}\ln\!\left(\tilde{\mu}_i^2-x+1\right)
    +\frac{3\tilde{\mu}_i^4+5\tilde{\mu}_i^2(1-x)}{3\left(\tilde{\mu}_i^2-x+1\right)^2}
  \vast]_0^\xi
  .
\end{align}

\section{Phase-space parametrization for \textsc{wwpMC}}
\label{sect:wwpmc-ps}
In~\textsc{wwpMC}, we parametrize the \gls{ps} for a 3-body \gls{fs} with momenta
$p_1$, $p_2$, $p_3$ and 
respective masses $m_1$, $m_2$, $m_3$ in two different ways.

%%%%%

First, we use the formulas from Appendix~G.3 of~\cite{Knippen:2019ojd}
(adapted from \cite{Byckling:1971vca}), i.e.
\begin{align}
  \D \Phi_3
  =
  \frac{1}{(2 \pi)^5}
  \frac{1}{8}
  \D p_1^0 \D p_2^0 \D \phi \D\!\cos\theta \D \beta
  \label{eq:3bdy-ps-measure}
  ,
\end{align}
with
$\phi$ and $\theta$ denoting
the azimuthal and polar angle of $\boldsymbol{p}_1$ with respect to the
beam axis and $\beta$ denoting the
azimuthal angle of $\boldsymbol{p}_2$ with respect to $\boldsymbol{p}_1$.
The polar angle~$\alpha$ between $\boldsymbol{p}_1$ and
$\boldsymbol{p}_2$, on the other hand, is obtained via
\begin{align}
  \cos \alpha
  =
  \frac{
    2 \sqrt{s} (\sqrt{s}/2 - p_1^0 - p_2^0) + m_1^2 +m_2^2 + 2 p_1^0 p_2^0 - m_3^2
  }{
    2 \sqrt{(p_1^0)^2 - m_1^2}\sqrt{(p_2^0)^2 - m_2^2}
  }
  ,
  \label{eq:3bdy-ps-alpha-def}
\end{align}
where $\sqrt{s}$ is the \glshyph{com} frame energy.
We have the integration boundaries
\begin{align}
  m_1 < p_1^0 < E_1^a
  ,\qquad
  E_2^a < p_2^0 < E_2^b
  ,
  \label{eq:gernot-int-bdy-symbolic}
\end{align}
with
\begin{align}
  E_1^a
  &=
  \frac{\sqrt{s}}{2} + \frac{m_1^2 - (m_2+m_3)^2}{2 \sqrt{s}}
  ,\nonumber\\*
  E_2^{a,b}
  &=
  \frac{1}{2 \Delta}
  \bigg[
    (\sqrt{s} - p_1^0) (\Delta + \Delta_{23})
    \mp
    \sqrt{
      \big((p_1^0)^2  - m_1^2\big)
      \big((\Delta + \Delta_{23})^2-4 m_2^2 \Delta\big)
      }
  \bigg]
  ,
  \label{eq:gernot-int-bdy-explicit}
\end{align}
and
\begin{align}
  \Delta=2\sqrt{s}\bigg(\frac{\sqrt{s}}{2}-p_1^0\bigg)+m_1^2
  ,\qquad
  \Delta_{23} = m_2^2 - m_3^2
  .
  \label{eq:gernot-deltas}
\end{align}

%%%%%

Second, to be able to directly control the collinearity between the
momenta~$p_1$ and~$p_2$, we also implement a modified version of this
parametrization, where the energy~$p_2^0$ is replaced by the
angle~$\alpha$, where $0<\alpha<\pi$.
The transition between these two forms is similar to the 3-body on-shell
projection derived in Appendix~K.2 of~\cite{Knippen:2019ojd}, where most of
the following formulas can be found.
Specifically, solving the square of \eqref{eq:3bdy-ps-alpha-def} for
$p_2^0$, we obtain
\begin{align}
  p^0_{2,\pm}(\alpha)
  &=
  \frac{
    (\sqrt{s} - p_1^0) (\Delta + \Delta_{23})
    \pm
    \left|\cos \alpha\right|
    \sqrt{
      \big((p_1^0)^2  - m_1^2\big)
      \big[
        (\Delta + \Delta_{23})^2
        - 4 m_2^2
        \tilde \Delta_\alpha
      \big]
    }
  }{
    2 \tilde \Delta_\alpha
  }
  ,
  \nonumber\\*
  \tilde \Delta_\alpha
  &=
  \Delta + \big( (p_1^0)^2 - m_1^2 \big) \sin^2 \alpha
  .
\end{align}
Inserting $p^0_{2,\pm}$ back into~\eqref{eq:3bdy-ps-alpha-def}, we find
that the solution $p^0_{2,+}$ corresponds to $\cos \alpha < 0$.
Substituting $p^0_{2,-}$, the numerator of~\eqref{eq:3bdy-ps-alpha-def} has a
root in $p_1^0$ at
\begin{align}
  p_1^0
  &=
  p_{1,-}^0
  \equiv
  \frac{m_1^2 + (\sqrt{s}-m_2)^2 - m_3^2}{2 (\sqrt{s}-m_2)}
  ,
\end{align}
where it changes sign.
Thus, for $p_1^0 < p_{1,-}^0$, the solution $p^0_{2,-}$ corresponds to $\cos
\alpha > 0$.
On the other hand, for 
$p_{1,-}^0 < p_1^0$,
it represents a second viable solution
of~\eqref{eq:3bdy-ps-alpha-def} for 
$\cos \alpha < 0$.\footnotemark\
\footnotetext{%
  In this paper, the 3-body \gls{ps} parametrization via $\alpha$ is
  only used for the construction of individual test points.
  If this parametrization were used for \gls{mc} integration, the
  presence of two $p^0_{2}$ solutions (and thus of two viable \gls{ps}
  points) for a single value of $\alpha$ would require special care.
}%

%%%%% acknowledgments

\acknowledgments

%This is the most common positions for acknowledgments. A macro is
%available to maintain the same layout and spelling of the heading.

We would like to thank M.\ Sch\"onherr for useful discussions,
careful reading of the manuscript, and providing us with the development
branch of \textsc{Sherpa}~2.
We acknowledge support by the Research Training Group RTG2044 
and through grant DI~784/7-1
of the German Research Foundation (DFG).

%%%%% note added

%\paragraph{Note added.} This is also a good position for notes added
%after the paper has been written.

%%%%% references


\bibliographystyle{JHEP}
\bibliography{./literature}

\end{document}